\documentclass[11pt,a4paper]{article}
\usepackage{amsmath,amssymb,graphicx}
\usepackage{hyperref}
\hypersetup{hidelinks,pdfauthor={Yuyao Jian},pdftitle={How measurement timing shapes quantum capacity near threshold}}
\newcommand{\Tr}{\operatorname{Tr}}
\newcommand{\id}{\mathrm{id}}
\newcommand{\E}{\mathbb E}
\newcommand{\Q}{\mathcal Q}
\newcommand{\N}{\mathcal N}
\newcommand{\A}[1]{\href{https://arxiv.org/abs/#1}{arXiv:#1}}
\newcounter{partnumber}
\newcommand{\head}[1]{\par\medskip\stepcounter{partnumber}\pdfbookmark[1]{#1}{p\arabic{partnumber}}{\large\bfseries#1}\par\nobreak}
\newcommand{\sub}[1]{\par\smallskip{\textbf{#1}}\enspace}
\newcommand{\AuthorLine}{\textbf{Yuyao Jian}\\[2pt]
\small School of Physics, Peking University, Beijing 100871, China}
\makeatletter
\newcommand{\scite}[1]{\begingroup\def\@cite##1##2{\raisebox{.55ex}{\small ##1}}\cite{#1}\endgroup}
\makeatother
\begin{document}
\thispagestyle{plain}
{\LARGE\bfseries How measurement timing shapes quantum\\capacity near threshold\par}
\medskip
{\normalsize \AuthorLine\par}
\medskip

{\bfseries
We determine the leading quantum capacity of a qubit erasure channel with a fixed finite public measurement record near threshold. Correlated quantum inputs attain a classical privacy bound to leading order. Under time constraints continuous and pulsed monitoring can give different rates at matched dephasing and mean duration. When the detector varies with the loss, even matching the exact leading coefficient need not control capacity at a known loss. A ten-outcome example gives a ratio above $10^{49}$. For quantum records, an arbitrarily large ratio is possible with no common classical sector, even if local relative-entropy responses agree through any prescribed finite order around all deterministic input strings. With matched directional quadratic responses, a diverging ratio at threshold requires a rare outcome in the higher-capacity system. It need not involve a nearly classical split of the main signal. Two directional quadratic responses control capacity within a fixed factor when the sum of the record states has a uniform spectral lower bound.\par}
\medskip
How does the decision to stop measuring a qubit affect its ability to carry quantum information?

We compare continuous and pulsed detectors with matched dephasing, mean duration and information acquisition rate. The receiver sees the record, so the choice of detector can affect the optimal rate (Fig.~5).

To see how the record enters the rate, start with a single test. An erasure channel delivers the qubit with probability $a$ and gives it to the environment otherwise. Without a test its capacity above $a=1/2$ is $2a-1$ qubits per use\scite{eras}. Now test every surviving qubit as in Fig.~1. A conclusive outcome identifies a zero. An inconclusive one attenuates the zero amplitude. Both the environment and receiver learn the outcome. The threshold stays at one half, but the rate near it changes from linear to quadratic.
\par\smallskip\centerline{\includegraphics[width=.91\linewidth]{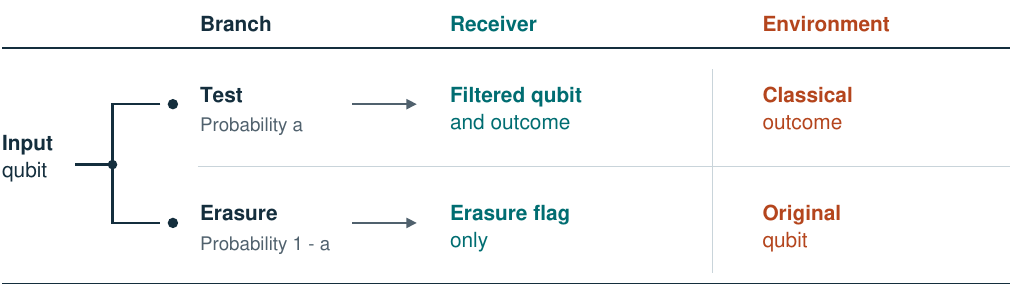}}
{\normalsize\textbf{Fig. 1 $|$ A qubit erasure channel with a partial measurement.} The test applies either $\mathrm{diag}(1/\sqrt{3},1)$ or $\mathrm{diag}(\sqrt{2/3},0)$. The second filter leaves a known basis state. Three receiver dimensions suffice for the two test outcomes and one more for the erasure. The branch choices are independent.\par}
\newpage
\head{Detecting transmission and estimating its rate}
For $a\le1/2$ the environment can simulate the receiver. It applies the measurement on a fraction $a/(1-a)$ of the qubits it receives intact and declares erasure otherwise. The no-cloning theorem then rules out transmission.

For $a>1/2$, put $\Delta=2a-1$. An input with a small population $t$ of ones and no coherence has coherent information, in nats,
\[
 J_1(t)=\Delta h(t)-a\,t\ln 3+O(t^2),
\]
where $h$ is the binary entropy in nats. The first term is the coherent information without the measurement. Conditional on a test, an inconclusive outcome is three times as likely for a one as for a zero, giving the penalty $\ln3$ per rare one. Since $h(t)/t$ diverges, sufficiently small $t$ gives positive coherent information. Near threshold the required population is exponentially small.

A diagonal state is optimal among all one-qubit inputs (Appendix A). Writing $q_n$ for the maximum coherent information per use of $n$ inputs and $\Q$ for the capacity, we find, in qubits per use as $\Delta\downarrow0$,
\[
 q_1\sim\frac{\Delta}{\ln2}\,3^{-a/\Delta},
 \qquad \ln(1/q_n)=\Theta_n(1/\Delta),
 \quad \Q\sim K_*\Delta^2 .
\]
Here $K_*=2y_*(1-y_*)/\ln2=0.4671520393\ldots$, where $\ln y_*=2y_*-2$ and $0<y_*<1/2$. A single use detects positive capacity exactly. Even allowing arbitrary entanglement across any fixed number $n$ of inputs gives an exponentially small fraction of the rate. The exponent bounds may depend on $n$. To recover the coefficient one must allow the block length to grow.
\par\smallskip\centerline{\includegraphics[width=\linewidth]{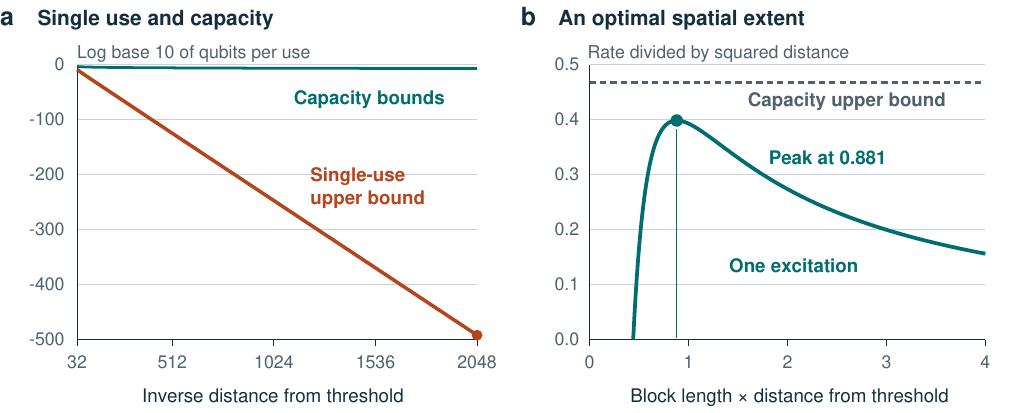}}
{\normalsize\textbf{Fig. 2 $|$ The gain from increasing the block length.}
\textbf{a}, Capacity bounds from Supplementary Notes 4 and 5, with the single-use upper bound from Appendix B for $32\le1/\Delta\le2{,}048$. The vertical scale compresses the gap between the bounds (a factor of about 33). \textbf{b}, Limiting coherent information per use divided by $\Delta^2$ for excitation probability $1/4$, plotted where positive against $x=m\Delta$. The curve is $(D/x-B/x^2)/\ln2$ with $D=(\ln7)/4$ and $B=3/14$. The dashed line bounds $\limsup\Q/\Delta^2$. The peak is for this choice of input and mixing probability.\par}

At $\Delta=1/2048$ the capacity is between $9.48\times10^{-8}$ and $1.12\times10^{-7}$ qubits per use. The ratio $q_1/\Q$ lies between $0.97$ and $1.16$ times $10^{-485}$. Even for two uses we have $q_2/\Q<10^{-14}$. An explicit input on $1{,}805$ sites gives more than $85\%$ of capacity (Appendix B).

This length specifies the input used to evaluate coherent information. Reliable transmission at the resulting rate requires a further coding limit.
\newpage
\head{How a shared excitation protects the rate}
With probability $1-t$ prepare $|0\rangle^{\otimes m}$. With probability $t$ prepare the state
\[
 |W_m\rangle=\frac{1}{\sqrt m}\sum_{j=1}^{m}|0\cdots 1_j\cdots 0\rangle .
\]
Randomizing the location of the excitation instead of superposing the locations preserves every basis population and every one-site state. Yet for $m=1805$, $t=1/4$ and $\Delta=1/2048$ it reduces the coherent information per use from above $0.85\Q$ to below $-10^{-4}$. In fact, at any length the best input diagonal in this basis gives exactly $q_1$ per use, even with arbitrary correlations (Supplementary Note 14).

Each pure input has equal receiver and environment entropies. The mixture therefore gives a difference of Holevo informations. On the support of the vacuum output, the likelihood ratio of the excitation to the vacuum equals the fraction of erased sites at the receiver and three times the fraction of inconclusive tests at the environment. Under the vacuum law these two quantities have means $1-a$ and $a$. Precisely at threshold their variances are $1/(4m)$ and $5/(4m)$, respectively.

For $t=1/4$ and $m\Delta$ of order one, the difference in means contributes $\Delta(\ln7)/4$ nats per block. The excess variance at the environment costs $3/(14m)$ nats to leading order. After division by $m$, these terms give the curve in Fig.~2b. For unequal weights $w_j$ the cost depends on $\sum_j w_j^2\ge1/m$ (Supplementary Note 9).

\head{An upper bound for entangled inputs}
We replace receiver outputs by environment outputs one site at a time. At each step we compare two observations of the local input, conditioning on the other systems. An integral representation of relative entropy\scite{fr,ht} retains the quantum side information throughout this comparison.

For the channel in Fig.~1 the integrand is positive only if $K(s)=2(1-s)/(3-2s)<\Delta/a$, or $1-s<\Delta/(1-\Delta)$. Its height is at most $2\Delta$ for every input. The area bound gives the quadratic converse (Fig.~3). Summing the information revealed to the environment in forward and reverse order gives a stronger bound at fixed length (Supplementary Note 6).

\par\smallskip\centerline{\includegraphics[width=.84\linewidth]{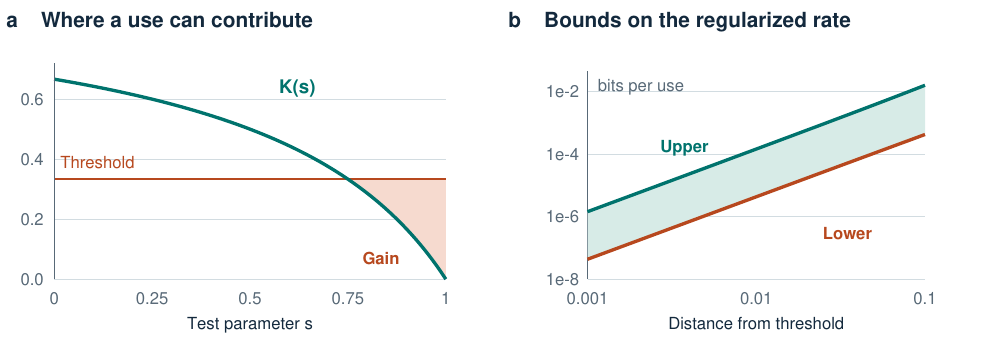}}
{\normalsize\textbf{Fig. 3 $|$ Origin of the quadratic bound.} \textbf{a}, The shaded interval permits positive contributions at $\Delta=0.2$. \textbf{b}, Analytic bounds on capacity in qubits per use. The lower bound is $\Delta/[4(1+4/(\Delta\ln2))]$ and the upper bound is $\Delta^2/[(1-\Delta)\ln2]$. Both use the same test as Fig.~1.\par}
\newpage
\head{From a measurement record to an exact rate}
The narrow interval in Fig.~3 explains the power of $\Delta$. To compare detectors we need the coefficient as well. The key is a classical privacy bound. A sender selects a population of ones according to a message, then draws a basis state from that population. Let $C_{\rm diag}$ be the largest difference between the receiver's and the environment's message informations. For finite measurement laws, Section 7 of the Supplementary Information gives
\[
 \Q\le C_{\rm diag}\le\mathcal P\le 2C_{\rm diag},
\]
where $\mathcal P$ is the private classical capacity. The bound on $\Q$ holds for all entangled inputs. Optimizing the two populations and their mixing probability gives a gap between an information curve and a chord.

\sub{Why the bound is attainable.}
We group qubits and allow excitations in multiples of an integer $k$ in each target group. A shared random phase removes coherence between different total weighted counts while preserving it inside each count. Additional groups shape the conditional count distribution. In the geometric limit the ratio of neighboring probabilities takes only two values, precisely the two points needed for the chord. The fraction of sites spent on the additional groups can be made arbitrarily small (Appendix J).

Replace the test in Fig.~1 by a measurement with a diagonal filter for each outcome $y$. Squared filter entries $P_0(y)$ and $P_1(y)$ are the probabilities of $y$ on the two basis states. Let $e_i$ denote the probability, given $i$, of an outcome identifying that input with certainty. A fraction $\eta=\min(e_0,e_1)$ of the measurement branch can be treated as a perfect readout, independently of the input. The transmission threshold is then set by the sign of $\delta=a(1-\eta)-(1-a)$.

For unequal shared probabilities, let $a_c=1/(2-\eta)$. The exact coefficient for a fixed measurement with a finite active second moment is
\[
 \boxed{\displaystyle
 \lim_{\delta\downarrow0}\frac{\Q}{\delta^2}
 =\frac{K_*}{a_c d}},\qquad
 d=\min_{i:e_i=\eta}\left[\sum_{y:P_{1-i}(y)>0}\frac{P_i(y)^2}{P_{1-i}(y)}-(1-\eta)\right].
\]
For Fig.~1 the active input is one, $d=2$ and $a_c=1/2$. The same factor $d$ determines both the curvature of the privacy bound and the fluctuation cost of shared excitations. The grouped inputs match the bound to leading order (Appendix J). All groups count towards the rate. The symbol $K_*$ denotes a constant throughout, distinct from the kernel $K(s)$ in Fig.~3.

\medskip
{\normalsize\textbf{Table 1 $|$ Capacity near the transmission threshold.} The observation laws are fixed, with finite entropy and $\eta<1$. The last two rows use the geometric distributions in Supplementary Note 12, with one outcome exclusive to zero. The parameter $\delta$ tends to zero from above.\par}
\smallskip
{\normalsize\renewcommand{\arraystretch}{1.44}
\begin{tabular*}{\linewidth}{@{\extracolsep{\fill}}ll}
\hline
\textbf{Information revealed on the test branch}&\textbf{Capacity per use}\\
\hline
Equal probabilities on shared outcomes & $\delta$\\
Unequal shared probabilities, finite alphabet & $\Theta(\delta^2)$\\
Geometric tails with exponent $0<\alpha<1$ & $\Theta(\delta^{1+1/\alpha})$\\
Geometric tails at $\alpha=1$ & $\Theta(\delta^2/\ln(1/\delta))$\\
\hline
\end{tabular*}\par}
\medskip
When all active second moments diverge, the quadratic coefficient vanishes. Large likelihood ratios can then determine the leading power itself. Appendix K proves matching under a power bound on the likelihood tail profile. With equal shared probabilities the rate is exactly linear above threshold.
\newpage
\head{Why the duration of a measurement matters}
The rate formula separates two properties of the record. When neither input has exclusive outcomes, $d$ is the smaller directional chi-square divergence. In contrast, discarding the record multiplies the coherence by the overlap $s=\int\sqrt{dP_0\,dP_1}$. Fixing $s$ leaves $d$ free to change. For the rest of the article we use ideal positive diagonal measurement amplitudes, reveal the entire record on survival and set $\delta=\Delta$.

Under continuous monitoring the two basis states produce $X_t=\pm t+W_t$, with $W_t$ standard Brownian motion\scite{continuous}. Even a clock chosen independently of the signal can change the critical power. At fixed $s$ and fixed mean duration $m>-2\ln s$, different clock laws give every finite power $\beta\ge2$ in $\Q\sim c_\beta\Delta^\beta$, as well as a logarithmic correction (Appendix L).

\sub{The price of a rare observation.}
Now let the observer stop in response to the signal. Require the same mean duration $m$ under both basis states. A small fraction of very long runs can carry a finite part of this mean. They give nearly conclusive records, which also reduce the rate. The competition becomes visible when events of probability of order $\Delta$ can last for times of order $1/\Delta$.

When the detector can stop according to its observations, impose the same mean time $m$ under either pointer. At $s=1/\sqrt3$ and $m=\ln3$ the supremum of the quadratic coefficients of fixed rules is $0.063475$ to six decimal places. If the rule can be chosen for each $\Delta$, the limiting optimum rises to $0.186229$ (Appendix M). A rare long observation can supply a finite part of the required mean. It also reveals the pointer with high confidence, which costs capacity.
\begin{center}
\includegraphics[width=\linewidth]{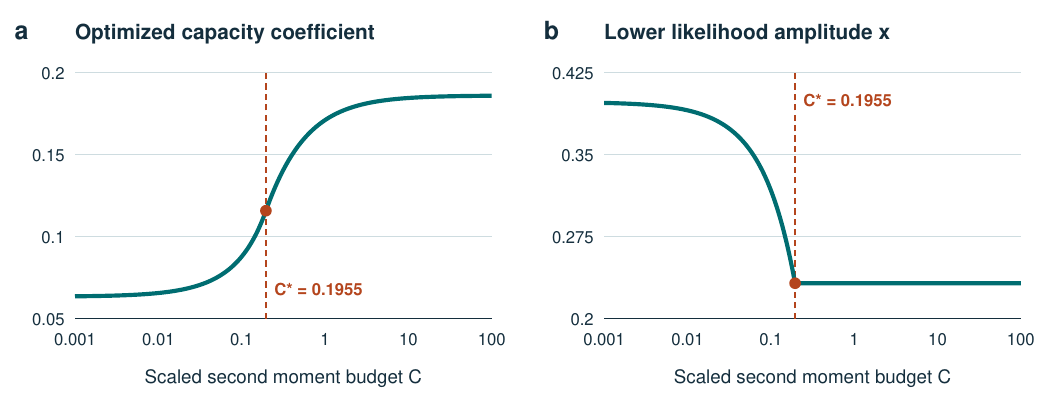}
\end{center}
{\normalsize\textbf{Fig. 4 $|$ Time fluctuations and the rate per channel use.}
\textbf{a}, Limit of the optimized $\Q/\Delta^2$ when the conditional second moment ceiling $V$ satisfies $\Delta V\to C$, for the parameters above. The horizontal axis is logarithmic. \textbf{b}, Lower value of the square root of the likelihood ratio in the optimal limiting two-outcome experiment. At $C_*$ this parameter reaches its boundary. The rate coefficient continues to increase, with a jump in its second derivative (Appendix N).\par}

The two limits correspond to different orders of optimization. For a fixed rule its duration distribution cannot change as the threshold approaches. A rule chosen at each noise level can move some of its mean into progressively rarer events. The permitted second moment determines how far this can go. Since both means are fixed, the variance ceiling differs from the second moment ceiling by the constant $m^2$.
\newpage
\head{A pulse detector changes the slope of the optimal rate}
Replace the continuous detector by a sequence of binary measurements. A pulse gives the correct pointer label with probability $4/5$ and the other label with probability $1/5$. Its positive diagonal amplitudes are the square roots of these probabilities. We charge a time $(3/5)\ln2$ per pulse, so both detectors accumulate the same expected log likelihood in favour of the true pointer per unit time. In each case the observer decides when to stop from the record so far.

Fix the same survival probability, coherence multiplier $s=2/3$ and conditional mean time $m=9\ln2/7$ for both detectors. The budget $C$ is the limiting product of $\Delta$ and the allowed second moment of duration. Each detector can optimize over every stopping rule with these resources. The optimized coefficients agree at $C=0$ and in the limit of unbounded $C$. Between these limits the pulsed curve develops a kink.
\begin{center}
\setlength{\fboxsep}{7pt}
\fbox{\begin{minipage}{.93\linewidth}
\textbf{At the same measurement budget.}
At $C=0.104112\ldots$ the continuous detector achieves $\Q/\Delta^2\to0.13790\ldots$ and the pulse detector achieves $0.11029\ldots$. At this point the slope of the pulsed coefficient jumps from $0.8704$ to $1.5583$ to four decimal places. The continuous coefficient has a continuous first derivative.
\end{minipage}}
\end{center}
\begin{center}
\includegraphics[width=\linewidth]{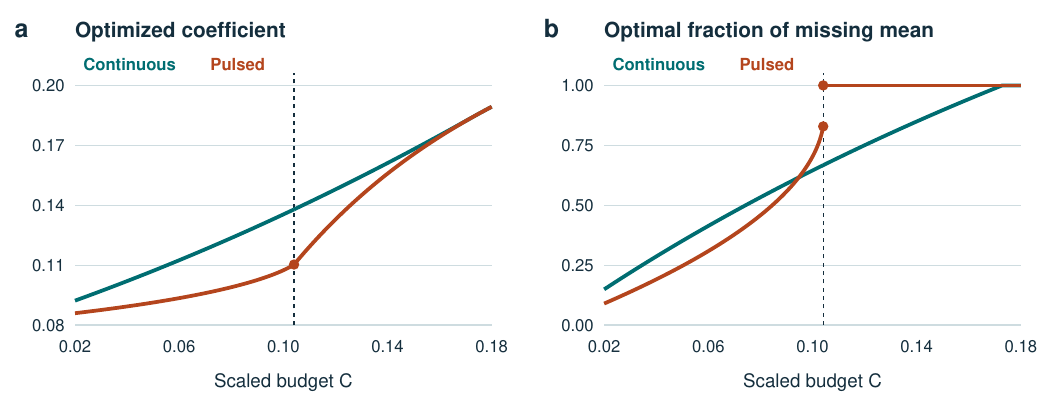}
\end{center}
{\normalsize\textbf{Fig. 5 $|$ Equal information per unit time, different capacity curves.}
\textbf{a}, Optimized coefficient at $\Delta V\to C$ as in Fig.~4. The vertical line marks $C=0.104112\ldots$ where the pulsed curve changes slope.
\textbf{b}, Fraction of the available mean deficit carried by rare long runs on the selected pointer, $u=(m-m'_1)/(3\ln2/7)$, with $m'_1$ the mean of the limiting experiment. Both marked values optimize at the crossing. The rate itself stays continuous.\par}

\sub{Why the switch occurs.}
The square root of the likelihood ratio can stop at any positive value for continuous monitoring. The pulse detector can stop only at powers of two. At the crossing, two different ways to distribute the mean time among common and rare records yield the same optimal rate. The preferred fraction jumps from $0.82892$ to $1$. The kink belongs to the optimized curve. No individual fixed channel is claimed to have a singular capacity.

For any fixed nonzero symmetric pulse strength and overlap, the kink occurs precisely above a critical mean cost (Appendix P). At $s=0.67$ with the same pulses and second moment constraint, the critical mean is $(6917/5600)\ln 2$. Thus changing only the allowed mean can change the order of the transition.
\newpage
\head{One cost law for different detectors}
How much of this behaviour survives a change of measurement protocol? Allow the observer to select the next pulse from a fixed finite menu using all preceding outcomes. Each pulse costs a positive amount and has distinct strictly positive outcome laws on a finite alphabet. The protocol starts anew on each survival. The following law also identifies what changes when each run must end before a deadline.

\sub{The record that remains in the limit.}
Write $\pi$ for a limiting measurement with the prescribed overlap and both means at most $m$. For pointer $i$, let $D_i$ be its directional chi-square divergence and $h_i=m-\E_i\tau$ the mean cost lost in taking the limit. The actual experiments have both means exactly $m$. Suppose the ceiling $V$ on the $q$th moment, $q>1$, and the deadline $T$ both diverge, with $\Delta^{q-1}V\to C$ and $\Delta T\to\Lambda$. When a rule with both means strictly below $m$ exists, the optimized capacity satisfies
\[
 \boxed{\displaystyle\lim_{\Delta\downarrow0}\frac{\sup\Q}{\Delta^2}
 =\sup_{\pi,i}\frac{2K_*}{D_i}
     \left[1-\frac{b(h_i)}2\right]_+^2},\qquad
 b(h)=\max\left\{\left(\frac{h^q}{C}\right)^{1/(q-1)},\frac{h}{\Lambda}\right\}.
\]
Here $[x]_+=\max(x,0)$, $b(0)=0$, and a positive numerator divided by zero gives infinity. The time constraints apply under each pointer. With no deadline, set $\Lambda=\infty$. This recovers the pulse law of Appendix O. Continuous Brownian monitoring has the same moment penalty without a deadline, with its own set of attainable records (Appendix N).

\sub{Two expenses for the same runs.}
If rare records of total probability $r$ carry mean $h$, their moment cost is at least $h^q/r^{q-1}$ and their duration cannot supply more than $rT$. Both constraints act on the same probability. Appendix Q proves that the larger lower bound on $r/\Delta$ is sharp. It also explains why an observer cannot hide a finite mean in records with only moderate likelihood ratios.

The formula connects the two optimization problems. The ordinary records set the coefficient $2K_*/D_i$ by the same matching argument as for Fig.~1. Rare observations consume part of the distance to threshold, leaving a factor $[1-b/2]_+$ in that distance. Squaring gives the penalty in the rate. A deadline growing more slowly than $1/\Delta$ forces $h_i=0$ in any direction giving positive score. A deadline growing faster leaves the moment law unchanged.

In the symmetric binary detector the ordinary records lie on a lattice. Appendix P reduces their optimization to finitely many linear pieces and tests when two distinct optima coexist. This is how the same cost law permits different slopes in Fig.~5.

\sub{Does the kink survive finer control?}
Suppose the detector retains its strong pulses but can also repeat a pulse whose strength tends to zero as the channel approaches threshold. Under the cost calibration and bounded log likelihoods in Appendix R, the limiting optimum coincides with continuous monitoring, regardless of the relative speeds of these limits. This includes a deadline on each run. Without a deadline the limiting curve has a continuous first derivative. Thus the restriction on available measurement steps matters even when the mean information acquired per unit time stays the same.
\newpage
\head{Discussion}
A positive rate, its magnitude and the measurement resources needed to attain it are three distinct questions. In Fig.~1 the first is answered by a single use. The second requires correlated inputs that resolve the leading cost of the record. The third depends even on which likelihood values the detector can reach. The last distinction persists when mean information acquisition and mean time agree.
 
Earlier constructions\scite{cub,bha} give, for any prescribed $n$, a channel with $q_n=0$ and $\Q>0$. Mergen reports a diverging ratio of capacity to fixed-length estimates for biased Pauli channels\scite{ait}. For the channel in Fig.~1 we obtain matching orders for $\ln(1/q_n)$ and for $\Q$, with $q_n$ strictly positive. Both generalized erasures\scite{sid} and single-excitation inputs\scite{fil,perm} have precedents. Comparing the excitation with its dephased counterpart shows which part of the gain cannot be recovered from correlations of the populations.

For the fixed measurement of Fig.~1, the single-excitation construction captures over $85\%$ of the limiting capacity. Four groups with at most 18 excitations reach over $99.28\%$ (Appendix C). The curvature factor cancels from the corresponding ratios for fixed measurements in the quadratic regime with $\eta=0$ (Appendices F and J). Correlated inputs with a limiting geometric count law approach the exact coefficient. Related separations between coherent and private information occur for dephrasure\scite{dep}.

The coefficient also limits how well one input can serve two loss rates. Suppose we design a state at half the actual distance from threshold in Fig.~1. A state attaining the leading capacity at the design point can retain $75\%$ of the actual capacity. Coding an additional phase raises this fraction to over $78\%$, but no design-optimal sequence reaches $85\%$ (Appendix S). Here the comparison uses the same state at both losses.

Can much shorter blocks also work? Appendix G expresses the unrestricted rate at fixed $x=n\Delta$ through gain and leakage at threshold. For correlated occupation mixtures followed by passive mode mixing, the limiting rate divided by $\Delta^2$ is at most $C\exp(-c x^{-1/3})$ as $x\downarrow0$. This bound is uniform over finite constructions chosen after taking the fixed-construction limit (Appendix H). Appendix I gives a test for violations by more general inputs. Appendix J determines the large-$x$ limit. The shortest length for a fixed fraction remains open for unrestricted inputs.

Even the exact leading coefficient need not predict capacity uniformly. Two public mixtures with matched coefficient, dephasing and mean duration can differ in capacity by a factor above $10^{49}$ at $\Delta=10^{-5}$ (Appendix T.5). Their ratio tends to one if the detectors are then frozen and the loss approaches threshold. By varying the family, any fixed number of adaptive affine calibration readings can be matched.

For quantum records, matching the local responses of U.2 at all word lengths through any prescribed finite order still allows an arbitrarily large ratio (Appendices U and V). Appendix W identifies a limit to this effect. If the summed record state has a uniform spectral floor, two quadratic readings control capacity within a fixed factor near threshold. A diverging ratio requires a rare sector. In W.6 the ratio exceeds $10^{54}$, yet no almost undisturbed split can put appreciable weight on both sides.

The measurement restrictions are essential. A public phase label can make dephasing reversible, and an uninformative pulse can consume time without acquiring evidence. We exclude both possibilities. All rates here are per channel use. The time spent on one surviving qubit, the number of qubits in a coherent input and the length of a reliable communication code are different resources.
 
\newpage
\head{Methods}
\sub{What is optimized.}
Each trial uses a fresh channel. Rules may depend on the loss and earlier readings within that survival. Appendices U--W give the receiver the full complementary output of the record preparation. There is no feedback. Inputs may be entangled across arbitrarily many uses. Throughout the measurement comparison, the duration constraints apply separately under each input basis state. For a superposition, the record probabilities are the population-weighted mixture of those two laws.

\sub{How to check the result in Fig.~5.}
The comparison involves three steps. The first determines the scale of the rate. The second identifies the cost of moving a finite part of the mean into rare events. The third identifies which records each detector can produce.
\begin{enumerate}
\item \textbf{Rate.} Supplementary Notes 3, 4 and 7 reduce an arbitrary entangled input to a classical upper bound. Appendix J matches it with finite groups of physical qubits at each fixed accuracy. Appendices A--I give the fixed-length and restricted-family comparisons, while K and L treat tails and continuous outcomes.
\item \textbf{Time.} Appendix M gives the stopped likelihood and distinguishes the two orders of optimization. Appendix N derives the moment penalty. In particular, N.4 keeps the rare outcomes when evaluating the spectra of a growing block. Applying a fixed-measurement limit independently at each noise strength would not justify this step.
\item \textbf{Detector.} Compare N.5 with O.2--3 at $s=2/3$, $m=9\ln2/7$ and moment order two. Use a pulse likelihood ratio of four. Appendix P removes the special choice of overlap and mean for the symmetric detector. Appendix Q adds a deadline to O.1. Appendix R allows the menu to change with the noise.
\end{enumerate}

\sub{Model and rate.} We use independent identical channel uses, with no prior entanglement, feedback or side channel. Local flags are part of the outputs. The distance parameter is a difference of branch probabilities, without an identification with a norm distance to the set of zero-capacity channels. We use the testing representation of relative entropy\scite{fr,ht,gour,bha2}. A related public proposal for dephrasure\scite{pc} treats nonorthogonal environment signals. Through Appendix T the record is classical, giving the kernel of Note 4. In U--W it may be quantum.

\sub{Numerical verification and availability.} No experimental data enter the results. Appendices A and B use a scalar optimization and rational logarithm bounds. The exact checks for T--W use standard Python. The spectral certificate in Appendix C uses \texttt{mpmath} to propose eigenpairs and integer arithmetic to verify them. All certificates require Python assertions. Further checks cover Appendices H and I. For Appendices J and K, \texttt{flag\_spectra.py} compares finite spectra, \texttt{tail\_check.py} tests an infinite-variance example (both use NumPy), and \texttt{cost\_certificate.py} bounds a limiting construction by rational arithmetic. The scripts \texttt{monitor.py} and \texttt{pulse.py} reproduce Figs.~4 and 5 using ReportLab. The script \texttt{lattice.py} evaluates Appendix P examples in rational arithmetic. For Appendix S, \texttt{response.py} checks six-qubit spectra and evaluates the bounds using NumPy.

\sub{Use of AI.} OpenAI Codex assisted with parts of the mathematical derivations, code development and testing, and language editing of the manuscript.
\newpage

\markboth{Supplementary information}{Supplementary information}
{\LARGE\bfseries Supplementary information\par}
\smallskip
Sections 1--14 are the Supplementary Notes referred to in the article.
\head{1\quad Definitions and principal example}
The notes use nats for entropies and bits for classical communication rates. Quantum rates are in qubits per channel use. The subscript on an order symbol permits constants depending on the indicated parameter. We write $[x]_+=\max(x,0)$ and define $0\ln0=0$.

For a memoryless channel $\N$ with complement $\N^c$, put
\[
 J_n(\rho)=S(\N^{\otimes n}(\rho))-S((\N^c)^{\otimes n}(\rho)),\quad
 q_n=\max_\rho \frac{J_n(\rho)}{n\ln2},\qquad \Q=\sup_{n\ge1}q_n .
\]
Entropies use natural logarithms. The coding theorem identifies $\Q$ with unassisted quantum capacity in qubits per use \cite{dev}. The maximum includes arbitrary entangled inputs. The block length in this formula need not be the length of a reliable transmission code.

Consider a qubit sent to the environment with probability $v=(1-\Delta)/2$, leaving the receiver an erasure flag. Otherwise the environment observes a binary test. The test sometimes identifies a zero, with probability $1-p$ given zero, and never identifies a one. The receiver retains a quantum system and the test outcome. Both parties know the branch. For $p=1/3$,
\[
 \boxed{\quad 0<q_n=\exp[-\Theta_n(1/\Delta)]\quad(n\text{ fixed}),
 \qquad \Q=\Theta(\Delta^2)\quad(\Delta\downarrow0).\quad}
\]
Thus even $q_1$ detects the threshold. The regularized rate exceeds any fixed-length rate by more than every power of $1/\Delta$ near onset. Establishing the quadratic law requires an upper bound on all lengths as well as an explicit growing family of inputs.

\sub{Guide to the bounds in Fig.~2a.}
For $p=1/3$ the choice in Section 5 gives $m=\lceil4/(\Delta\ln2)\rceil$ and rate at least $\Delta/(4m)$. Section 4 gives $\Q\le\Delta^2/[(1-\Delta)\ln2]$. Appendix B's single-use estimate holds throughout the displayed range, since $\Delta\ln(e/\Delta^2)$ increases up to $1/32$ on this range and its value there is less than $1/4\le a/2$.

\sub{Choice of block in the finite comparison.} In Fig.~2b, the peak of $(D/x-B/x^2)/\ln2$ is at $2B/D=12/(7\ln7)$. Dividing this location by $\Delta=1/2048$ gives approximately $1804.2$. The block of $1805$ uses is chosen near this point. The finite certificate does not assume this integer is optimal.
\newpage
\head{2\quad A classification for binary environment observations}

Let $P_0,P_1$ be distributions on a fixed finite alphabet. Define the complementary pair $(G,M)$ by the isometry
\[
 |x\rangle\longmapsto\sum_y\sqrt{P_x(y)}\,|x,y\rangle_B|y\rangle_E ,
 \qquad x\in\{0,1\}.
\]
Thus $M$ measures in the computational basis and reports a noisy observation of the result. The receiver retains coherence within each observed outcome. With $a=1-v$ take the orthogonally flagged channels
\[
 \N=aG\oplus v\Tr,\qquad \N^c=aM\oplus v\id .
\]
Here the trace branch prepares a fixed erasure symbol. The example in Section 1 has $P_0=(p,1-p)$ and $P_1=(1,0)$. The three nonzero receiver basis vectors on the $G$ branch and one erasure symbol suffice.

On a common outcome $y$ the receiver's local filter is
$\mathrm{diag}(\sqrt{P_0(y)},\sqrt{P_1(y)})$. An exclusive outcome projects onto one basis state. Throughout, agreement on common support means equality of the actual masses on each shared letter, without renormalizing.

Define the exclusive masses, the smaller exclusive mass and the distance parameter by
\[
 e_i=\sum_{y:P_{1-i}(y)=0}P_i(y),\qquad
 \eta=\min(e_0,e_1),\qquad \delta=a(1-\eta)-v .
\]
\textbf{Theorem 1.} The channel is antidegradable exactly when $\delta\le0$, and precisely then its quantum capacity is zero. If the laws agree on their common support, $\Q=\max(\delta,0)$ and one use attains the rate. Otherwise, for fixed laws as $\delta\downarrow0$ from above,
\[
 \Q=\Theta(\delta^2),\qquad \ln(1/q_n)=\Theta_n(1/\delta)\quad(n\text{ fixed}).
\]
The implicit constants may depend on the two laws. When $\eta=1$ there is no positive side. In the quadratic case a block of $O(1/\delta)$ uses suffices for a constant fraction of capacity. For a sufficiently small constant $c>0$, all lengths up to $c\ln(1/\delta)$ capture a vanishing fraction.

\textbf{Theorem 2.} For the one-sided observation in Section 1, put $q=1-p$, $0<p<1$, $0<\Delta\le1/3$ and $U=\min\{\Delta,p\Delta^2/q\}$. Then
\[
 \frac{U}{4(1+2/\ln2)}\le\Q\le \frac{3U}{\ln2}.
\]
The constants are independent of both parameters. At $p=0$ the capacity is zero and at $p=1$ it is $\Delta$ in this range. The crossover occurs for $1-p$ of order $p\Delta$.

\sub{Antidegradability.} Suppose $v\ge a(1-\eta)$. On the observation branch split off mass $\eta$ from each input's exclusive outcomes by random thinning. For those outcomes prepare $|x,y\rangle$ and otherwise erase. The remaining filters have total effect $(1-\eta)I$. For $\eta<1$, on the identity branch run that residual instrument, normalized by $1-\eta$ in probability, with probability $a(1-\eta)/v$ and erase otherwise. For $\eta=1$ simply erase this branch. Forgetting the split gives exactly $\N$. Positive capacity on the other side excludes antidegradability.
\newpage
\head{3\quad Two classical observations per quantum input}

Purify any $n$-site input with reference $R$. Then $2J_n=I(R:B^n)-I(R:E^n)$. Replace receiver outputs by environment outputs from left to right. At site $i$ let $Y$ comprise the earlier environments and later receiver outputs, and let $Z$ contain their complementary partners. Before applying the local channel the state on $RA_iYZ$ is pure. The chain rule and the independent branch give the $i$th difference
\[
 a I(R:G_i|Y)-a I(R:M_i|Y)-v I(R:A_i|Y).
\]
Write $X$ for the computational measurement of $A_i$. Two identities are central.
\begin{align*}
 I(R:A_i|Y)-I(R:G_i|Y)&= I(R:M_i|G_iY)=I(R:M_i|Z),\\
 I(R:A_i|Y)&=I(R:X|Y)+I(R:X|Z).
\end{align*}
The first uses the local isometry and pure-state duality. Only after tracing out $G_i$ in the last term can we use the classical observation model. For the second, the left side equals $S(R|Y)+S(R|Z)$. Conditioned on each nonzero outcome of the rank-one measurement, $RYZ$ is pure and its two conditional entropies cancel. Consequently
\begin{equation}
 2J_n=\sum_{i=1}^n\sum_{W=Y,Z}
 \left[(a-v)I(R:X|W)-a I(R:M_i|W)\right].
 \label{eq:tel}
\end{equation}
The conditioning systems can have arbitrary dimension. Measuring either could change the difference. Instead we compare the two information terms at each fixed quantum system $W$.

\sub{A shared function for both information terms.}
Fix one summand and let $A$ be the subnormalized $RW$ block for $X=0$, $\Omega$ the total $RW$ state and $\pi=\Tr_R$. Write
\[
 g(s)=\Tr(A-s\Omega)_+-\Tr(\pi A-s\pi\Omega)_+ .
\]
The variational formula for positive-part trace gives $g\ge0$. The difference of negative-part traces gives the same function since traces cancel. Using $0\le A\le\Omega$ gives $g(s)\le\min(s,1-s)$ on $[0,1]$ and zero elsewhere.

For $0\le C\le\Omega$ write $d(C)=D(C\Vert\Omega)-D(\pi C\Vert\pi\Omega)$ with $D(C\Vert\Omega)=\Tr C(\ln C-\ln\Omega)$. Frenkel's integral formula \cite[Thm.~6]{fr} gives
\begin{equation}
 d(A)=\int_0^1 g(s)\,\frac{ds}{s} .\label{eq:fren}
\end{equation}
Indeed the trace correction cancels. In the negative-part integral for $(1-t)A+t\Omega$ with weight $1/(|t|(t-1)^2)$ only $t<0$ contributes. Set $s=-t/(1-t)$ to obtain (\ref{eq:fren}). The formula applies on the support of $\Omega$, including singular blocks. See also \cite{ht}.
\newpage
\head{4\quad A bound uniform over all block lengths}
Each outcome $y$ has block $C_y=P_1(y)\Omega+(P_0(y)-P_1(y))A$. The conditional information is $\sum_y d(C_y)$, by expanding $I(RW:M_i)-I(W:M_i)$. The terms containing $\ln\Tr C_y$ cancel. Set $D_y=P_0(y)-P_1(y)$ and $m_y(s)=P_1(y)+sD_y$. For $D_y\ne0$ the difference function for $C_y$ is $|D_y|g((s-P_1(y))/D_y)$, using negative parts when $D_y<0$. Changing variables in (\ref{eq:fren}) gives
\[
 I(R:M_i|W)=\int_0^1\frac{g(s)K(s)}{s(1-s)}\,ds,\qquad
 K(s)=s(1-s)\sum_y\frac{D_y^2}{m_y(s)}
     =1-\sum_{P_0P_1>0}\frac{P_0(y)P_1(y)}{m_y(s)} .
\]
Null letters are omitted. For $X$ itself $K=1$. Thus each summand of (\ref{eq:tel}) equals
\begin{equation}
 \int_0^1\frac{g(s)}{s(1-s)}
       [\delta-a(K(s)-\eta)]\,ds .\label{eq:main}
\end{equation}
The continuous endpoint values of $K$ are $e_0,e_1$. Concavity gives $K\ge\eta$, proving the zero side. If the laws agree on their common support, $K=\eta$. For $\delta>0$ the bound $I(R:A_i|Y)\le2\ln2$ gives $\Q\le\delta$, attained by one maximally mixed qubit since the environment either identifies the input bit or gains no information about it.

Otherwise $K$ is strictly concave. With $c=2(K(1/2)-\eta)>0$, the two chords imply $K(s)-\eta\ge c\min(s,1-s)$. Since $g(s)/(s(1-s))\le2$, (\ref{eq:main}) is at most $4\int_0^{1/2}[\delta-acs]_+ds\le2\delta^2/(ac)$ for $\delta>0$. There are $2n$ summands and the left side of (\ref{eq:tel}) is $2J_n$.

\sub{Uniformity when the observation also varies.}
In Theorem 2, $K(s)=q(1-s)/(1-qs)$. With $x=1-s$ the bracket in (\ref{eq:main}) becomes $(p\Delta-qvx)/(p+qx)$. Each integral is at most
\[
 2\int_0^{p\Delta/(qv)}\frac{p\Delta-qvx}{p}\,dx
 =\frac{p\Delta^2}{qv}.
\]
Together with $\Q\le\Delta$ from (\ref{eq:tel}) and $v\ge1/3$ this proves the stated upper bound.

\sub{Width of the positive region.}
For $p=1/3$ the condition $\Delta>aK(s)$ is exactly $1-s<\Delta/(1-\Delta)$. At $\Delta=0.2$ the interval begins at $s=3/4$ as in Fig.~3. The function $g$ can depend on the entire state of the other sites, so this argument bounds the possible contribution even when the optimum changes with block length.
\newpage
\head{5\quad A single excitation achieves the quadratic power}

Relabel the inputs so that $e_1=\eta$. For $m$ uses take the equal mixture of
\[
 |V\rangle=|0\rangle^{\otimes m},\qquad
 |W_m\rangle=m^{-1/2}\sum_{j=1}^m |0\cdots 1_j\cdots0\rangle .
\]
On each side call the support of the vacuum output the background. Inside it the likelihood of the excitation relative to the vacuum is a sample mean. At the receiver the individual variable is $U\sim{\rm Ber}(v)$, since the excitation survives in the background only when erased. At the environment it is $Z=P_1(y)/P_0(y)$ with probability $aP_0(y)$ for $P_0(y)>0$, and zero on the identity branch. In particular
\[
 \E U=v,\qquad \E Z=a(1-\eta)=v+\delta .
\]
To see why likelihoods suffice, consider a cross term between two different excitation sites. A measurement or erasure of either differing bit kills the coherence on the corresponding output. When a cross term survives, both its ket and bra are outside the background because the local coherent branch distinguishes the two basis states. The output is therefore block diagonal between the background and its complement. Only the excitation contributes to the latter block.

The two pure letters have the same entropy on the two complementary outputs. Subtracting their output Holevo informations and expanding the common background thus gives
\begin{equation}
 J_m=\E\phi(\overline U)-\E\phi(\overline Z),\quad
 \phi(y)=-\frac{1+y}{2}\ln\frac{1+y}{2}+\frac y2\ln y+\frac{1-y}{2}\ln2 .
 \label{eq:mean}
\end{equation}
Here the exterior contribution to each Holevo information is the excitation probability mass there times $(\ln2)/2$, which accounts for the last term in $\phi$. Bars denote means of $m$ independent copies within each law. We use $\phi''(y)=1/[2y(1+y)]$ and $-\phi'(y)\ge(\ln2)/2$ for $0<y\le1$. Integrating $\phi''(y)\le1/(2y)$ and using $\ln u\le u-1$ gives
\[
 \phi(y)-\phi(f)-\phi'(f)(y-f)\le (y-f)^2/(2f)\qquad(f>0,\ y\ge0).
\]
For $\delta>0$, Jensen's inequality at the receiver and this bound at the environment imply
\[
 J_m\ge\frac{\delta\ln2}{2}-\frac{B}{2m},
 \qquad B=\frac{\sum_{y:P_0(y)>0}P_1(y)^2/P_0(y)}{1-\eta}.
\]
Choosing $m=\lceil 2B/(\delta\ln2)\rceil$ gives $q_m\ge\delta/(4m)$.

For Theorem 2 couple $\overline U$ to a mean $F$ of Bernoulli$(a)$ trials by common uniforms. Then $\overline U\le F$ and $\E(F-\overline U)=\Delta$. Retain each success in $F$ independently with probability $p$ and rescale by $1/p$. This gives $\overline Z$ with conditional mean $F$ and variance $Fq/(mp)$. For $F=0$ the cost is zero. Hence $J_m\ge\Delta\ln2/2-q/(2mp)$. Take $m=\lceil 2q/(p\Delta\ln2)\rceil$ to prove Theorem 2.
\newpage
\head{6\quad A converse at fixed block length}

Suppose the laws differ on their common support and relabel so that $e_1=\eta$. Split mass $\eta$ from the outcomes exclusive to each input, as in Section 2. The split flag is sampled from the observed letter alone. It specifies perfect readout with probability $\eta$ and a residual observation $L$ with probability $1-\eta$, independently of the input. The two columns $L_0,L_1$ are distinct and $\mathrm{supp}(L_1)\subseteq\mathrm{supp}(L_0)$. For $W=Y,Z$,
\[
 I(R:M_i|W)=\eta I(R:X|W)+(1-\eta)I(R:L_i|W).
\]
Put $b=a(1-\eta)=v+\delta$. Assume $\delta>0$ and $v>0$. Write $L^n$ for the classical output obtained by applying the residual observation at every site.

\sub{Two chain rules.}
In (\ref{eq:tel}) the two positive terms sum to $\delta I(R:A_i|Y)\le2\delta S(R)$ per site. For the costs conditioned on $Y$, keep the event that all earlier environments have residual observations and all later receivers see erasures. Refining earlier flags by the split leaves conditional information unchanged, since it only adds randomness given the available letters. The event has probability $b^{i-1}v^{n-i}\ge v^{n-1}$. Its contribution before weighting is $I(R:L_i|L_{<i})$.

For $Z$ the earlier systems are receivers and the later ones environments. Keeping earlier erasures and later residual observations gives $I(R:L_i|L_{>i})$ with weight $v^{i-1}b^{n-i}\ge v^{n-1}$. The forward and reverse sums each equal $I(R:L^n)$. Both are present in (\ref{eq:tel}). Dividing by two gives
\begin{equation}
 J_n\le n\delta S(R)-b v^{n-1} I(R:L^n).
 \label{eq:fixed}
\end{equation}

\sub{Extracting a qubit reference.}
Put $t=1-\lambda_{\max}(\rho)$. A local instrument on the spectral purification's reference produces equiprobable pairs of orthogonal input eigenvectors in coherent superposition with a reference qubit, with total success probability $\min(2t,1)$. For $t\le1/2$ pair each smaller eigenvalue with an equal mass from the largest. Otherwise partition a circle of circumference one into eigenvalue intervals and pair opposite points. They fall in distinct intervals almost surely. If the resulting unordered pair has weight $w_{ij}$, use a Kraus operator mapping reference labels $i,j$ to distinct qubit labels with amplitudes $\sqrt{w_{ij}/(2\lambda_i)}$ and $\sqrt{w_{ij}/(2\lambda_j)}$, zero elsewhere. The used weights do not exceed the available masses. Complete the instrument by failure if necessary.

Retain the pair label. By data processing and the chain rule, $I(R:L^n)$ is at least the success probability times the average mutual information on successful pairs. The following bound is uniform over the pair and the choice of eigenbasis.
\newpage
\head{6 continued\quad An information bound for the residual observation}

For a real left inverse $H$ of the two-column stochastic matrix $L$, set
\[
 d_y=\sum_{i=0}^1 |H_{iy}|,\qquad
 c_i=\sum_y L(y|i)d_y^2,\qquad
 B_n=\tfrac12(c_0+c_1)\max(c_0,c_1)^{n-1}.
\]
On a successful pair, full computational readout of the input string $x$ leaves a pure conditional reference $\rho_x$ with probability $p_x$ and average $I/2$. Thus $p_x\le1/2$ since $p_x\rho_x\le I/2$. The centred blocks $A_x=p_x(\rho_x-I/2)$ satisfy $\sum_x\|A_x\|_1=1$.

Let $r_z,\sigma_z$ be the probabilities and conditional states after the residual observations. Their centred blocks are $C_z=r_z(\sigma_z-I/2)=\sum_x L^{\otimes n}(z|x)A_x$. Invert the classical map, use the triangle inequality and then Cauchy--Schwarz to get
\begin{align*}
 1&\le\sum_z\Big(\prod_j d_{z_j}\Big)\|C_z\|_1,\\
 1&\le\Big(\sum_x p_x\prod_j c_{x_j}\Big)
       \Big(\sum_z r_z\|\sigma_z-I/2\|_1^2\Big).
\end{align*}
In the first factor the weights sum to one and none exceeds $1/2$. Hence it is bounded by half the sum of the two largest products over distinct strings. These are $c_*^n$ and $c_*^{n-1}\min(c_0,c_1)$ for $c_*=\max(c_0,c_1)$, giving $B_n$. On a successful pair, Pinsker's inequality gives
\[
 \sum_z r_zD(\sigma_z\Vert I/2)\ge
 \tfrac12\sum_z r_z\|\sigma_z-I/2\|_1^2\ge\frac1{2B_n}.
\]
Restoring the success probability, we obtain the following bound and define the associated exponent
\[
 I(R:L^n)\ge\frac{\min(2t,1)}{2B_n},\qquad
 \lambda_n=\frac{b v^{n-1}}{n\delta B_n}.
\]
For $t\ge1/2$, (\ref{eq:fixed}) precludes positive coherent information if $\lambda_n\ge2n\ln2$. For $t\le1/2$ insert $S(R)\le t\ln(e(2^n-1)/t)$ and maximize. Thus
\begin{equation}
 q_n\le\frac{(2^n-1)\delta}{\ln2}\,e^{-\lambda_n}
 \quad\text{if }\lambda_n\ge2n\ln2.
 \label{eq:short}
\end{equation}
For $u=(1-\eta)/(2-\eta)$, any $0<\gamma<1/\ln(c_*/u)$ gives $q_n=o(\delta^2)$ uniformly for $n\le\gamma\ln(1/\delta)$. Indeed $v=u+O(\delta)$, so $\lambda_n$ grows at least as a positive power of $1/\delta$ on this range, whereas $2^n$ grows at most polynomially.

Conversely the diagonal input of bias $t$ gives $J_1=\delta h(t)-b I(X:L)$. Using $I(X:L)\le tD(L_1\Vert L_0)$ and optimizing yields
\[
 q_n\ge q_1\ge\delta\log_2(1+\exp[-bD(L_1\Vert L_0)/\delta]).
\]
The first inequality follows by taking product inputs. Together with Sections 2, 4 and 5 this proves Theorem 1.
\newpage
\head{7\quad A classical upper bound at every noise strength}

The two terms in (\ref{eq:tel}) admit an operational comparison that does not require taking a critical limit. For a classical prior $\Pr(X=0)=s$, let
\[
 f(s)=(a-v)h(s)-a I_s(X:M).
\]
Let $\underline f$ be the greatest convex minorant on $[0,1]$. Define
\[
 C_{\rm diag}=\frac{1}{\ln2}\max_{0\le s\le1}\{f(s)-\underline f(s)\}.
\]
This is the best one-use private information with an arbitrary classical auxiliary selecting diagonal input states. Indeed the receiver can identify $X$ on the $G$ branch, and the environment sees $X$ on its identity branch. If the auxiliary selects priors $s_j$ with probabilities $w_j$ and mean $s$, the private information in nats is $f(s)-\sum_j w_j f(s_j)$. Two priors suffice by the chord construction.

\textbf{Theorem 3.} For the channels in Section 2, with unassisted private classical capacity $\mathcal P$ in bits per use,
\[
 \boxed{\quad \Q\le C_{\rm diag}\le\mathcal P\le2C_{\rm diag}.\quad}
\]

\sub{Proof.} For any block $0\le A\le\Omega$ used in Section 3, the function $H(s)=\Tr(A-s\Omega)_+$ is convex, equals $\Tr A-s$ below zero and vanishes above one. Its distributional second derivative is a probability law $\mu$ supported on $[0,1]$, with $H(s)=\int(u-s)_+d\mu(u)$. Define $\nu$ similarly after $\pi$. The two means agree since partial trace preserves $\Tr A$, and $H\ge H_\pi$, so $\int b\,d\mu\ge\int b\,d\nu$ for every continuous convex $b$, by piecewise-linear approximation.

Direct differentiation gives $-f''(s)=[a-v-aK(s)]/[s(1-s)]$. Thus (\ref{eq:main}) equals $\int f\,d\nu-\int f\,d\mu$ by integration by parts. For endpoint singularities first continue $f$ by tangents outside $[\epsilon,1-\epsilon]$ and then take $\epsilon\downarrow0$. The approximants converge uniformly since the derivative grows at most logarithmically, and $g(s)\le\min(s,1-s)$ dominates the integral. Using $b=\underline f$ bounds the difference by $(\ln2)C_{\rm diag}$. Summing (\ref{eq:tel}) proves the first inequality.

The second follows by diagonal encoding \cite{dev}. For an arbitrary classical message register $R$ correlated with an $n$-site input, purify the joint state with an extra register retained in $Z$ at every site. The same two identities hold because the enlarged global state is pure. The telescoping sum now equals the private information difference itself, with no factor of two on the left. Each of the $2n$ terms has the preceding bound. Regularizing proves the last inequality. No joint measurement implementing all binary tests has been assumed.

\sub{Consequence.} In the quadratic regime, (\ref{eq:main}) bounds the private capacity by twice the same quadratic upper estimate. Thus $C_{\rm diag}$, $\mathcal P$ and $\Q$ all scale as $\delta^2$. A single-use private information quantity recovers the order of the quantum rate even though $q_n/C_{\rm diag}\to0$ for every fixed $n$. This is a comparison of information quantities, without a claim that one physical use achieves reliable private transmission.
\newpage
\head{8\quad Sharp constants for the classical bound and a code family}

Assume fixed finite laws in the quadratic case. Call $i$ active if $e_i=\eta$. Put
\[
 a_c=1/(2-\eta),\quad u=1-a_c,\quad
 d_i=\sum_{P_{1-i}>0}P_i^2/P_{1-i}-(1-\eta),\quad
 d=\min_{i\ {\rm active}} d_i .
\]
Only active indices enter the minimum. By strict concavity the inward derivative $d_i$ of $K$ at each active endpoint is positive, as also follows by differentiating Section 4. Let $g_*=\max_{0<y<1}y(-\ln y-1+y)$. Write $Q_W$ for the supremum of rates of mixtures of the vacuum and a pure single excitation with arbitrary amplitudes, length and mixing probability, taking either active symbol as the excitation. Define
\[
 \phi_t(z)=-(1-t+tz)\ln(1-t+tz)+tz\ln z-t(1-z)\ln t ,
 \quad D_t=-\phi_t'(u),\quad B_t=\tfrac12 a_c d\,\phi_t''(u).
\]
\textbf{Theorem 4.} In bits per use,
\[
 \lim_{\delta\downarrow0}\frac{Q_W}{\delta^2}
 =\max_{0<t<1}\frac{D_t^2}{4B_t\ln2}
 \ \le\ \liminf\frac{\Q}{\delta^2}
 \ \le\ \limsup\frac{\Q}{\delta^2}
 \ \le\ \lim_{\delta\downarrow0}\frac{C_{\rm diag}}{\delta^2}
 =\frac{2g_*}{a_c d\ln2}.
\]
Within this family, $m\delta\to0$ gives a vanishing fraction of capacity uniformly in the mixing probability and amplitudes. Equal weights with $m\sim 2B_t/(D_t\delta)$ attain the displayed lower coefficient for a maximizing $t$ and a minimizing active index.

\sub{Classical coefficient.}
Write $F(x)$ for $f$ at inward distance $x$ from an active endpoint. Then $F(0)=0$ and
\[
 F''(x)=-\delta/x+a_c d_i+O(\delta+x).
\]
The slope $F(x)/x$ has derivative with numerator $xF'(x)-F(x)=\int_0^x zF''(z)\,dz$. This numerator first decreases and then increases to a zero at $b=2\delta/(a_c d_i)+O(\delta^2)$. Indeed $K$ increases locally and is strictly above $\eta$ away from active endpoints. Replace $F$ by its chord to $b$ on each such interval. The result lies below $f$ by the slope test and is convex by tangency and the sign of $f''$ on the remaining interval. Every convex minorant lies below these chords. Uniformly for $0\le y\le1$, integrating twice gives
\[
 F(by)-yF(b)=\delta b\,y(-\ln y-1+y)+O(\delta^3).
\]
Maximizing proves the claim. The interior maximizer satisfies $\ln y=2y-2$.

\sub{Example.} For $p=1/3$, $a_c d=1$ and $u=1/2$. Already $t=1/4$ gives $D_t=(\ln7)/4$ and $B_t=3/14$. Thus the lower coefficient is at least $7\ln^2(7)/(96\ln2)>0.398$, while the upper coefficient is below $0.468$. This construction asymptotically guarantees over $85\%$ of the quantum capacity.
\newpage
\head{9\quad The rate at a prescribed block length}

Let $w_j$ be squared amplitude moduli with sum one, $\sigma=\sum w_j^2$ and $0<t<1$ the probability of the excitation. Relabel the active excitation as 1. By the same orthogonal block calculation as in Section 5,
\[
 J_m=\E\phi_t(F_v)-\E\phi_t\Big(\sum_j w_j Z_j\Big),\qquad
 F_p=\sum_j w_j U_j(p),\qquad U_j(p)\sim{\rm Ber}(p)
\]
with independent trials. Put $b=v+\delta$. In law $Z_j=U_j(b)L_j$ with independent factors, where $L$ takes $P_1/P_0$ with mass $P_0/(1-\eta)$ on each common letter, with remaining mass at zero. This is possible since $e_0\ge\eta$. Then $\E L=1$ and $\operatorname{Var}L=d_1/(1-\eta)>0$.

Set $\theta=t(1-t)$. On the bounded range of both sums, $\phi_t''(z)=\theta/[z(1-t+tz)]\ge c\theta$. Conditioning on the trials and using strong convexity shows that the second expectation exceeds $\E\phi_t(F_b)$ by at least $c'\theta\sigma$, since the expected conditional variance is $b\sigma\operatorname{Var}L$. Constants below depend only on the fixed laws.

For $G(p)=\E\phi_t(F_p)$ and $v\le p\le b$, differentiating the product probabilities gives, with $F_{-j}=F_p-w_jU_j(p)$ and $z=(1-t)/t$,
\begin{align*}
 -G'(p)&=t\int_0^1\sum_{j:w_j>0} w_j\E\ln(1+z/(F_{-j}+r w_j))\,dr\\
 &\le(t/p)\int_0^1\E[F_p\ln(1+z/(rF_p))]\,dr
 \le t\int_0^1\ln(1+z/(rp))\,dr .
\end{align*}
The first bound uses $F_{-j}+rw_j\ge r(F_{-j}+w_j)$ and conditioning on success. The second uses concavity with value zero at zero. The integral for $z/p=h$ is $(1+h)\ln(1+h)-h\ln h$. As $p$ stays away from zero,
\[
 J_m\le C\delta\theta\ln(e/\theta)-c'\theta\sigma,\qquad
 [J_m]_+\le C'\delta\exp[-c''\sigma/\delta]
\]
by optimization in $\theta$. Since $\sigma\ge1/m$, this proves the short-length claim. Any sequence attaining a positive fraction of $\delta^2$ per use has $m\delta$ bounded above and away from zero, $t$ bounded away from both endpoints, and $\sigma=O(\delta)$.

On such sequences Taylor expansion about each mean gives
\[
 J_m=D_t\delta-\tfrac12 a_c d_1\phi_t''(u)\sigma+o(\delta).
\]
Indeed the variance difference per trial at onset is $a_c d_1$. The fourth centered moments are $O(\sigma^2)$ by independence and boundedness. Outside a fixed neighborhood of the means this controls the bounded remainder, and inside it the third absolute moments are $O(\sigma^{3/2})$. Equal weights minimize $\sigma$. Write $Q_{W,m}$ for the same optimization as $Q_W$ at exactly $m$ uses. For $m\delta\to x\in(0,\infty)$ this proves
\begin{equation}
 \lim\frac{Q_{W,m}}{\delta^2}
 =\frac{1}{\ln2}\max_{0\le t\le1}\left\{\frac{D_t}{x}-\frac{B_t}{x^2}\right\} .
 \label{eq:profile}
\end{equation}
Use continuous endpoint values. The maximum is positive because $D_t/B_t\to\infty$ as $t\downarrow0$. The upper bound follows along any near-maximizing sequence by the preceding compactness argument, the lower bound by equal weights. Maximizing over $x$ proves Theorem 4 since $D_t^2/B_t$ vanishes at both ends.
\newpage
\head{10\quad How a rare outcome changes the critical law}

The fixed-law hypothesis has quantitative content even with only three outcomes. Write $\Delta=2a-1$ throughout this section.

\textbf{Theorem 5.} Let $0<\Delta\le1/64$, $8\Delta\le r\le1/8$, $0<h\le1$ and set
\[
 P_0=(1/2,1/2-r^2h,r^2h),\qquad P_1=(0,1-r,r).
\]
Here $\delta=\Delta$. Uniformly over these parameters the qubit channel with six receiver dimensions satisfies
\[
 \boxed{\qquad \Q=\Theta(h\Delta^2).\qquad}
\]
If $r\ln(1/h)$ stays bounded, every fixed $n$ has $\ln(1/q_n)=\Theta_n(1/\Delta)$ with constants depending only on this bound and $n$.

\sub{Proof.} Here $e_0=1/2$ and $e_1=0$. Keeping the last outcome alone in the squared-difference formula for $K$ gives
\[
 K(1-x)\ge\frac{x(1-x)(1-rh)^2}{h(1-x)+x/r}.
\]
At $x_0=16h\Delta\le1/4$ this exceeds $2\Delta$ since the denominator is at most $3h$. Concavity and $K(0)=1/2$ exclude all $x\ge x_0$ from positive contributions in (\ref{eq:main}). Thus $\Q\le 32h\Delta^2/\ln2$. The moment $B$ in Section 5 is at most $3+1/h$, giving the matching lower bound. In Section 6, coarsening to the first outcome versus the rest gives the same invertible two-column matrix for all parameters. Its left inverse bound suffices by data processing. Finally $D(P_1\Vert P_0)\le C+r\ln(1/h)$ by direct substitution. These estimates give the fixed-length statement.

\sub{Consequences.} Take $r=8\Delta$. Choosing $h=\Delta^\gamma$ gives every power $2+\gamma$ for $\gamma\ge0$. Even $h=\exp(-1/\sqrt{\Delta})$ preserves the fixed-length exponential order while giving a regularized rate smaller than every power. The parameter $\Delta$ is the observable imbalance of branch probabilities. It need not equal distance to the set of zero-capacity channels in a channel norm.

There are also two-sided real analytic examples. Take $\Delta=\tau^3$, $r=\tau^2$ and $h=\tau^{2k}$ for integer $k\ge0$, near $\tau=0$. The branch amplitudes and the large-outcome amplitudes have analytic square roots. For the last outcome use amplitudes $\tau^{2+k}$ and $\tau$ on inputs 0 and 1. On the positive side these give exactly the specified channel. On the negative side the signs can be absorbed by a receiver unitary, so capacity is zero by Theorem 1. At zero the last letter vanishes. For $\tau\downarrow0$,
\[
 \Q=\Theta(\tau^{6+2k}),\qquad \ln(1/q_n)=\Theta_n(\tau^{-3}).
\]
For any prescribed finite Taylor order, two sufficiently large distinct $k$ give identical channel derivatives through that order and different onset powers, with the same erasure schedule.
\newpage
\head{11\quad A moment criterion for fixed countable observations}

Take fixed countable laws of finite Shannon entropy, differing on their common support. The flags give finite output entropies for every finite block. For each active $i$ let $L_i=P_i/P_{1-i}$ on the common letters and sum only over those letters. Minimize over active indices in $T$ and positive integers in $M$. Define
\[
 T_i(m)=\sum_y P_i(y)\min\{L_i(y)/m,1\},\quad
 T(m)=\min_i T_i(m),\quad
 M(z)=\min\{m:T(m)\le z\}.
\]
\textbf{Theorem 6.} The zero-capacity boundary is still $\delta=0$, with transmission exactly for $\delta>0$. For constants $0<c<C$ depending on the fixed laws and sufficiently small positive $\delta$,
\[
 \frac{c\delta}{M(c\delta)}\le\Q\le \frac{C\delta}{M(C\delta)} .
\]
In particular $\Q=\Theta(\delta^2)$ if at least one active $i$ has $\sum_y P_i(y)L_i(y)<\infty$, and $\Q=o(\delta^2)$ otherwise. If for some active $i$ the residual divergence $D(L^{\rm res}_i\Vert L^{\rm res}_{1-i})$ after Section 6's split is finite, $\ln(1/q_n)=\Theta_n(1/\delta)$ for each fixed $n$.

\sub{Finite reductions.} Merge all letters beyond a cutoff into one tail letter. The finite receiver can simulate the original receiver by refining this flag with diagonal Kraus operators having entries $\sqrt{P_i(k)/P_i({\rm tail})}$ on the tail qubit and recording $k$ (complete unused directions arbitrarily). Conversely, replacing the entire tail by a distinct erasure flag is a finite degradation of the original receiver. Pass from the merged receiver to tail erasure one site at a time, retaining all flags. In $J_n=I(R:B^n)-S(R)$ each loss is the conditional mutual information of the discarded qubit with $R$ given its flag and the other outputs. It vanishes off the tail and is at most $2\ln2$ on it. Thus the gap per use is at most $2\ln2\max_i P_i({\rm tail})$, uniformly in $n$ and the input. Both operational capacity and $\sup_n q_n$ lie between the same finite-channel capacities \cite{dev}, hence agree.

For the fixed-length claim, first split off the perfect branch, then merge only within the residual branch. Splitting an outcome with input-independent probabilities given that outcome is reversible by randomization and forgetting. Keep one distinguishing residual letter separate. The corresponding two-outcome left inverse is fixed. Section 6 applies with the same $\eta$ and uniformly bounded residual divergence by data processing.

\sub{Kernel scale.} At inward distance $x$ from active endpoint $i$ write $K_i(x)$ for $K$. Put mass $P_{1-i}(y)/(1-\eta)$ at $L_i(y)$ on the common letters and the remaining mass at zero, defining a random variable $V$ of mean one. The overlap formula gives
\[
 K_i(x)-\eta=(1-\eta)x(1-x)\E\frac{(V-1)^2}{1+x(V-1)}
 \asymp T_i(1/x)\quad(x\downarrow0).
\]
Indeed on $V\ge2$ the integrand including $x(1-x)$ is comparable to $V\min(xV,1)$. The bounded part costs $O(x)$ on either side. Both totals dominate a positive multiple of $x$ by nonconstancy and positive mean, using a bounded subset of positive mass.
\newpage
\head{12\quad From likelihood tails to the onset exponent}

\sub{Converse.} The merged kernels converge pointwise in the interior by the overlap formula of Section 4, since the merged tail contribution there tends to zero. Hence the integral upper bound
\[
 \Q\le 2\int_0^1[\delta-a(K(s)-\eta)]_+\,ds/\ln2
\]
passes to the limit by domination, using $a-v-aK$ before taking limits. The endpoint values follow by dominated convergence in the overlap formula. Strict concavity excludes positive contributions away from active endpoints for small $\delta>0$. Near one of them positivity requires $T_i(1/x)\le C_0\delta$. Thus $\lceil1/x\rceil\ge M(C_0\delta)$, giving the required upper estimate. For $\delta\le0$ the integral vanishes.

\sub{Achievability.} Choose $m=M(c_0\delta)$ for a small constant $c_0$ and take a minimizing active index as excitation. Section 5 applies by summing over flags, or by taking the merged limit since $|\phi(z)|\le C_1(1+z)$ and the likelihoods converge in mean for fixed $m$ (the expected tail contribution is at most the excitation tail mass). Replace $Z$ by $Z'=Z\,{\bf1}_{Z\le m}$. This lowers the achievable expression since $\phi$ decreases, and
\[
 \E(Z-Z')+\E (Z')^2/m=aT_i(m).
\]
The truncated mean exceeds $v+\delta/2$ and is bounded away from zero near onset. Section 5 bounds the Jensen cost by $O(c_0\delta)$, giving $J_m\ge c_1\delta$. For any fixed $\delta>0$ we may likewise take $m$ large since $T(m)\to0$. Finally $mT_i(m)\uparrow\sum_y P_i(y)L_i(y)$ by monotone convergence. The finite or infinite limit of $mT(m)$ gives the two cases in Theorem 6 by inversion.

\sub{A continuum of exponents.} Fix $0<\alpha\le1$. Take $P_0(0)=1/2$, $P_1(0)=0$ and for $k\ge1$ take
\[
 P_0(k)=c_0' 2^{-(1+\alpha)k},\qquad P_1(k)=c_1' 2^{-\alpha k}
\]
with normalizing constants. Here $e_0=1/2$, $e_1=0$, $\delta=2a-1$ and $D(P_1\Vert P_0)$ is finite. Only the erasure probability varies. Splitting at $k=\lfloor\log_2(mc_0'/c_1')\rfloor$, the tail contributes order $m^{-\alpha}$ to $T_1$, and the head contributes order $m^{-1}\sum_{1\le k\le\log_2 m}2^{(1-\alpha)k}$. Hence
\[
 \boxed{\quad \Q=
 \begin{cases}
 \Theta(\delta^{1+1/\alpha})&0<\alpha<1,\\
 \Theta(\delta^2/\ln(1/\delta))&\alpha=1,
 \end{cases}
 \qquad \ln(1/q_n)=\Theta_n(1/\delta)\quad(n\text{ fixed}).\quad}
\]
For these examples changing the argument of $M$ by a constant factor changes its order by at most a constant factor. Theorem 6 makes no such assumption for general tails.
\newpage
\head{13\quad How much of the upper bound does one excitation attain?}

\textbf{Corollary 7.} For the fixed laws of Theorem 6, suppose at least one active second moment is finite. Then the limits in Theorem 4 and the profile (\ref{eq:profile}) hold with the same definitions, allowing $d_i=\infty$ in the minimum. In both the finite and countable quadratic regimes the efficiency relative to the classical bound is
\[
 \lim_{\delta\downarrow0}\frac{Q_W}{C_{\rm diag}}
 =\frac{1}{4g_*}\max_{0<t<1}
 \frac{u t(1-t+tu)}{1-t}\left[\ln\frac{1-t+tu}{tu}\right]^2 .
\]
In particular, whenever $\eta=0$ in these regimes,
\[
 \liminf_{\delta\downarrow0}\frac{Q_W}{\Q}
 \ \ge\ \frac{7\ln^2 7}{192g_*}>0.85 .
\]
This guarantee applies to any fixed pair with the stated moment condition and at least one input having no exclusive outcomes. It does not require the two-outcome test of Section 1.

\sub{Proof.}
First partition the common alphabet into finitely many singletons and one remainder, merging exclusive letters separately for each input. This preserves the $e_i$ exactly. The receiver of the coarsened channel can refine the flag as in Section 11. Thus every fixed input's coherent information can only increase on coarsening. The same monotonicity holds for $C_{\rm diag}$ because the observation at the environment is coarsened. Once one unequal shared letter is isolated, the finite laws are in the quadratic case. For each active direction, the corresponding second moments increase to the original ones by Cauchy--Schwarz and convergence of the partial sums. The minima therefore converge to $d$. Applying the finite upper bounds first at each fixed partition and only then refining gives the desired upper limits for $Q_{W,m}$, $Q_W$, $\Q$ and $C_{\rm diag}$.

For a minimizing direction, the finite second moment makes the inward derivative of $K$ equal to $d$ by dominated convergence in Section 11. Consequently the expansion of Section 8 holds with $F''(x)=-\delta/x+a_c d+o(1)+O(\delta)$ as $x,\delta\downarrow0$. The entropy derivative identity follows by differentiating in the interior, where $m_y$ dominates both columns up to a constant. Taking the chord to $2\delta/(a_c d)$ gives the matching lower limit for $C_{\rm diag}$ even without identifying the exact contact point.

For fixed $t$ and equal weights, the Taylor estimate of Section 9 needs only finite variance. Indeed $Z_j$ can be coupled as $U_j(b)L_j$ with the same square-integrable $L_j$ at all parameters. The centred normalized sum $m^{-1/2}\sum_j(Z_j-b)$ differs in mean square by $o(1)$ from its counterpart at $b=u$, by coupling the Bernoulli trials and using independence. At $u$ the central limit theorem gives convergence in law with convergence of second moments, hence uniform integrability of the squares. The same argument applies to the receiver. The quadratic Taylor remainder divided by squared distance from the mean is bounded on the whole half-line for fixed $t$ and means near $u>0$, and tends uniformly to zero as the distance tends to zero. Uniform integrability makes its expected contribution $o(1/m)$. This proves the equal-weight lower profile and hence the optimum. Finally substitute $D_t=t\ln((1-t+tu)/(tu))$ and $\phi_t''(u)$ into Theorem 4. At $u=1/2$ take $t=1/4$. The dependence on $d$ cancels.
\newpage
\head{14\quad Coherent and incoherent preparations}

\textbf{Proposition 8.} For the finite channels of Section 2, let $\mathcal D$ denote complete dephasing in the computational basis. At every block length $n$,
\[
 \max_{\rho=\mathcal D^{\otimes n}(\rho)}J_n(\rho)=n(\ln2)q_1 .
\]

\sub{Proof.} A diagonal input specifies an arbitrary distribution on strings $X^n$. Conditional on a string, the receiver and environment have equal entropies by purity of the joint output. Each marginal is diagonal in a fixed basis, with classical outcomes $B^n$ and $E^n$. Thus $J_n=I(X^n:B^n)-I(X^n:E^n)$. Replace outputs from left to right as in Section 3. With $Y_i=(E_{<i},B_{>i})$ the $i$th difference is
\begin{align*}
 I(X^n:B_i|Y_i)-I(X^n:E_i|Y_i)
 &=I(X_i:B_i|Y_i)-I(X_i:E_i|Y_i)\\
 &=\E f\big(\Pr(X_i=0\mid Y_i)\big).
\end{align*}
The first line uses memorylessness conditioned on the local input. The second uses Section 7. Each term is at most $\max_s f(s)=(\ln2)q_1$ by Appendix A, and a product of optimizing diagonal inputs attains equality. This is the classical chain-rule argument applied to the full string as message. Allowing a separate stochastic encoder gives the different optimization $C_{\rm diag}$.

\sub{A control with the same populations.}
For the one-sided test, dephase the equal-amplitude excitation in a mixture of weight $t$ as in Section 9. Use $J_m^{\rm d}$ for the resulting coherent information and put $L_m(r)=\E\ln(1+{\rm Bin}(m-1,r))$. Then
\[
 J_m^{\rm d}-J_m=t\big[aL_m(ap)-vL_m(v)\big].
\]
Indeed the excitation lies outside the receiver's vacuum support with probability $a$ given excitation. Conditional on the flags there, it is a pure uniform superposition over all sites with an inconclusive test. The excitation site is necessarily inconclusive. Each remaining site is eligible independently with probability $ap$. Equivalently the squared norm for a flag pattern sums the diagonal contributions from all possible excitation sites, so its law can be sampled by choosing the site uniformly first. Dephasing increases the entropy by the logarithm of the number of eligible sites. For the environment the corresponding event has probability $v$ and the eligible sites are the erasures. In both outputs the vacuum background is unchanged.

For $K\sim{\rm Bin}(m-1,r)$ with $r>0$, Jensen's inequality applied to $1+K$ and its reciprocal gives
\[
 \ln(mr)\le L_m(r)\le\ln(1+(m-1)r),
 \qquad \E(1+K)^{-1}=\frac{1-(1-r)^m}{mr}.
\]
At the parameters of Appendix B, $a\ln(302)-v\ln(902)<-0.54$ bounds the bracket from above. Hence $J_m^{\rm d}/(m\ln2)<-10^{-4}$, whereas $J_m/(m\ln2)>0.85\Q$. Every one-site marginal is unchanged. This comparison does not rule out general separable inputs with local coherence.
\newpage
\head{Appendix A\quad Exact single-use optimization}

\textbf{Proposition 9.} For all finite laws of Section 2,
$q_1=\max_{0\le s\le1} f(s)/\ln2$ with $f$ from Section 7. In the fixed quadratic regime define
\[
 \kappa=\min_{i:\ e_i=\eta}\sum_{P_0P_1>0} P_i(y)\ln\frac{P_i(y)}{P_{1-i}(y)} .
\]
Then $\kappa>0$ and, retaining the actual branch weight $a$ in the exponent,
\[
 q_1\sim \frac{\delta}{\ln2}\exp(-a\kappa/\delta).
\]

\sub{Reduction to diagonal inputs.}
Fix the eigenvalues $t,1-t$ of the input, $0<t\le1/2$. Its zero population $s$ belongs to $[t,1-t]$. On outcome $y$ the normalized receiver state has determinant $t(1-t)P_0(y)P_1(y)/m_y(s)^2$. The flag entropies cancel. Thus
\[
 J_1=a\sum_{P_0P_1>0}m_y(s)\,H\!\left(
 \frac{2\sqrt{t(1-t)P_0(y)P_1(y)}}{m_y(s)}\right)-v h(t),
 \qquad H(c)=h\!\left(\frac{1-\sqrt{1-c^2}}{2}\right).
\]
For $z=\sqrt{1-c^2}$, $H''(c)=(\operatorname{arctanh}z-z)/z^3\ge0$ in the interior. Hence $mH(C/m)$ is convex in $m\ge C$ and nonincreasing since $H(0)=0$. Convexity in $s$ places a maximum at an endpoint, where the state is diagonal. Pure inputs give zero. For the one-sided test the only common mass $m=1-(1-p)s$ is smallest at $s=1-t$, so it suffices to excite symbol 1 with probability $t\le1/2$.

\sub{The exponent and prefactor.}
Use the residual laws $R_i$ of Section 6. At an active index $i$, $R_i$ is supported on the support of $R_{1-i}$ and $(1-\eta)D(R_i\Vert R_{1-i})$ equals the sum defining that index's candidate $\kappa_i$. Distinct residual laws give strict positivity. With prior $t$ on $i$, write $I_t$ for the residual mutual information. Then
\[
 (1-\eta)I_t=t\kappa_i-(1-\eta)D((1-t)R_{1-i}+tR_i\Vert R_{1-i})
 = t\kappa_i+O(t^2).
\]
At an inactive index an exclusive residual event contributes a positive multiple of $t\ln(1/t)$ to $I_t$, by retaining just its indicator. Therefore $\delta h(t)-a(1-\eta) I_t$ is negative near that endpoint for small $\delta$. On compact interior intervals $I_t$ is bounded away from zero. Near active endpoints positivity forces $t\le\exp(1-a\kappa_i/(2\delta))$ by $h(t)\le t\ln(e/t)$. The quadratic error above is then $o(\delta)t$. Maximizing $\delta h(t)-(a\kappa_i+o(\delta))t$ gives $\delta\ln(1+\exp[-a\kappa_i/\delta+o(1)])$ as an upper bound. Dropping the nonnegative divergence in the exact identity gives the matching lower bound. This proves the equivalence.
\newpage
\head{Appendix B\quad A finite comparison at one, two and 1,805 uses}

Set $p=1/3$, $\Delta=1/2048$ and $m=1805$. For the equal-amplitude state mixed with vacuum at excitation probability $1/4$, put $R_m=J_m/(m\ln2)$. We prove
\[
 0.398\Delta^2<R_m\le\Q<0.4682\Delta^2,\qquad R_m>0.85\Q,
\]
\[
 0.97\times10^{-485}< q_1/\Q <1.16\times10^{-485},\qquad q_2/\Q<10^{-14}.
\]

\sub{One use.}
By Appendix A take prior $t\le1/2$ on symbol 1. The information $I_t$ of the test satisfies $I_t\ge t\ln3-2t^2$ by bounding the mixture divergence by its chi-squared divergence. Concavity gives $I_t/t\ge 2I_{1/2}=h(1/3)>1/2$. Thus $t\ge\Delta^2$ gives $J_1\le t[\Delta\ln(e/\Delta^2)-a/2]<0$. On the remaining interval maximize the entropy minus the linear penalty $a(\ln3-2\Delta^2)t$. With $z=3^{-a/\Delta}$, the lower bound of Section 6 and this upper estimate give
\[
 \frac{\Delta z}{(1+z)\ln2}\le q_1\le\frac{\Delta z}{(1-2a\Delta)\ln2}.
\]
Here $\ln(1+z)\ge z/(1+z)$ and $\exp(2a\Delta)\le1/(1-2a\Delta)$. Use $z^2=3^{-2049}$ and $z<10^{-3}$ to check the stated ratios by squaring positive rational bounds.

\sub{Two uses.}
The residual matrix has columns $(1/3,2/3)^{\rm T}$ and $(1,0)^{\rm T}$. Its inverse has absolute column sums $1,2$, so $(c_0,c_1)=(3,1)$ and $B_2=6$ in Section 6. Hence $\lambda_2=av/(12\Delta)>42.66$. Equation (\ref{eq:short}) gives $q_2/\Q<3e^{-42.66}/(0.398\Delta\ln2)<10^{-14}$.
\sub{All lengths.}
For $F(x)=f(1-x)$,
\[
 F''(x)=-\Delta/x+\frac{1-2\Delta x}{(1-x)(1+2x)} .
\]
It changes sign once at $\Delta/(1-\Delta)$. Up to $3\Delta$ the second term is at least $(1-6\Delta^2)/(1+3\Delta)>r=0.9985$. Thus $xF'-F$ is positive at $3\Delta$ by integration, placing the contact point of Section 8 before $3\Delta$. There $F-G$ is convex for $G(x)=-\Delta x\ln x+rx^2/2$. Thus the chord gap of $F$ is bounded by that of $G$ on the same interval, hence by the maximum gap of $G$ above its convex minorant. Contact at $2\Delta/r$ gives $\Q/\Delta^2\le 2g_*/(r\ln2)<0.4682$. Indeed the interior root of $\ln y+2-2y=0$ lies in $(0.2031,0.2033)$ and $g_*=y(1-y)$ there.

\sub{Lower rate and rounding.}
For $A\sim{\rm Bin}(m,v)$ and $B\sim{\rm Bin}(m,a/3)$, Section 9 gives
\[
 R_m/\Delta^2=\frac{\E\phi_{1/4}(A/m)-\E\phi_{1/4}(3B/m)}{m\Delta^2\ln2}
 \ \in\ [0.3981220027,0.3981220028].
\]
Expand both sums with rational weights and $0\ln0=0$. Reduce each logarithm to $k\ln2+\ln z$, $1\le z\le2$. For $w=(z-1)/(z+1)$ sum $2w^j/j$ for odd $1\le j\le47$, rounding each term down to a multiple of $2^{-64}$. Add $25$ such units for an upper bound since the omitted tail is at most $9/(4\cdot49\cdot3^{49})<2^{-64}$. Use $z=2$ for $\ln2$ and rational interval arithmetic thereafter. We use the same rule in Sections 8, 13 and 14. For $e^{42.66}$ the sum of Taylor terms of degrees 0 to 100 gives a lower bound.
\newpage

\head{Appendix C\quad A four-group input near the capacity bound}
We keep $p=1/3$ in the channel. No auxiliary channel is used. Write $r_*$ for the smaller solution of $\ln r=2r-2$ and $x=1015061408641/10^{12}$.

\textbf{Proposition C.1.} There are inputs $\rho_m$ on $4m$ qubits, supported on at most 18 excitations, such that for $m=\lceil x/\Delta\rceil$,
\[
 0.4638315870121<
 \lim_{\Delta\downarrow0}\frac{J_{4m}(\rho_m)}{4m\Delta^2\ln2}
 \le\liminf_{\Delta\downarrow0}\frac{\Q}{\Delta^2}
 \le\limsup_{\Delta\downarrow0}\frac{\Q}{\Delta^2}
 \le \frac{2r_*(1-r_*)}{\ln2}<0.467152040 .
\]
In particular the limiting inferior fraction of capacity achieved exceeds $0.99289$. The upper bound follows from Section 8 by maximizing $g_*$. We prove the lower bound by separating the ordinary erasure gain from the entropy cost of the measurement.

\sub{C.1\quad Input.} Introduce four modes as coordinates for the input. Within each pair write $|j\rangle$ for occupations $(j,0)$ if $j\ge0$ and $(0,-j)$ otherwise. For $-9\le j,k\le9$ set
\[
 w(j,k)=P_{|j|,|k|}/[10^{12}c_j c_k],\qquad c_j=1+\mathbf1_{\{j\ne0\}} .
\]
The symmetric integer matrix $P$ is specified by its upper triangle, starting at index zero. Entries omitted at the right of each row are 1.
\begin{center}
\small
\begin{tabular}{r|l}
$i$ & $P_{i,i},P_{i,i+1},\ldots$\\ \hline
0 & 196115757470, 159531603708, 68974351456, 13945309019, 4408752994\\
1 & 131093953517, 54175334175, 15561507920, 1, 1002840185\\
2 & 21691005504, 6712944735, 1, 1, 215213357\\
3 & 1964897351, 1, 1, 1, 5612559\\
4 & 67086471, 1, 1, 1, 177918\\
5 & 1, 1, 1, 1, 1782\\
6--9 & all entries equal to 1
\end{tabular}
\end{center}
Start with diagonal $w$. For the following pairs of labels $u,v$, set both off-diagonal entries to $\sqrt{w(u)w(v)}$. Leave all other entries zero.
\[
 \begin{array}{ll}
 (4s,0),\ (0,4s) & s=\pm1,\\
 ((j+4)s,jt),\ (js,(j+4)t) & 1\le j\le5,\quad s,t=\pm1 .
 \end{array}
\]
The 22 pairs of labels are disjoint. Each gives a positive rank-one block and $\sum w=1$. Mix the two modes of each pair by the real Hadamard matrix divided by $\sqrt2$ (entries $\pm1/\sqrt2$). In the resulting four modes, encode occupation $l$ as the normalized equal superposition of all weight-$l$ strings on a separate group of $m$ qubits. This is an isometry for $m\ge18$. All coherences conserve total occupation.
\newpage

\head{C.2\quad From occupation numbers to coherent information}
For any fixed number $g$ of equal groups and fixed total cutoff $K$, purify the mode input as $\sum_j |j\rangle u_j$ in the physical mode basis, where $j$ is a multi-index and $u_j$ a reference vector. We take $m\Delta\to x\in(0,\infty)$. Let $\sigma$ be the state of the retained modes after splitting each mode equally with vacuum, before any test. This split is only a calculation of a limiting marginal. Let $d_i$ lower mode i with coefficient $\sqrt{j_i}$, $N_i=d_i^\dagger d_i$, $B_i=d_i\sigma d_i^\dagger$. In an eigenbasis of $\sigma$ with positive eigenvalues $\lambda_j$, put
\[
\begin{split}
 L(s,t)&=(\ln s-\ln t)/(s-t),\quad L(s,s)=1/s,\\
 A_i&=\Tr(\ln\sigma)(B_i-\{N_i,\sigma\}/2),\\
 V_i&=\sum_{j,k} L(\lambda_j,\lambda_k)
  \big(\lambda_j\lambda_k|(N_i)_{jk}|^2-|(B_i)_{jk}|^2\big).
\end{split}
\]
Traces with logarithms are taken on the support. We claim
\begin{equation}
 \lim_{\Delta\downarrow0}\frac{J_{gm}}{gm\Delta^2}
 =\frac2g\sum_{i=1}^g(A_i/x-V_i/x^2).                         \label{eq:modes}
\end{equation}

\sub{Ordinary erasure.} Given retained counts $q_i$ and $t_i=q_i/m$, the pure split into retained modes D, erased modes E and reference R has coefficients
\[
 X^{(m)}_{lh}=u_{l+h}\prod_i
  \sqrt{\frac{\binom{q_i}{l_i}\binom{m-q_i}{h_i}}{\binom m{l_i+h_i}}}
 \ \longrightarrow\
 X_{lh}=u_{l+h}\prod_i\sqrt{\binom{l_i+h_i}{l_i}t_i^{l_i}(1-t_i)^{h_i}} .
\]
On $[1/4,3/4]^g$ the convergence includes first derivatives by the falling factorial formula. The entropy of a marginal is continuously differentiable in the pure amplitudes, even at zero singular values. Indeed it is half the trace of $-s^2\ln s^2$ applied to the Hermitian dilation of the amplitude matrix, a function with continuous derivative at zero.

Write $F_m=S(D)-S(E)$ and F for its limit. The average of $F_m$ for independent binomial counts with success probability $a$ vanishes at $a=1/2$. Its derivative is the sum over groups of the mean one-step forward differences times m, with $m-1$ trials for the differentiated count. Uniformly for $1/2\le a\le(1+\Delta)/2$, this tends to $\sum_i\partial_i F$ at the half split by concentration and derivative convergence. The tails cost $O(m e^{-c m})$ since $|F_m|\le S(R)$. For the retained marginal $\sigma(t)$, differentiation gives
\[
 t_i\partial_i\sigma(t)=\{N_i,\sigma(t)\}/2-d_i\sigma(t)d_i^\dagger ,
\]
using $d_{D,i}X=\sqrt{t_i/(1-t_i)}\,d_{E,i}X$. The erased marginal uses $1-t$. Thus $\partial_i F=4A_i$ at the half split, and the ordinary gain is $2\Delta\sum_i A_i+o(\Delta)$.
\newpage

\head{C.3\quad The joint measurement cost}
For each pattern subtract $I(R:M|E)$ from the ordinary gain, since the environment also learns the test outcomes M. Set $v_l=\sum_h|h\rangle X^{(m)}_{lh}$ on ER,
\[
 Y=\sum_l v_lv_l^\dagger,\quad C_i=\sum_l l_i v_lv_l^\dagger,\quad \pi=\Tr_R .
\]
Under independent all-zero test laws, let $Z=P_1/P_0$ on each retained site. Its mean is 1 and variance is 2. Write $R_{i,s}$ for the average product of Z over all size-s subsets of group i, and $U_{i,s}$ for the same average with $Z-1$. Empty products equal 1. Since the effects are diagonal, the conditional ER block relative to the baseline law is
\[
 Y'=Y+W=\sum_l R_l v_lv_l^\dagger,\quad R_l=\prod_i R_{i,l_i}.
\]
With $h(Y)=\Tr Y\ln Y$, the cost equals $\E_0[h(Y')-h(Y)-h(\pi Y')+h(\pi Y)]$, as the normalizing terms cancel. For central counts, expanding products gives
\[
 R_{i,l}=\sum_{s=0}^l\binom ls U_{i,s},\qquad
 \E_0 U_{i,s}U_{i,t}=\mathbf1_{s=t}\,2^s/\binom{q_i}s .
\]
Only equal subsets survive. Thus $R_l=1+\sum_i l_i U_{i,1}+e_l$, with $\E_0\max_l |e_l|^2=O(m^{-2})$ by independence and fixed cutoff. For $\zeta=\max_l|R_l-1|$, $\E_0\zeta^4=O(m^{-2})$ since the errors are bounded and the centered sample means have this fourth moment.

\sub{Expansion without a spectral gap.} The Hessian of h on the support is
$T_Y(W)=\sum_{j,k} L(y_j,y_k)|W_{jk}|^2$ in the eigenbasis of Y, by differentiating the logarithm. If $-zY\le W\le zY$, then $T_Y(W)\le z^2\Tr Y$ by writing $W=\sqrt Y D\sqrt Y$ and using $L(s,t)\le(1/s+1/t)/2$. This form decreases as the base increases, by integrating the inverse of the convex combination of left and right multiplication over $[0,1]$. Hence the Taylor remainder $\int_0^1(1-u)T_{Y+uW}(W)\,du$ is at most $T_Y(W)$, also at a singular endpoint by continuity. For $z=\zeta\le1/2$ it is $(1/2+O(\zeta))T_Y(W)$ by the two-sided order bound. On the complement use $\zeta^2\le2\zeta^3$. The linear terms vanish on averaging. Replacing W by $\sum_i U_{i,1}C_i$ costs $O(m^{-3/2})$ by Cauchy--Schwarz in this form and the error bound. The same holds after $\pi$. Thus
\[
 I(R:M|E)=\sum_i [T_Y(C_i)-T_{\pi Y}(\pi C_i)]/q_i+O(m^{-3/2}).
\]
These forms are continuous for $0\le C_i\le KY$, since $|(C_i)_{jk}|^2\le K^2 y_j y_k$ and $stL(s,t)$ extends by zero on the axes. At the half split $\pi Y=\sigma$, $\pi C_i=B_i$ by the lowering identity, and the Schmidt basis gives entries $\sqrt{\lambda_j\lambda_k}(N_i)_{kj}$ for $C_i$. Hence the brackets tend to $V_i$ in probability. With $m/q_i\le4$ centrally and cost at most $2S(R)$ outside, the mean cost is $2\sum_i V_i/m+o(1/m)$, proving (\ref{eq:modes}).
\newpage

\head{C.4\quad Evaluation and error bounds}
Equal splitting commutes with mixing the modes, since applying the same basis change on both outputs gives the split of the transformed creation operators. In each pair of signed coordinates the physical lowerings are $(d_1\pm d_2)/\sqrt2$ in terms of the original two lowerings. They preserve the signed space. For $|j\rangle\langle k|$, sum over common loss $h=0,\ldots,\min(|j|,|k|)$ if $jk>0$, and only $h=0$ otherwise. Shift both indices h towards zero and multiply by
\[
 \sqrt{\binom{|j|}h\binom{|k|}h 2^{-|j|-|k|}} .
\]
Apply this in both pairs. The half-split marginal has dimension 361 in these coordinates. The script \texttt{anc/four\_modes.py} computes all four rows. Each has
\[
 0.32634585324057<A_i<0.32634585324058,\;
 0.16563054074731<V_i<0.16563054074732 .
\]
The script uses the unrounded enclosures in (\ref{eq:modes}) and divides by $\ln2$.

\sub{Spectral check.} All fixed-point numbers have denominator $D=10^{160}$. Integer square roots incur errors below $1/D$. Fewer than $72200$ terms enter the density matrix, so its approximation R has operator error below $10^{-151}$. Each matrix product rounds once per entry with operator error at most $361/D$. Numerical diagonalization only proposes a basis Q and diagonal eigenvalues $\Lambda$. After quantization the script checks $10^{-30}<\Lambda_{jj}\le1$ and both $Q^\dagger Q-I$ and $RQ-Q\Lambda$ to within $10^{12}/D$ per entry before allowing for product rounding. Thus both operator residuals are below $10^{-144}$. The orthogonal polar factor O differs from Q by less than $2\cdot10^{-144}$. Consequently $\|\sigma-O\Lambda O^\dagger\|<10^{-141}$, with both matrices above $\alpha I$ for $\alpha=10^{-31}$.

The logarithm has perturbation factor $1/\alpha$ by the resolvent integral. The Hessian operator in C.3 has norm at most $1/\alpha$ and perturbation factor $1/\alpha^2$ by the inverse difference identity. The first part of $V_i$ also composes this operator with left and right multiplication by the state. The lowering norms are below 5, the Hilbert--Schmidt norms of $B_i,N_i$ below 1000, and errors in their rotated matrices below $10^{-139}$ in operator norm by the product bounds above. The resulting errors in $A_i,V_i$ are below $10^{-65}$.

\sub{Scalar check.} Reduce logarithms to $[1,2]$ by at most 101 doublings. With $z=(t-1)/(t+1)$, sum $2z^j/j$ over odd $j\le399$. The tail is at most $2(1/3)^{401}/[401(1-1/9)]$. Power errors contract by $1/9$ with at most $3/D$ added per step. Including $\ln2$, the log error is below $10^{-153}$. For $|s-t|\ge10^{-40}$ direct division suffices. Otherwise use $2/(s+t)$ times the first eight terms of $\sum_{k\ge0}[(s-t)/(s+t)]^{2k}/(2k+1)$. The ratio in brackets has magnitude below $10^{-10}$, giving divided-difference error below $10^{-111}$ including rounding. The remaining sums use integers. The certificate allows $10^{-20}$ error in each $A_i,V_i,\ln2$ and verifies $r_*<0.2031878700$ by substitution.
\newpage
\head{Appendix D\quad The limit for a long symmetric group}
Let $J^{\rm sym}_m$ be the maximum coherent information in nats for the principal channel with inputs supported on the totally symmetric subspace of m qubits. This support restriction is stronger than invariance of the density matrix under permutations.

\textbf{Proposition D.1.} As $\Delta\downarrow0$ and $m\Delta\to\infty$,
\[
                 J^{\rm sym}_m=(2+o(1))\Delta .
\]
For g groups of equal size m with support in the tensor product of these subspaces the maximum is $(2+o(1))g\Delta$, even with entanglement across groups and growing g. The fraction of capacity then tends to zero. The coefficient agrees with the expansion of the bosonic pure-loss capacity $\ln(a/(1-a))$ in nats \cite{wolf}. Here we must also control the test cost on a finite qubit group.

\sub{Upper bound.} Discarding the test cost leaves ordinary erasure coherent information $F(a)-F(1-a)$, with $F(t)=\E_t S(A_S)$ for a random subset S including each site independently with probability t. Differentiating gives a sum of expected one-site conditional entropies given the other included sites. By strong subadditivity one can discard all conditioning sites outside the same group for an upper bound. Given l other sites in that group, the entropy increment is at most $\ln((l+2)/(l+1))$. Indeed the normalized symmetric projectors on $l+1$ and l sites are consistent under partial trace, as seen by averaging tensor powers of a uniformly random pure qubit. Apply relative entropy monotonicity with these reference states. Since $L\sim{\rm Bin}(m-1,t)$ satisfies $m\E[1/(L+1)]\le1/t$, integration gives
\[
 J_{gm}\le g\ln(a/(1-a))=g(2\Delta+O(\Delta^3)).
\]

\sub{Matching construction.} Take the mixture of symmetric occupation states with weights given by a geometric distribution of mean $\mu>0$ conditioned on occupation at most K. First fix $\mu,K$. For a retained count l the reduced state is diagonal in the symmetric occupation basis, with a mixture of hypergeometric laws. Write $H_K(t)$ for the entropy after replacing each such law at occupation k by $\mathrm{Bin}(k,t)$. Uniformly on $1/4\le l/m\le3/4$ the entropy differs from $H_K(l/m)$ by $O_{\mu,K}(1/m)$. Sampling with replacement repeats a site with probability $O_K(1/m)$ and every limiting probability is bounded away from zero there. Averaging over l gives $H_K(a)+O_{\mu,K}(1/m)$ by Taylor expansion and exponential tails. The erased side uses $1-a$.

The test cost is $O_K(1/m)$ by the central-count estimate in C.3 with one group and the exponential tail bound. Hence $J_m/\Delta\to H'_K(1/2)$. For the mixture probabilities $q_j(t)$, differentiation gives $tq'_j=j q_j-(j+1)q_{j+1}$ and
\[
 tH'_K(t)=\sum_{j=1}^K j q_j\ln(q_{j-1}/q_j).
\]
At $t=1/2$ the probabilities have a geometric upper bound and the $k=j$ term gives $q_j\ge(1+\mu)^{-1}[\mu/(2+2\mu)]^j$. Dominated convergence applies. The untruncated mixture is geometric with mean $\mu t$, so $H'_K(1/2)\to\mu\ln(1+2/\mu)$ as $K\to\infty$. Taking $\mu\to\infty$ last yields 2. Independent copies give the g-group lower bound.
\newpage
\head{Appendix E\quad What the off-diagonal entries buy}
Consider any fixed finite number of virtual pairs. In each pair at most one mode is occupied. Allow an arbitrary joint probability law on the signed occupation labels with any fixed finite cutoff, including correlations of the signs and magnitudes. The density matrix is diagonal in these labels before the balanced rotations of C.1. Use any positive limiting group lengths $x_i=\lim m_i\Delta$, then take the supremum over all these choices. The cutoff and number of pairs are held fixed while taking each limit.

\textbf{Proposition E.1.} The supremum of the limiting rates divided by $\Delta^2$, in bits, lies in
\[
            (0.46347335589750,\ 0.463473356] .
\]
Thus eliminating the coherences in C.1 and reoptimizing the entire joint probability law cannot recover the rate in Proposition C.1. This comparison fixes the pair structure and the balanced rotations.

\sub{Reduction to one pair.} With unequal lengths, (\ref{eq:modes}) becomes the average of $2(A_i/x_i-V_i/x_i^2)$ weighted by $x_i$. Indeed each binomial difference uses its own $m_i$, each flag variance uses $2/q_i$, and all lengths are comparable for each fixed construction. For one row, condition on the complete half-split occupations of all other virtual pairs on the observed side. The marginal is a direct sum, with the chosen pair in each block given by thinning an updated prior. The row lowering preserves each block. Both spectral expressions average with the block probabilities, by homogeneity of L and cancellation of the log probability against $\Tr(B_i-N_i\sigma)=0$ within normalized blocks.

Let $J$ be the initial occupation in this pair, $S$ the occupied axis, $H$ the observed count after fair thinning and $L_0=J-H$. Let Z record H and, only at positive H, the axis. Put $\mu_Z=\E(L_0|Z)$, $q=\Pr(H=1)$ and $t=\Pr(S=+|H=1)$ when $q>0$. Zero-weight terms are omitted. Define
\[
 \gamma(t)=2t(1-t)L(t,1-t),\quad
 a_0=\E[L_0\ln(L_0/\mu_Z)],\quad v_0=\E\operatorname{Var}(L_0|Z).
\]
Use continuous endpoint values. For either physical row
\[
       2A_i=a_0+q h(t),\qquad 4V_i=v_0+q\gamma(t).
\]
Indeed on the signed space $2N_i$ has diagonal H and just one off-diagonal pair of modulus one between the first excitations. $2B_i$ is diagonal with entries $\Pr(Z=z)\mu_z$ by binomial thinning. Thus the off-diagonal square contributes $q\gamma(t)$ to $4V_i$. For the logarithmic term, writing $q_{s,j}=\Pr(S=s,H=j)$ for $j>0$, one has $\mu_{s,j}=(j+1)q_{s,j+1}/q_{s,j}$ and $\mu_0=q/\Pr(H=0)$. Substitution in $a_0=\E[H\ln H-\mu_Z\ln\mu_Z]$ gives the asserted identity, since the first two excited labels merge at zero.

\newpage
\head{E.2\quad A uniform bound over all priors}
Set $r=1/(2x_i)$, $\phi(z)=z(z-1-\ln z)$ with $\phi(0)=0$. The row score in nats divided by two is
\[
 P(r)=r(a_0+qh(t))-r^2(v_0+q\gamma(t))
 \le \E[\phi(r\mu_Z)-f_r(L_0)],
\]
where $f_r(l)=\phi(rl)$ except $f_r(1)=\min(\phi(r),\phi(2r)/2)$. Indeed $h(t)\le(\ln2)\gamma(t)$. To see this write $z=|2t-1|$. The series of $\ln2-h(t)$ and $1-\gamma(t)$ in $z^{2k}$, $k\ge1$, have respective coefficients $1/[2k(2k-1)]$ and $2/[(2k-1)(2k+1)]$. Their coefficient ratios decrease, hence so does the quotient of the series by pairwise comparison of derivative terms. Its limit at 1 is $\ln2$. Thus $rh(t)-r^2\gamma(t)\le(r\ln2-r^2)_+$, giving the bound since $\Pr(L_0=1)=q$.

For $r\le0.1$, $P(r)\le r(1+\ln2/2)$ since $q\le1/2$ and $a_0\le1$. For the latter replace the optimal predictor $\mu_Z$ in $\E[L_0\ln(L_0/b)-L_0+b]$ by $b=H+1$. The log term cancels by swapping $(L_0,H)$ with $(H+1,L_0-1)$ under the $L_0$-weighted binomial law. For $r\ge4$, conditional on Z with $y=r\mu_Z<1$, use $f_r(l)\ge rl(r-1-\ln r)$ to get at most $y(1-r-\ln(y/r))\le r e^{-r}$. For any r and $y\ge1$ the conditional bound is zero. The tangent at y lies below $\phi$ on $[1,\infty)$ and is nonpositive on $[0,1]$. The only possible reduction in $f_r$ is at $l=1,r<\ln2$.

\sub{Rational certificate.} For $y<1$ use the tangent at $0<b\le r_*$, an upper bound up to 1 by concavity up to $1/2$ and monotonicity thereafter. Its cell value after subtraction is
\[
 b(1-b)+(2b-2-\ln b)rl-f_r(l).
\]
For undecided rows use $[g_*-f_r(l)]_+$, valid after conditional averaging in either case. For each axis, process observed counts $k=0,\ldots,7$ in order. Check the first high row by replacing its bound by zero, with earlier tangents retained and later rows undecided. Continue on the low branch with a common tangent for that k. The vacuum row is shared and uses the same choice for both axes. Although the first high row may differ between axes, each resulting bound is tested for every initial count j by averaging cells $l=j-k$ with weights $2^{-j}\binom jk$. Averaging over the actual prior proves the bound. This does not require a pointwise tangent estimate for the random l in a high row.
\newpage

\head{E.3\quad Coverage and a matching example}
The script \texttt{anc/pair\_bound.py} subdivides $[0.1,4]$. If the positive quadratic maximum occurs at $r_0\in[a,b]$, the value at the midpoint is at least $1-[(b-a)/(2a)]^2$ times the maximum, by completing the square. If the quadratic cost vanishes, the bound at arbitrarily large r precludes a positive score. Thus it suffices to test each midpoint with target $0.463473356(\ln2)/2$ multiplied by this factor.

At each accepted midpoint the script explicitly checks $j\le90$. Tangent slopes lie between 0 and 42. Undecided cells vanish for $l\ge20$, as $rl\ge2$. For $j\ge91$ the bound is at most
\[
 2^{-j}\left[(1+168j)\sum_{k=0}^7\binom jk+\sum_{l=0}^{19}\binom jl\right].
\]
This is below $0.001$ at 91 and decreases by consecutive term ratios. Each accepted target exceeds $0.1$. After the high branch passes, the intercept for the next tangent is chosen to fit the remaining allowance at $j=k$. The script verifies its range, then checks the resulting sums. To compare with a fixed initial count, sum separately on each initial axis, assigning the empty input either axis. Only the final prior average uses the conditional bounds. It needs no optimality assertion about the tangent choices.

After removing a power $2^k$ to bring a log argument to $[1,2]$, the script uses the odd series of C.4 through degree 63 with scale $10^{27}$. Each power is rounded down with error less than $9/8$ units by contraction by $1/9$. The tail is at most $9/(4\cdot65\cdot3^{65})$. Including division errors and the separately bounded $\ln2$, $300+|k|$ units suffice. All interval tests use rational arithmetic.

\sub{Lower bound.} For one pair set $\Pr(S=s,J=j)=n_j/10^{13}$ for each sign and $1\le j\le10$, with remaining mass at zero. In increasing order the integers are
\[
 \begin{gathered}
 1808577690475,\ 758972411996,\ 188775496799,\ 25786491244,\ 1958756800,\\
 84813389,\ 2137661,\ 31859,\ 282,\ 2.
 \end{gathered}
\]
For $j>0$ put $p_j=q_{+,j}=q_{-,j}$ and $p_0=\Pr(H=0)$. Substitution gives
\[
 A=\sum_{j=1}^{10}j p_j\ln(p_{j-1}/p_j),\qquad
 V=\sum_{j=1}^{10}\frac{j^2p_j(1-p_j/p_{j-1})}{1+\mathbf1_{\{j>1\}}}.
\]
Taking both group lengths with $m\Delta\to2V/A$ gives $A^2/(2V\ln2)$. The companion \texttt{anc/pair\_example.py} bounds this between $0.46347335589750$ and $0.46347335589751$ by rational series with a geometric bound on the remainder.
\newpage
\head{Appendix F\quad One input for a class of measurements}
The same four-group amplitudes give a guarantee across measurement laws. The choice of the excited symbol and the group length can depend on the channel.

\textbf{Proposition F.1.} Assume the finite or countable quadratic regime of Section 13 with $\eta=0$. Relabel the minimizing active symbol as 1. Then $P_1$ is absolutely continuous with respect to $P_0$, and $d=\E_{P_0}[(P_1/P_0-1)^2]$ is positive and finite. Put $c=d/2$. For $x$ in Proposition C.1 use $m=\lceil cx/\delta\rceil$ and its state $\rho_m$. Then
\[
 \lim_{\delta\downarrow0}\frac{c\,J_{4m}(\rho_m)}{4m\delta^2\ln2}
 >0.4638315870121,\qquad
 \liminf_{\delta\downarrow0}\frac{J_{4m}(\rho_m)}{4m\ln2\,\Q}>0.99289 .
\]
Moreover Proposition E.1 holds for the scaled coefficient $c$ times the rate divided by $\delta^2$, with the excitation direction fixed as above. These limits are for each fixed law. No uniform rate of convergence over the laws is asserted.

\sub{Proof.} Here $\delta=2a-1$. The ordinary erasure gain of C.2 is unchanged. In C.3 replace the variance 2 by d, so the leading cost for central counts becomes $\sum_i d[T_Y(C_i)-T_{\pi Y}(\pi C_i)]/(2q_i)$. The only extra issue is that $Z=P_1/P_0$ may be unbounded. The second moment identity still holds with $d^s$ in place of $2^s$, by independence. Thus $\E_0\max_l |e_l|^2=O(m^{-2})$ without any higher moment.

In detail, $\sqrt{q_i}U_{i,1}$ is a normalized centered sum. Its squares are uniformly integrable. Truncate each summand at a fixed height and recenter it. The resulting normalized sums have bounded fourth moments, and the discarded sums have second moment bounded by the discarded second moment of a single summand, uniformly in the count. Cauchy--Schwarz therefore approximates the original squares in $L^1$ uniformly by a uniformly integrable family. As $q_i\ge m/4$ centrally, the bound for the errors and the fixed number of terms imply uniform integrability of $m\zeta^2$ along every sequence of central counts as $m\to\infty$. Also $\zeta\to0$ in probability. The second-order approximation error in C.3 is bounded by a constant times $\zeta^2\min(\zeta,1)$, so its expectation is $o(1/m)$. The cross-term estimate uses only second moments. The entropy identity follows by summing the conditional blocks, with integrable remainder by the same bound.

The mean cost is consequently $d\sum_i V_i/m+o(1/m)$. With $m\delta\to cx$ the scaled rate has exactly the limit in (\ref{eq:modes}) divided by $\ln2$. For unequal lengths take $x_i=\lim m_i\delta/c$. By Section 13, $c C_{\rm diag}/\delta^2\to2g_*/\ln2$. The certified ratio in C.4 completes the proof.
\newpage
\head{Appendix G\quad A variational formula for short blocks}
How short can a block be and still recover a nonzero fraction of capacity? We return to Fig.~1 and use nats throughout Appendices G--I. For an arbitrary input with purification $RA^n$, choose a fair random subset $S$ independently across sites. Let $M_{S^c}$ denote the test flags on the other sites. Define
\[
 D=\tfrac12\sum_i\E I(R:A_i|A_{S\setminus\{i\}}),\qquad
 V=n\E I(R:M_{S^c}|A_S).
\]
Thus $D$ is the derivative in $\Delta$ of ordinary erasure coherent information at zero. The test costs $V/n$ at that point. For $d\ge0$ put
\[
 C(d)=\inf\{\liminf V:\ n\to\infty,\ D\to d\}.
\]
The infimum includes all subsequences and all inputs, with empty infimum $+\infty$. Write $j_n(\Delta)=\max_\rho J_n(\rho)/n$ and
\[
 H(x)=\limsup_{n\to\infty}\frac{j_n(x/n)}{(x/n)^2},\qquad
 \Gamma=\limsup_{\Delta\downarrow0,\ n\Delta\to0}
           \frac{j_n(\Delta)}{\Delta^2}.
\]
\sub{Theorem G.1.} For $x>0$,
\[
 x^2H(x)=\sup_{d\ge0}\{xd-C(d)\},\qquad
 \Gamma=\lim_{x\downarrow0}H(x)=\inf_{x>0}H(x)
 =\left(4\lim_{d\downarrow0}\frac{C(d)}{d^2}\right)^{-1}.
\]
The limit of $C(d)/d^2$ equals $\sup_{d>0} C(d)/d^2$. We take $1/\infty=0$. Thus a converse at all lengths $o(1/\Delta)$ is equivalent to divergence of the minimum normalized leakage at small gain. This criterion leaves its value open.

\sub{Comparison.} Set $y=n\Delta$. At the fair split ordinary erasure gives zero by complement symmetry. Differentiating the subset probabilities one site at a time gives $D$ with the other sites sampled at the current erasure probability. The test loss is the conditional information above with that same biased sampling. All terms are nonnegative. Comparing each mask probability to its fair value for $0<\Delta<1/3$ gives
\[
 e^{-2y}yD-e^y V\le nJ_n\le e^y yD-e^{-2y}V.
\]
For $y\to0$ and $J_n>0$ we have $V\le e^{3y}yD$. Applying the lower bound to the same input at $2\Delta$ and using the uniform quadratic upper bound of Section 8 gives $D=O(y)$ and $V=O(y^2)$.
\newpage
\head{G.2\quad Fixed scales and repetition}
For $y=x$ fixed the comparison sharpens to
\[
 nJ_n=xD-V+O_x(n^{-1/3})(D+V)+o(1).
\]
Indeed, on masks with counts within $n^{2/3}$ of their fair mean the log likelihood ratio is $O_x(n^{-1/3})$, uniformly over the interval of differentiation. Outside, the probability is $O_x(\exp(-c n^{1/3}))$ by the binomial tail bound. Individual edge informations are at most $2\ln2$ and total flag information at most $n\ln2$. These tails remain negligible after polynomial factors. Applying this formula at $x$ and $2x$ shows that inputs giving nonnegative coherent information at $x$ have bounded $D,V$ as $n\to\infty$. Taking convergent subsequences of optimizing inputs gives the upper bound in the first identity. Conversely, take sequences approaching the infimum for each finite $C(d)$, passing to subsequences realizing the lower limit. This proves equality.

For any sequence with $n\Delta\to0$ repeat its input $\lfloor N/n\rfloor$ times with $N=\lfloor x/\Delta\rfloor$ and pad with pure inputs. Increasing $\Delta$ to $x/N$ cannot reduce the rate, since the receiver can erase an extra random fraction of retained outputs. Hence $\Gamma\le H(x)$. For $x\downarrow0$ choose arbitrarily large lengths approaching each upper limit. This gives $\limsup_{x\downarrow0}H(x)\le\Gamma$.

Finally let $k=\liminf_{d\downarrow0}C(d)/d^2$ and $K=\sup_{d>0} C(d)/d^2$. If $\Gamma>0$, take short blocks approaching $\Gamma$. The comparison gives
\[
 \Gamma+o(1)=D/y-V/y^2\le D^2/(4V).
\]
Here $D>0$ tends to zero. Positive $D$ forces $V>0$ by the comparison at arbitrarily small bias and the uniform quadratic bound. For any fixed $d>0$ repeat each block the nearest integer to $d/D$ times. Both $D$ and $V/n$ add, so $V/D^2$ is unchanged and $K\le1/(4\Gamma)$.

If $k<\infty$, diagonal selection gives actual inputs with $D\downarrow0$ and $V/D^2\le k+o(1)$. Set $y=cD$ for any fixed $c>0$. The lower comparison yields $\Gamma\ge 1/c-k/c^2$. Finiteness of $\Gamma$ forces $k>0$, and $c=2k$ gives $\Gamma\ge1/(4k)$. Together with $k\le K$ this proves all cases, including $\Gamma=0$.
\newpage

\head{Appendix H\quad A short-block bound for mixed occupations}

Choose any finite number of modes, a joint probability law of finite support on their occupation numbers and any passive mode unitary $U$. Apply the unitary to the mixture and encode each output mode in a group of symmetric qubits as in Appendix C. Vacuum modes may be added. This class permits correlated occupations and can generate entanglement across the physical groups. The input before the unitary has no off-diagonal entries in the occupation basis.

\sub{Theorem H.1.} Let $m_g\Delta\to x_g>0$ for each group, $n=\sum_g m_g$ and $x=\sum_g x_g$. For the channel in Fig.~1, there are absolute constants $C,c>0$ such that for all sufficiently small $x$,
\[
 \sup \lim_{\Delta\downarrow0}\frac{J_n}{n\Delta^2}
       \le C\exp(-c x^{-1/3}).
\]
The supremum is over all the choices above at total scale $x$. Each choice is fixed during the inner limit. The numbers of modes and excitations may therefore grow arbitrarily as $x$ decreases. The statement does not interchange this supremum with the inner limit. For Appendix F use $x_g=\lim m_g\delta/c_F$ and rate $c_F J_n/(n\delta^2)$, with $c_F$ the scale called $c$ there.

\sub{Reduction.} Write $A(g),V(g)$ for the two quantities in C.2 in physical direction $g$, and $G=\sum_g A(g)$, $B_*=\sum_g\sqrt{V(g)}$. Equations C.2--C.3 with separate group lengths give
\[
 \lim\frac{J_n}{n\Delta^2}
 =\frac{2}{x}\left(G-\sum_g V(g)/x_g\right)
 \le 2G/x-2B_*^2/x^2 .
\]
We prove for all integers $r\ge8$, with the same absolute constant,
\begin{equation}
 G\le C r^{3/2} G^{1/2-3/(2r)} B_* . \label{eq:moment}
\end{equation}
For positive limiting rate, $B_*^2<xG$, so $G^{3/r}\le C^2r^3 x$. Taking $r=\lfloor c_0 x^{-1/3}\rfloor$ with $C^2 c_0^3<1/2$ gives $G\le 2^{-r/3}$. Absorbing $2/x$ into the exponential proves the theorem. Constants denoted by $C$ below are absolute and may change between inequalities.
\newpage
\head{H.2\quad A conditional variance formula}

Split the occupation vector $J$ independently in each coordinate by fair binomial sampling into $H$ and $T=J-H$. Let $q_h=\Pr(H=h)$. Given $H=h$, write $E$ for conditional expectation, $c_i=h_i+1$, $p_i=E T_i$, $R_i=T_i/p_i$, $a_i=p_i E R_i\ln R_i$ and $a=\sum_i a_i$. Omit zero means. Fix one row $w_i=|U_{gi}|^2$ and put $Y=\sum_i w_i T_i$. Then
\[
 A(g)=\E_H\sum_i w_i a_i,\qquad V(g)=\E_H F,\qquad
 F=\operatorname{Var}(Y|H=h)+\sum_{i\ne j}w_iw_j K_{ij}.
\]
For $i\ne j$ set $X=T_i/c_i$, $Z=T_j/c_j$ and
\[
 f(u,v,l)=(uv-l^2)L(u,v),\quad
 K_{ij}=c_ic_j[f(EX,EZ,E(XZ))-E f(X,Z,XZ)] .
\]
Terms with either argument zero and $l=0$ are zero. To verify the identities, commute the mode unitary through the split. The marginal before rotation is diagonal with entries $q_h$. Write $W=q_h$, $P=q_{h+e_i}$, $Q=q_{h+e_j}$, $D'=q_{h+e_i+e_j}$. Binomial ratios give $p_i=c_iP/W$ and $E(XZ)=D'/W$. The gain follows from
$\sum_h c_i P\ln(W/P)=\E_H a_i$ by exchangeability of $H,T$.

In the first spectral sum for $V(g)$, the diagonal entries of the compressed number operator are $\sum_i w_i h_i$. In the second, those of the lowered state are $W\sum_i w_i p_i$. Their squared contributions differ after summation by the mean conditional variance. Off-diagonal entries connect $h+e_i$ and $h+e_j$ only. Their squared moduli are $w_i w_j c_i c_j$ and $w_i w_j c_i c_j(D')^2$, respectively. This gives the first term of $K_{ij}$ after averaging, counting ordered pairs. The subtracted term averages to zero. Terms at zero mass are omitted. Indeed at fixed $J$ replace $h$ by $T-e_i-e_j$ on $T_i T_j>0$. This involution multiplies the binomial mass by $XZ$, replaces $c_i,c_j$ by $T_i,T_j$ and inverts $X,Z$. The weighted term changes sign.
\newpage
\head{H.3\quad Comparing the conditional distributions}
For $K_{ij}$, the contribution of $-l^2 L(u,v)$ to $K_{ij}$ is nonnegative by convexity of $l^2/((1-s)u+sv)$ integrated over $0<s<1$. For the other term put $u=c_j T_i$, $v=c_i T_j$, $m=Eu$, $l=Ev$. Homogeneity reduces it to the concavity gap of $uvL(u,v)$. Using
\[
 uvL(u,v)=\int_0^\infty \frac{uv}{u+tv}\frac{dt}{1+t},
\]
the gap of the integrand before the factor $1/(1+t)$ is
\[
 \frac{t m^2 l^2}{(m+tl)^2} E\frac{(R_i-R_j)^2}{m R_i+tl R_j}.
\]
Use zero for $0/0$. Restriction to $[m/l,2m/l]$ gives
\[
 K_{ij}\ge \tfrac1{54}\min(c_jp_i,c_ip_j) E(\sqrt{R_i}-\sqrt{R_j})^2 .
\]
Set $y=EY$, $\alpha_i=w_i p_i/y$, $Z_0=Y/y$, $z=\sqrt F/y$,
\[
 \lambda=\sum_i\alpha_i E(\sqrt{R_i}-1)^2,\qquad
 M=1+\sum_i\alpha_i(p_i/c_i)^r .
\]
Rows with $y=0$ contribute zero gain and all ratios involving $y$ are set to zero. Otherwise $\sum\alpha_i=1$, $\lambda\le2$ and $E(Z_0-1)^2\le z^2$. Convexity of squared Hellinger distance under mixtures and $Z_0=\sum_i\alpha_i R_i$ give
\[
 \lambda\le 2\sum_{ij}\alpha_i\alpha_j E(\sqrt{R_i}-\sqrt{R_j})^2+2z^2.
\]
Where both $p_i/c_i,p_j/c_j\le t$, the sum without the factor two is at most $54tz^2$ by the bound on $K_{ij}$. The remaining pairs cost at most $4M/t^r$. Taking $t=(M/z^2)^{1/(r+1)}$ for $0<z\le1$, and using the trivial bound for $z>1$, gives
\[
 \lambda\le C M^{1/(r+1)} z^{2r/(r+1)} .
\]
For $z=0$ let $t$ tend to infinity.
\newpage
\head{H.4\quad Small means and random denominators}

For $0<s\le1/2$, let $I=\{i:s/2<p_i\le s\}$ and $W_0=\sum_I w_i$. Then
\[
 \sum_I\alpha_i\le C(s+z\sqrt s).
\]
This follows immediately when $y\ge W_0/16$. Otherwise draw two indices independently with probabilities $w_i/W_0$ on $I$. If their mean squared Hellinger distance is at least one, H.3 gives $F\ge W_0^2s/108$. Otherwise the mean of $E\sqrt{R_i R_j}$ is at least $1/2$. Integrality gives $T_iT_j\ge\sqrt{T_iT_j}$, so $Y_0=\sum_I w_i T_i$ satisfies $E Y_0^2\ge W_0^2s/4$. Thus $F\ge E(Y_0-y)_+^2\ge W_0^2s/8$, proving the claim.

For $p_i\le1/2$, integrality also gives $a_i\ge p_i\ln(1/p_i)$, hence $p_i\le a/\ln2$. Sum the preceding bound over dyadic intervals starting at $\min(1/2,a/\ln2)$. For $p_i>1/2$ use $s\ln s-s+1\ge(\sqrt s-1)^2$ to get $E(\sqrt{R_i}-1)^2\le a_i/p_i\le 2a$. Thus
\[
 \lambda\le C(a+z\sqrt a).
\]
If $a=0$ all terms vanish.

Write $\tau_i=w_i T_i/Y$, zero when $Y=0$, and put
\[
 P_* = E\sum_{T_i>0}\tau_i|\ln(T_i/c_i)|^{2r},\qquad
 T_*=\sum_{h_i>0}\min(w_i c_i/y,1).
\]
We claim $\E_H M\le(Cr)^r$, $\E_H P_*\le(Cr)^{2r}$ and $\E_H T_*\le24$. For the first, convexity of $u^{r+1}/v$ for $r\ge1$ gives $M-1\le E\sum_i\tau_i(T_i/c_i)^r$. Condition on $J$ and all other splits. The binomial law of $T_i$ reweighted by $\tau_i$ lies between the original and size-biased laws in stochastic order, since the weight increases and the weight divided by $T_i$ decreases on positive integers.
\newpage
\head{H.5\quad Controlling rare likelihood ratios}
For $J_i=m\ge1$ the reweighted probability outside $[m/4,3m/4]$ is at most $4e^{-m/8}$ by the binomial tail bound and the size-biased density bound of two. On positive counts the ratio and its reciprocal are at most $m+1$, and bounded by an absolute constant in the central interval. Use $\sup_m (m+1)^k e^{-m/8}\le(Ck)^k$ for $k=r,2r$, restore the masses of the weights and sum. This proves the first two moment bounds.

On $Y\le2y$, an event of conditional probability at least one half, $h_i>0$ implies $c_i\le2J_i$. With $b_i=w_i J_i$ this gives
\[
 T_*\le 12 E\sum_{b_i>0}\frac{b_i}{b_i+Y}.
\]
Given $J$, replace $Y$ in this denominator by $Y-w_i T_i$. Independence then permits replacing the numerator by $2w_i T_i$ in expectation. The resulting fraction is at most $2\tau_i$. Thus $\E_H T_*\le24$.

Set $\ln_+s=\max(\ln s,0)$. We claim
\[
 L_*=\sum_i\alpha_i E[R_i\ln_+^r R_i]\le (Cr)^r(1+z)(1+T_*)+C^r(1+z)\sqrt{P_*}.
\]
For $w_i T_i>0$, let $t_i=\min(w_i c_i/y,1)$. Since $w_i T_i/y\le Z_0$,
\[
 \ln_+ R_i\le 2|\ln(T_i/c_i)|+\ln_+Z_0+\ln_+(t_i/\alpha_i).
\]
The first term to power $r$ under weights $\alpha_i R_i=Z_0\tau_i$ costs at most $2^r\sqrt{1+z^2}\sqrt{P_*}$ by Cauchy--Schwarz. For the second use $s\ln_+^r s\le(Cr)^r s^{3/2}$ and $E Z_0^{3/2}\le\sqrt{1+z^2}$. The last term has weights $\alpha_i$ after averaging. For $h_i>0$ use $\alpha_i\ln_+^r(t_i/\alpha_i)\le(Cr)^r t_i$. Otherwise $t_i/\alpha_i\le1/p_i$. Use H.4 on $s=2^{-k}$ and sum $(k+1)^r(2^{-k}+z2^{-k/2})$, bounded by $(Cr)^r(1+z)$ by retaining half the exponential for summation. Means above $1/2$ cost at most one.
\newpage
\head{H.6\quad From moments to the rate}

Choose a fixed large $C_1$ and put $N_0=1+T_*+\sqrt{P_*}/(C_1r)^r$. Then $\E_H N_0\le C$ and $1+L_*\le(Cr)^r(1+z)N_0$. The scalar inequality
\[
 s\ln s-s+1\le C(\sqrt s-1)^2(1+\ln_+s)
\]
follows by continuity at one and comparison at infinity. Applying H\"older's inequality with the weights $\alpha_i$ and the conditional law, using $(\sqrt s-1)^2\le s$ on $s\ge1$, gives
\[
 \sum_i w_i a_i/y\le C r\,\lambda^{1-1/r}(1+z)^{1/r} N_0^{1/r}.
\]
Write $\theta=(r+1)/(2r)$ and $\beta=(r-3)/(2r)$. For $z\le\min(1,\sqrt a)$ use H.3 to bound $\lambda^\theta$ and H.4 for $\lambda^\beta$. This gives
\[
 \lambda^{1-1/r}(1+z)^{1/r}
 \le C z M^{1/(2r)} a^\beta .
\]
For $\sqrt a<z\le1$, H.4 alone gives, after division by $z$, an upper bound $C z^{-1/r}a^{(1-1/r)/2}\le C a^{1/2-1/r}$. Here $a<1$ so this suffices. For $z>1$ and $a\le1$ the same calculation includes an extra $z^{1/r}$, cancelling the negative power. For $z>1$ and $a>1$ use $\lambda\le2$ directly.

Multiplying by $y$ and averaging gives
\[
 A(g)\le C r\sqrt{V(g)}
 \left(\E_H M^{1/r}a^{1-3/r}N_0^{2/r}\right)^{1/2}
 \le C r^{3/2}\sqrt{V(g)}G^\beta .
\]
The last step uses H\"older with exponents reciprocal to $1/r,1-3/r,2/r$ and $\E_H a=G$ by the column sums of the unitary. Summing over the physical rows proves (\ref{eq:moment}). The moment order can grow because the estimates above are uniform in $r$. No bound on the spectral gap or the smallest positive occupation probability enters this argument.
\newpage

\head{Appendix I\quad Encoding an arbitrary input in pairs of modes}

For the example in Fig.~1 we give a sufficient test for $\Gamma>0$. It also explains why Appendix H does not resolve the general problem. For a purification of any $k$-qubit state, use the fair split of Appendix G, now on $k$ sites. On the edge at $i$ write $W=S\setminus\{i\}$, $C=\rho_{RW}$ and $B$ for the unnormalized marginal on $RW$ after projecting site $i$ onto one. With $\pi=\Tr_R$ put
\[
 F_i(W)=T_C(B)-T_{\pi C}(\pi B),\qquad
 f=\sum_i \E_W F_i(W),
\]
where $T_C(B)=\Tr B\,D\log_C[B]$ is the quadratic form in C.3. It is the second derivative at $u=0$ of $D(C+uB\Vert C)$, so the difference is nonnegative by data processing. The same form results on replacing $B$ by $C-B$ since the linear and constant terms cancel.

\sub{Proposition I.1.} If there is a sequence with $D>0$ tending to zero and $kf\le A D^2$ for a fixed positive $A$, then $\Gamma\ge1/(16A)$. Thus a universal short-block converse requires $kf/D^2\to\infty$ as $D\to0^+$. Here $D$ denotes the ordinary gain in Appendix G.

\sub{Proof.} Encode each input bit coherently by $0\mapsto|10\rangle$, $1\mapsto|01\rangle$ on two modes. The total occupation is $k$. After equal splitting with vacuum, the marginal $\sigma$ of C.2 has orthogonal blocks indexed by the set of surviving photons, with entries $2^{-k}\rho_S$ in their encoded bases. In fact the lost modes record the complementary set. Each lowering maps a block $W+i$ into $W$ and selects the corresponding bit. Summing its two contributions to the logarithmic trace in C.2 yields
\[
 A_{i0}+A_{i1}=\tfrac12\E_W[S(A_{W+i})-S(A_W)].
\]
Complementary subsets of the remaining sites have the same law. By purity the mean difference in brackets equals $\tfrac12\E_W I(R:A_i|A_W)$. Hence $\sum_g A(g)=D/2$.
\newpage
\head{I.2\quad The curvature of the encoded input}

For the second spectral term in $V_{i1}$, lowering on the block $W+i$ gives $2^{-k}\pi B$ in block $W$. By homogeneity this term sums to $\tfrac12\E_W T_{\pi C}(\pi B)$. For the first term, take a Schmidt decomposition of the original pure state across $W+i$ and $RZ$, where $Z$ is the complement of $W+i$. The matrix of the projection onto one on site $i$, compressed to the positive Schmidt space, is $P$. Its conditional block on $RZ$ is
\[
 \operatorname{diag}(\sqrt{\lambda_j}) P^{\mathsf T}
 \operatorname{diag}(\sqrt{\lambda_j}),
\]
with $\lambda_j$ the eigenvalues of $\rho_{W+i}$. Its quadratic form is precisely the sum of $\lambda_j\lambda_l L(\lambda_j,\lambda_l)|P_{jl}|^2$. Exchanging $Z$ and $W$ in the average therefore gives $\tfrac12\E_W T_C(B)$. The same calculation with the other rail gives
\[
 V_{i0}=V_{i1}=\tfrac12\E_W F_i(W),\qquad \sum_g V(g)=f.
\]

Use $2k$ equal groups of symmetric qubits at total scale $x=n\Delta$. For fixed $k$ the limiting rate in nats divided by $\Delta^2$ is, by C.2,
\[
 \frac{D}{x}-\frac{4kf}{x^2}.
\]
Taking $x=8AD$ gives at least $1/(16A)$. For each member of the sequence choose the common group length sufficiently large to approach this limit within a vanishing error. The physical bias is $x$ divided by the physical block length. Since $x\to0$ this proves the claim without a uniform approximation in $k$.

The encoded state can have coherences between occupation patterns even though its total occupation is fixed. The argument gives no representation of a general such state as a passive rotation of a mixture. Conversely, the joint flag cost in Appendix G need not control the sum of single-site curvatures by a constant factor. For an equal mixture of the all-zero and all-one strings, $k\ge2$, only empty $W$ contributes, giving $f=k2^{-k-1}$. The joint flag cost $V/k$ is at most $2^{-k}\ln2$, since any nonempty proper subset already identifies the string. Thus Proposition I.1 is a one-way test.
\newpage

\newpage
\head{Appendix J\quad Attaining the classical bound at threshold}
\sub{Theorem J.1.} Fix finite or countable flag laws of finite entropy that differ on their common support. Use the active directions of Section 8. Thus $e_i=P_i\{P_{1-i}=0\}$, $\eta=\min_i e_i$, $a_c=1/(2-\eta)$, $u=1-a_c$, $v=1-a$ and $\delta=a(1-\eta)-v$. Put
\[
 d=\min_{i:e_i=\eta}\left\{\sum_{P_{1-i}>0}P_i^2/P_{1-i}-(1-\eta)\right\}.
\]
If $d<\infty$, then $d>0$ and, with $\ln y_*=2y_*-2$, $0<y_*<1/2$,
\[
 \lim_{\delta\downarrow0}\frac{\Q}{\delta^2}
 =\lim_{\delta\downarrow0}\frac{C_{\rm diag}}{\delta^2}
 =\frac{2y_*(1-y_*)}{a_c d\ln2}.
\]
The upper bound is Theorem 4 and Corollary 7. We construct the lower bound. All groups, including those used to shape a count distribution, consist of ordinary channel inputs. There is no transmitted phase reference. The block size for each fixed relative accuracy is $O(1/\delta)$, with no uniform bound on the constant as the accuracy increases.

\sub{J.1\quad A finite input.}
Relabel a minimizing direction as 1. Under $P_0$ let $L=P_1/P_0$, including zeros. Then $\ell=\E L=1-\eta$ and $a_c\ell=u$. Set $b=2\delta/(a_cd)$ for this appendix. The count identity below works for any $b\downarrow0$.
Choose positive integers $k,D,H,T$. There are $D$ target groups and $H$ additional groups indexed separately by $h=1,\ldots,H$. For each group choose $z_i,x_i>0$ and use $M_i=\lceil x_i/(ub)\rceil$ qubits. Write $N_i$ for their number of ones. Require $k\mid N_i$ on each target and impose
\[
 C=\sum_{\rm targets}N_i/k+\sum_{h=1}^H hN_h\le T.
\]
For each allowed bit string use amplitude proportional to
$e^{\mathrm i C\theta}\prod_i(z_i/(uM_i))^{N_i/2}$.
Mix uniformly over $\theta=2\pi j/(T+1)$, $0\le j\le T$. This preserves coherence within each value of $C$. The restriction to multiples of $k$ is related to the photon number selection in circular states \cite{circular}. Here the common phase, the extra groups and the finite string weights are essential to the calculation.

Write $(M)_n=M!/(M-n)!$. The squared normalization is
\[
 Z_M=\sum_{N\ {\rm allowed}}\prod_i
 \frac{(z_i/u)^{N_i}}{N_i!}\frac{(M_i)_{N_i}}{M_i^{N_i}}.
\]
Omitting the falling factorial ratios gives $Z_0$, with $Z_M/Z_0=1+O(b)$ for fixed parameters. For a reference distribution draw independent Poisson counts $n_i,n'_i,c_i$ of respective means $z_i,z_i,a_c\eta z_i/u$, conditioned jointly on $N_i=n_i+n'_i+c_i$ being allowed. Their sum has the required unconditioned mean since $2u+a_c\eta=1$.

On targets write $n_i=r_i+kl_i$, $0\le r_i<k$, and likewise for primes. Given $c,r$, the right residues are $r'_i=(-c_i-r_i)\bmod k$. Define
\[
 S=\sum_{\rm targets}l_i+\sum_h h n_h,\quad Y=(c,r,S),
 \quad Y'=(c,r',S').
\]
Indeed $C-S-S'=\sum_{\rm targets}(c_i+r_i+r'_i)/k+\sum_h hc_h$.
The two labels have the same law $P$. Set
\[
 m_i=\E[n_i|Y],\quad t_i=\E[n'_i|Y],\quad
 A_i=\E[(t_i-m_i)\ln P(Y)],\quad V_i=\E[m_i^2-t_i^2].
\]

\sub{J.2\quad Exact spectra before taking limits.}
Fix the sites of surviving flags exclusive to 1, with counts $c_i$. Their bit values are known to both outputs. On all remaining sites use independent background pairs $(Z,W)=(L(y),0)$ with probability $aP_0(y)$ and $(0,1)$ with probability $v$. For each group put
\[
 F_i(l,j)=\frac{\sum_{\rm distinct}Z_{s_1}\cdots Z_{s_l}
 W_{s_{l+1}}\cdots W_{s_{l+j}}}{(M_i u)^{l+j}},
 \qquad D_c=\prod_i(a/a_c)^{c_i}(M_i)_{c_i}/M_i^{c_i}.
\]
The sum is over ordered distinct remaining sites, with empty product one.
Multiply the reference probabilities at this $c$ (without renormalizing) by
$D_c\prod_i F_i(n_i,n'_i)$. Denote the resulting label masses by $p_L,p_R$ on the respective sides. For $h(p)=-\sum p\ln p$, the block coherent information in nats is
\begin{equation}\label{eq:actualJ}
 J=(Z_0/Z_M)\sum_c \E_{\rm bg}[h(p_L)-h(p_R)] .
\end{equation}
To see this, fix the full flags. The two sets of available excitation sites are disjoint since $ZW=0$. For a fixed right string the left residues are prescribed. Phase averaging removes cross terms between distinct $S$. Within a label the cutoff accepts or rejects all left strings together, and their relative amplitudes are independent of the right string by the product formula. Thus each nonempty label gives a rank-one block, and different labels at fixed flags have disjoint supports. The same argument applies on the right. Squaring gives the ordered sums divided by $n_i!n'_i!$, already present in the Poisson masses. Choosing the exclusive sites gives $\binom{M_i}{c_i}(a\eta z_i/(uM_i))^{c_i}$, accounting for $D_c$ and the third Poisson weight. Equal total masses make the entropy difference homogeneous, so all common factors can be taken outside. This also explains why averaging over flags after computing the spectra is necessary.

\sub{J.3\quad Finite second moment.}
For each fixed choice of the finite construction,
\begin{equation}\label{eq:finiteJ}
 J=\frac{\delta}{u}\sum_i A_i-\frac{a_cd}{2u^2}\sum_i V_i/M_i+o(\delta).
\end{equation}
Indeed let $B=a\ell$, so $B-v=\delta$. The mean of $F_i(l,j)$ is
$(M_i-c_i)_{l+j}M_i^{-l-j}(B/u)^l(v/u)^j$.
Swapping the arms cancels the symmetric factors to first order. At label $y$ the mean difference is $P(y)(\delta/u)\sum_i(m_i-t_i)+O(\delta^2)$, giving the first term by entropy differentiation.

For the fluctuations put $\xi_i=\sum(Z-B)/(M_i u)$ and $\zeta_i=\sum(W-v)/(M_i u)$ over the remaining sites. Then
\[
 p_L(y)-P(y)=P(y)\sum_i(m_i\xi_i+t_i\zeta_i)+O_{L^2}(\delta),
\]
and the right expansion interchanges $m_i,t_i$. In the centered product expansion the linear coefficients for $F_i(l,j)$ are $l,j$ up to $O(\delta)$. Terms with $s\ge2$ centered factors group into $O(M_i^s)$ site sets with coefficients $O(M_i^{-s})$. Distinct sets are orthogonal by centering, and products have bounded second moments by independence across sites. This proves the stated remainder, including products across groups.

The variables $(p_L-P)^2/\delta$ and $(p_R-P)^2/\delta$ are uniformly integrable. Couple the branch choices at $a$ and $a_c$ by common uniforms and the same background letters. Single-site variables converge in $L^2$, hence so do the differences of centered sums scaled by $M_i^{-1/2}$ to zero. At $a_c$ the central limit theorem and convergence of second moments give the assertion. The displayed remainder preserves it. For each $P(y)>0$ the second-order Taylor remainder of $-w\ln w$ divided by $(w-P(y))^2$ is bounded on $w\ge0$ and tends to zero at $P(y)$. Zero reference masses never contribute. Thus the mean remainder is $o(\delta)$. Cross covariances cancel by the arm swap and
\[
 \E(\xi_i^2-\zeta_i^2)=\frac{M_i-c_i}{M_i^2u^2}
 [a\E L^2-v-B^2+v^2]=\frac{a_cd}{M_i u^2}+o(\delta).
\]
This proves (\ref{eq:finiteJ}). For $\Psi(z)=z^2$ it reads
\begin{equation}\label{eq:scoreJ}
 \lim\frac{J}{b\delta\sum_i M_i}
 =\frac{\sum_i[A_i-x_i\E\{\Psi(m_i/x_i)-\Psi(t_i/x_i)\}]}{\sum_i x_i}.
\end{equation}

\sub{J.4\quad Shaping the label law.}
We prove a matching statement for (\ref{eq:scoreJ}) that will also apply in Appendix K. It suffices that $\Psi$ be continuous and convex on $[0,\infty)$, vanish at zero, grow at most quadratically and have bounded second derivative on $[1,\infty)$. For any $0<y<1$ the supremum of the right side is at least
\begin{equation}\label{eq:GJ}
 G(y)=-y\ln y+\Psi(y)-y\Psi(1).
\end{equation}
Here $D$ counts target groups. Fix $\beta=y/2$, $q=y/(2D)$. Use
\[
 z_i=(k!q)^{1/k},\quad x_i=kq/y\quad\text{on targets},\quad
 z_h=\lambda_h,\quad x_h=1,\quad
 \lambda_1=\beta,\,\lambda_h=y^h/h\ (h\ge2).
\]
The denominator is $k/2+H$. We take $T\to\infty$, then $D\to\infty$, then $k\to\infty$, then $H\to\infty$, always after the channel limit for a fixed finite input family.

Removing the cutoff leaves independent groups subject only to target divisibility. For fixed $D,k,H$ all counts have exponential moments of every order. The label probabilities with cutoff are bounded by a constant times their uncut values, hence by $C\exp(-\sum c_i-S)$. In particular the fourth moments of the log probabilities are uniformly bounded, using $p|\ln p|^4\le C\sqrt p$. Conditional Jensen bounds all fixed moments of $m_i,t_i$. Labelwise convergence and uniform integrability therefore pass the score to the uncut distribution.

Only now are the arms independent given $B_0=(c,r)$. Its partner $B'_0=(c,r')$ has the same law. For residue $a_0$ the left quotient $l_i$ has probabilities
\[
 f_{a_0}(l)\propto c_{a_0 l}q^l,\qquad
 c_{a_0 l}=\frac{(k!)^l a_0!}{(a_0+kl)!},\qquad
 \frac{l f_{a_0}(l)}{f_{a_0}(l-1)}
 =\frac{ql}{\binom{a_0+kl}{k}}\le q.
\]
Let $\mu_{a_0}$ denote its mean, $h_{a_0}=a_0+k\mu_{a_0}$,
$P_r(s)=\Pr(S=s|B_0)$ and $U=\E[l_i|B_0,S]$. Then $m_i=r_i+kU$, $t_i=h_{r'_i}$. By the involution the term involving $\ln\Pr(B_0)$ vanishes, giving
\[
 A_i=\E[(h_{r'_i}-h_{r_i})\ln P_r(S)]
      -k\E[(U-\mu_{r_i})\ln P_r(S)].
\]

At fixed $k,H$ a target has nonzero total with probability $O_k(q)$
(the constants may depend on the fixed law), by summing the weights
$((2+a_c\eta/u)z_i)^{kj}/(kj)!$ for $j\ge1$. Even conditional on any possible pair of residues at target $i$, the expected number of other nonzero residues is bounded. Hence $q\sum_j c_{r_j,1}\to y/2$ in probability. Each quotient law differs from a Poisson law of mean $qc_{r_j,1}$ by $O(q^2)$ in total variation, by the factorial bound above. Since $Dq^2\to0$, the conditional law $P_r$ converges in probability in total variation to $P_H$ with generating function
\[
 \exp\left(\sum_{h=1}^H(y^h/h)(w^h-1)\right).
\]
Uniformly in residues, $S$ has bounded exponential moments at fixed $H$ by $f_a(l)\le q^l/l!$. The first extra group gives $P_r(s)\ge C_H\beta^s/s!$ by taking the other counts zero. Thus $|\ln P_r(s)|\le C'_H(1+s^2)$. Conditional on each possible residue pair, the mean log probability converges to the same constant. Subtracting that constant in the first expectation for $A_i$ costs zero by symmetry. Since unequal pairs have probability $O_k(q)$, this term is $o(q)$.

Write $X_H(s)=P_H(s-1)/P_H(s)$ with negative indices zero. Shifting one quotient down using the factorial bound and then shifting the first Poisson group gives
\[
 0\le U(r,s)/q\le P_r(s-1)/P_r(s)\le s/\beta .
\]
For fixed $s$, the $l_i=1$ term gives $U(r,s)/q-c_{r_i,1}X_H(s)\to0$ in probability, since deleting one quotient changes the law by $O(q)$ and higher terms are $O(q^2)$ before division. Also $\mu_{r_i}/q=c_{r_i,1}+O(q)$. The bounds justify passage of moments and log products. Since $r_i=0$ with probability tending to one, shifting the sum yields
\[
 \lim_{D\to\infty}A_i/(kq)
 =-\E_{P_H}[(X_H-1)\ln P_H]=\E_{P_H} X_H\ln X_H .
\]

For the cost, replace $h_{r'_i}$ by $h_{r_i}$ only inside the full expectation, by symmetry. With $Z_*=r_i/x_i$ the difference becomes
\[
 \E[\Psi(Z_*+yU/q)-\Psi(Z_*+y\mu_{r_i}/q)].
\]
For nonzero residue $Z_*\ge1$ eventually. Conditional on $B_0$ the linear term cancels and the remainder is bounded by a constant times $\E[(U-\mu_{r_i})^2|B_0]/q^2$, uniformly bounded by the shift estimate. These residues contribute $o(1)$ after averaging. At zero residue the limit is $\E_{P_H}\Psi(yX_H)-\Psi(y)$. This cancellation avoids dropping two separately large terms.

For an extra group $t_h=\lambda_h$. Poisson shifting gives $A_h=\lambda_h\E_{B_0}D_{\rm KL}(P_r(\cdot-h)\Vert P_r)\ge0$. Its cost is bounded independently of $D,k$ by conditional Jensen and the Poisson second moment. Thus the limiting score is bounded below by
\[
 \frac{(k/2)[y\E X_H\ln X_H-\E\Psi(yX_H)+\Psi(y)]-C_H}{k/2+H}.
\]
Take $k\to\infty$. Completing the generating function by adding independent Poisson counts couples $S_H\sim P_H$ increasingly to a geometric variable of probabilities $(1-y)y^s$. Since $X_H(s)\le s/y$ by shifting the full frequency-one component, dominated convergence applies. The limiting ratio is zero at zero and $1/y$ elsewhere, proving (\ref{eq:GJ}).

For $\Psi(z)=z^2$ the maximum is $y_*(1-y_*)$. Restoring $b/\delta$ and converting to bits proves Theorem J.1. In particular $a_cd=1$ in Fig.~1. For any prescribed error choose $H,k,D,T$ in that order, then use the construction for all sufficiently small biases. No approximation uniform in the number of groups is used.

\sub{J.5\quad The large-block end of Appendix G.}
For Fig.~1, writing $U_*=2y_*(1-y_*)$ in nats, one also obtains
\[
 \lim_{x\to\infty}H(x)=U_*,\qquad
 \inf_{d>0}C(d)/d^2=1/(4U_*).
\]
Indeed any fixed construction just obtained has length $L(\Delta)=s/\Delta+O(1)$ for fixed $s>0$ and limiting normalized rate at least $U_*-\epsilon$. At $\Delta=x/n$, pack $\lfloor n/L(\Delta)\rfloor$ independent copies and pad with pure inputs. For $x>s$ the limiting lower fraction of used positions is at least $1-s/x$. The upper bound holds at every length in the limit. Taking $x\to\infty$ then $\epsilon\to0$ proves the first claim. The second follows by taking the supremum over $x>0$ in Theorem G.1 and maximizing $(xd-C(d))/x^2$ for each $d>0$. This determines the infimum, whereas the short-block converse concerns the supremum.

\newpage
\head{Appendix K\quad When the second moment diverges}
\sub{Theorem K.1.}
Keep the fixed laws of Appendix J without requiring $d<\infty$. Here $D(t)$ denotes a function, independent of the group count in J.4. In each active direction relabel the excitation as 1 and put
\[
 D(t)=\ell-\E\frac{L}{1+t(L-1)}
     =t\E\frac{L(L-1)}{1+t(L-1)}.
\]
Suppose in each such direction there are $C,t_0>0$ and $0<\gamma\le1$ with
\begin{equation}\label{eq:powerK}
 0<D(rt)\le C r^\gamma D(t)\qquad(0<r\le1,\ 0<t\le t_0).
\end{equation}
Then $\Q/C_{\rm diag}\to1$. In particular if $D(rt)/D(t)\to r^\alpha$ for each $r>0$, $0<\alpha\le1$ (possibly different indices in the active directions), then
\[
 \Q\sim\frac{\delta}{\ln2}\max_i b_i y_{\alpha_i}(1-y_{\alpha_i}^{\alpha_i}),
 \qquad
 \ln y_\alpha=(1+\alpha)(y_\alpha^\alpha-1)/\alpha,\quad 0<y_\alpha<1,
\]
where $b_i$ is the contact point below. Condition (\ref{eq:powerK}) follows in this example by iterating the ratio at $1/2$ with any $\gamma<\alpha$ and using monotonicity near zero. The condition does not include arbitrary slowly varying tails.

\sub{K.1\quad Rescaling the classical bound.}
In the inward coordinate of Section 8, $f''(t)=(aD(t)-\delta)/(t(1-t))$. The function $D$ is concave, vanishes at zero and has right slope $d_i>0$ possibly infinite, by separating $L<1$ and $L\ge1$ in its expectation. Thus it increases near zero and $D(t)\ge ct$ there. As in Section 8 the convex minorant replaces each active endpoint interval by a chord, with contact determined by
\[
 \int_0^b(aD(t)-\delta)\frac{dt}{1-t}=0 .
\]
The integrand changes sign once locally, and the remaining interior is convex for small bias by strict separation of the curvature function from $\eta$ away from active endpoints. The slope test is valid since $f''=O(1/t)$. We have $b\to0$ and $a(1-b)D(b)/2\le\delta\le aD(b)$ by concavity, hence $b=O(\delta)$.

Along any sequence choose a subsequence with one fixed maximizing direction for the chord gap. Extract further so $R_b(t)=aD(bt)/\delta$ converges locally uniformly to $R(t)$ on $[0,\infty)$. Indeed the functions are concave, bounded by $C't^\gamma$ up to one and by $C't$ above one on each eventual compact interval. This gives equicontinuity away from zero and control at zero. The contact equation gives $\int_0^1R(t)\,dt=1$. Put
\[
 \Psi(z)=\int_0^z(z-t)R(t)\frac{dt}{t}.
\]
It satisfies the hypotheses of J.4. The chord gap at $by$ divided by $b\delta$ tends uniformly on $[0,1]$ to $G(y)$ in (\ref{eq:GJ}). Indeed its second derivative is $(R_b(y)-1)/(y(1-by))$. After removing $-1/y$ the remainder is dominated by $C(y^{\gamma-1}+1)$, so integrate twice with zero endpoint data. The maximum is positive and interior by the behavior of $-y\ln y$ near zero. For regular variation $R(t)=(1+\alpha)t^\alpha$ by normalization, giving $G(y)=-y\ln y-(y-y^{1+\alpha})/\alpha$. Differentiation gives the unique interior maximum stated above since $G''$ changes sign once from negative to positive and $G'(1)=0$.

\sub{K.2\quad Entropy cost without a second moment.}
We establish (\ref{eq:scoreJ}) along this subsequence using its $b,\Psi$ and the same finite input as J.1. Fix $R_0>1$ and set $Z'=Z\,{\bf1}_{Z\le R_0/b}$ in (\ref{eq:actualJ}). The defining formula for $D$ at $t=b/R_0$ gives
\[
 \E[L\,{\bf1}_{L>R_0/b}]\le C D(b/R_0)\le C'\delta R_0^{-\gamma}.
\]
Indeed on that tail the integrand is at least a fixed multiple of $L$ and the negative part is $O(t)=O(D(t))$. The affected patterns have mass $O(\delta R_0^{-\gamma})$ by a union bound on $O(1/b)$ background sites and at most $kT$ excited sites, using the diagonal flag effects. The background tail probability is bounded by $b/R_0$ times the tail mean. Truncation decreases each mass, and the absolute entropy difference is at most the pattern mass times the log of the fixed label count. Thus this is also the order of the error in $J$, with constant independent of $R_0$.

First evaluate at the deterministic means $B=\E Z',v$. The ordered sums are multi-affine across sites. Since $B-v=\delta+O(\delta R_0^{-\gamma})$, the first-order calculation of J.3 gives
$(\delta/u)\sum A_i+O(\delta R_0^{-\gamma}+\delta^2)$.
Restore the random pairs one site at a time. At each step a label mass conditional on the other sites is $D_0+(G_1Z'+G_2W)/M_i$ with nonnegative coefficients. For $D_0>0$ the expected entropy change is exactly
\[
 -D_0\E\phi\left(\frac{G_1Z'+G_2W}{M_iD_0}\right)
 +D_0\phi\left(\frac{G_1B+G_2v}{M_iD_0}\right),
 \qquad \phi(w)=(1+w)\ln(1+w)-w .
\]
Only the random term splits as a sum because $Z'W=0$.

For $P(y)>0$ replace $(D_0,G_1,G_2)$ on the left by
$(P(y),P(y)m_i/u,P(y)t_i/u)$ and on the right by the same triple with $m_i,t_i$ exchanged. Here are details controlling the total error for fixed $R_0$.

First $b\E (Z')^2=O_{R_0}(\delta)$ by the formula for $D(b)$ on $2\le L\le R_0/b$ and $b=O(\delta)$. Hence $M_i^{1-j}\E(Z')^j=O_{R_0}(\delta)$ for every fixed integer $j\ge2$, using the cutoff. Normalized site sums converge in probability to $u$ by the variance bound and have bounded moments of every fixed order. In the moment expansion a repeated index contributes the preceding bound and single indices contribute bounded factors. This works for arbitrary subsets replaced by means. The difference between products of sums and distinct-index sums tends to zero in $L^1$ by the repeated-index estimate, hence in each fixed $L^p$ by interpolation. Removing the chosen site leaves these limits unchanged. Assigning it to a left or right slot gives respectively $n_i$ or $n'_i$ choices and a factor $1/u$. Thus the triples converge in every fixed $L^p$ uniformly in the replacement step.

Second, except with probability $O(\exp(-c/b))$, each group has positive fractions of remaining sites with $Z'$ and with $W$ bounded below by positive constants. Use a fixed interval of positive finite likelihood with positive background probability, the erasure event, and concentration of independent indicators. Deterministic means satisfy both lower bounds for sufficiently small bias. Even if the two sets overlap, choosing finitely many distinct sites successively leaves positive fractions. Thus $D_0$ is bounded below on this event for each positive label. On the exception use the original entropy difference, bounded by a polynomial in $1/b$ at fixed cutoff, including when $D_0=0$.

Finally the derivatives of $D_0\phi(gz/(M_iD_0))$ in $g,D_0$ are bounded in absolute value on the good event by $Cg(z/M_i)^2,Cg^2(z/M_i)^2$, respectively. These follow from $\ln(1+w)\le w$ and $w-\ln(1+w)\le w^2/2$. The same estimates apply to the combined mean term by the chain rule. Independence and the moment convergence give per-site error $o_{R_0}(1)(1+\E(Z')^2)/M_i^2$, summing to $o_{R_0}(\delta)$ as $b\to0$ at fixed $R_0$. Rounding $1/(uM_i)$ to $b/x_i$ and replacing $M_i-c_i$ by $x_i/(ub)$ have the same negligible effect. The two combined mean terms differ by $O(b^2\delta)$ per site since $B-v=O(\delta)$.

Consequently the cost in (\ref{eq:scoreJ}) uses, up to the errors just bounded,
\[
 \Psi_{b,R_0}(z)=\frac{a\E[\phi(bLz){\bf1}_{L\le R_0/b}]-v\phi(bz)}{b\delta}.
\]
Dropping the cutoff changes this by $O_K(R_0^{-\gamma}(1+\ln R_0))$ on $[0,K]$, by the tail bound on dyadic intervals and $\phi(w)\le w\ln(1+w)$. The uncut function $\Psi_b$ has value and right derivative zero at zero (the tail bound ensures $\E L\ln(1+L)<\infty$). For $z>0$,
\[
 \Psi_b''(z)=\frac b\delta\left(a\E\frac{L^2}{1+bzL}-\frac v{1+bz}\right)
 =R_b(z)/z+o(1).
\]
Indeed $D(t)/t=\E[L^2/(1+t(L-1))]-\ell+D(t)$. Replacing the denominator by $1+tL$ costs $O(D(t)+t)$ at $t=bz$. Using $a\ell-v=\delta$ gives a uniform remainder $O((b/\delta)(D(t)+t+\delta))$ on bounded intervals. Integration twice using the integrable majorant at zero gives $\Psi_b\to\Psi$ locally uniformly. Letting $R_0\to\infty$ after the subsequence limit proves (\ref{eq:scoreJ}).

Now J.4 attains the maximum chord gap to arbitrary relative accuracy along this subsequence. The converse in Sections 7 and 11 holds for every input. Every starting sequence admits such a subsequence, proving Theorem K.1. The construction places no bound on excitation number uniform in the requested accuracy.

\newpage
\head{Appendix L\quad Changing the measurement while keeping the noise fixed}
\sub{L.1\quad Continuous records.}
Write $K_*=2y_*(1-y_*)/\ln2$ as in J.1, with $y_*$ the small root. On survival the receiver obtains a standard Borel record and the qubit after one positive diagonal filter per outcome. Its diagonal entries are the square roots of the densities of $P_0,P_1$ relative to a common measure. The erasure branch is unchanged. When the record is discarded the off-diagonal multiplier is $s=\int\sqrt{dP_0\,dP_1}$. For a given $s$, all these readouts can be realized with the same two environment vectors of overlap $s$. Mapping the vectors to the two square-root densities preserves their Gram matrix, after which the record is a position measurement. The positivity restriction matters. A flagged mixture of identity and Pauli $Z$ with the same multiplier admits perfect phase correction on survival.

Classical randomization of a record increases the available quantum capacity in the weak sense \cite{noiseorder}. Indeed, given the coarse outcome, the receiver can measure again with the positive square roots of the conditional fine-record laws under the two pointers. Multiply the two filters and discard the coarse record. This simulates the finer instrument because the randomization kernel is common to both pointers. Null conditionals can be filled arbitrarily. Equal likelihood ratios may therefore be merged losslessly.

Keep $\eta,a_c,\delta$ from J.1, let $\ell=1-\eta$ and assume $0<s<\ell$. Replace the sum defining $d$ by the corresponding integral. Then
\[
 B=\lim_{\delta\downarrow0}\Q/\delta^2=K_* /(a_c d),\qquad 1/\infty=0.
\]
For the upper bound retain both exclusive sets separately and refine finite partitions of the common part until they generate it. Conditional means of the likelihood converge almost surely, and their second moments converge in the extended sense by Jensen and Fatou. Apply J.1 before refining. For a finite minimizing direction write $L=dP_1/dP_0$ on the background support, including zero. Round $L$ randomly to adjacent multiples of $h$, keeping its conditional mean. Use the grid law under $P_0$ and its tilt by the grid value, adding the exclusive mass $\eta$ separately. Resampling the record conditionally on the grid under the background recovers both original classical laws. Thus the grid supplies a quantum lower bound. The chosen direction remains active, its second moment increases by at most $h^2/4$, and both grid indices have finite mean and hence finite entropy. Apply J.1 then send $h$ to zero.

Interpolation gives $\ell^3\le s^2\E_0L^2$, with equality for constant positive likelihood on its support. The rows $(1-s^2/\ell,s^2/\ell,0)$ and $(0,\ell,1-\ell)$ attain it. For $\eta=0$ this gives $B\le2K_* /(s^{-2}-1)$. With mutually absolutely continuous laws and equal directional second moments, the sharper bound is one quarter as large. Indeed for $U=dP_1/d(P_0+P_1)$ under the midpoint measure, $r=2\sqrt{U(1-U)}$ has mean $s$ and the average directional chi-square divergence is $4\E(r^{-2}-1)$. Jensen is sharp at constant $r$. This symmetric inequality and the minimum time below also follow by applying the fluctuation bound of \cite{salazar} to the tagged pair $(P_0,P_1)/2$ and its swap.

\sub{L.2\quad Independent clocks.}
From here on $\eta=0$ and $\delta=\Delta=2a-1$. Monitor a pointer with record $X_t=\pm t+W_t$ for pointer 1 or 0 respectively, where $W$ is standard Brownian motion \cite{continuous}. Take a public independent duration $\tau$ of finite mean, renewed each use. Then $L=\exp(2X_\tau)$, $s=\E e^{-\tau/2}$ and $d=\E e^{4\tau}-1$. Thus fixed duration gives the largest coefficient at given $s$, namely $2K_* /(s^{-8}-1)$ by Jensen. With the additional equality $\E\tau=m>-2\ln s$, the optimum uses $0,z$ with mass $m/z$ at $z$, where $(1-e^{-z/2})/z=(1-s)/m$. The left side decreases strictly and $z>m$. To see sharpness, subtract $A+Bt+De^{-t/2}$ from $e^{4t}$ to interpolate at $0,z$ with tangency at $z$. The interpolation system is invertible by Rolle's theorem. The difference has at most one zero of its second derivative, so its only zeros on the half-line are the specified simple and double zeros. Its sign is positive elsewhere. Integrate to get the minimum $1+m(e^{4z}-1)/z$ of the exponential moment.

Even at this same $(s,m)$ every finite exponent $\beta>2$ is possible. Include weight $w>0$ of an exponential clock of rate $\lambda=2\alpha(1+\alpha)$ with $\alpha=1/(\beta-1)$. For small fixed $w$, subtract its two moments and normalize the remainder. The residual pair $(s',m')$ still satisfies $e^{-m'/2}<s'<1$, so use the two times just constructed. Under pointer 1 the exponential component has log-likelihood density
$\lambda\exp[(z-\kappa|z|)/2]/(2\kappa)$ with $\kappa=1+2\alpha$, by its moment generating function $\lambda/(\lambda-2t-2t^2)$. Consequently the function $D$ in K.1 satisfies, with $A=w\lambda/(2\kappa)$,
\[
 D(t)=A t^\alpha\int_t^\infty\frac{u^{-\alpha}}{1+u}\,du+O(t).
\]
Indeed replacing $L-1$ by $L$ in $\E_1[t(L-1)/(1+t(L-1))]$ costs $O(t)$, as do bounded times and $L<1$. This gives $D(t)\sim A\pi t^\alpha/\sin(\pi\alpha)$ for $0<\alpha<1$ and $At\ln(1/t)$ for $\alpha=1$. In both cases
\[
 \Q\sim b\delta\,y_\alpha(1-y_\alpha^\alpha)/\ln2,\qquad
 D(b)\sim2(1+\alpha)\delta
\]
with $y_\alpha$ from K.1. The latter case gives a logarithmic correction to the quadratic law.

Here is the continuous-record justification. Bin $L$ on a geometric grid of ratio $e^h$ for an upper bound, or round between grid points preserving the mean as in L.1 for a lower bound. Both log indices have finite absolute mean under both pointers since $\E_i|\ln L|\le2m+2\sqrt m$. In either direction the coupled likelihood changes by a factor in $[e^{-h},e^h]$ (use the tilted joint law for reverse rounding). In
$D(t)=t(\E_0[L^2/(1-t+tL)]-1)/(1-t)$
the expectation changes by a factor within $e^{\pm2h}$ and stays away from one near zero. Both grid profiles thus satisfy the power bound of K.1 and lie between $(1\pm o_h(1))D$ near zero. Larger curvature decreases every endpoint chord gap. For $cD$ the tangent population scales by $c^{-1/\alpha}$ relative to $D$ by the integral tangent equation of Section 8, and the normalized chord profile is unchanged. Apply K.1 to the fixed grids, compare their maximal gaps to these two scaled profiles, then let $h\downarrow0$. No regular variation of a rounded law is needed.

\newpage
\head{Appendix M\quad Stopping the measurement}
\sub{M.1\quad Experiments and time.}
Allow a stopping time for the observed path and an independent public seed. Use the same rule independently on each survival. All records are delivered to the receiver, and all are removed in computing $s$. We charge channel uses, with a separate constraint on duration conditional on survival. Write $Z=e^{X_\tau}$. For finite conditional means,
\[
 dP_1=Z^2dP_0,\quad \E_0Z=s,\quad
 m_0=\E_0\tau=-\E_0\ln Z,\quad m_1=\E_1\tau=\E_0 Z^2\ln Z .
\]
The Gaussian path densities relative to zero drift up to time $t$ are $\exp(\pm X_t-t/2)$. Stop the density martingales on $\{\tau\le k\}$ at bounded time and then let $k$ increase. Both drift laws stop almost surely. This yields the likelihood and the positive square-root instrument even if the reference law need not stop. Brownian isometry gives $W_{\tau\wedge k}\to W_\tau$ in mean square, proving the mean identities. Only $Z$ is needed to reconstruct the record statistically.

Weak-measurement decompositions use random walks to implement a prescribed measurement \cite{weakwalk}. Sequential tests on continuous quantum records optimize decision performance and stopping time \cite{seqquant}. Here the receiver retains the record and a residual quantum system. We optimize the communication rate under constraints on both pointer laws. Related sharp divergence bounds control relative entropy under two ordered chi-squared constraints \cite{orderedchi}. Our optimization fixes overlap and mean costs and also accounts for rare records carrying a nonvanishing part of a time budget.

Two values $x<1<y$ of $Z$ are implemented by first exit from $(\ln x,\ln y)$ \cite{thresholds}. Both means are finite by geometric tails at integer times. The lower probability under 0 is $(y^2-1)/(y^2-x^2)$. More generally a law $P$ of $Z>0$ with second moment one and finite absolute logarithmic moments under both pointers is implementable. Mix intervals with measure
\[
 (y^2-x^2)\,dP(x)dP(y)/\int_{z<1}(1-z^2)dP(z),\qquad x<1<y .
\]
The remaining mass $P\{1\}$ stops immediately. The formula follows by multiplying by the two exit probabilities and integrating, a two-point mixture of the type used in probability embeddings \cite{embedding}. When the denominator vanishes stop immediately. Integrating the two mean identities gives finite costs.

\sub{M.2\quad Sharp two-point bounds.}
Fix $0<s<1$. Define
\[
 y=s+\frac{1-s^2}{s-x},\quad w=\frac{y-s}{y-x},\quad 0<x<s.
\]
Under pointer 0 put masses $w,1-w$ at $x,y$. Write $f(x)=m_0$, $g(x)=m_1$ and $d(x)=\E_0 Z^4-1=(1-s^2)(x+y)^2$. Here $f$ decreases from infinity to $-\ln s$, and $g(x)=f(1/y)$ increases between the opposite limits. Indeed the derivative of the expectation of a test function $F$ is
$w[F'(x)+F'(y)-2(F(y)-F(x))/(y-x)]$, negative for $F=-\ln$ by strict concavity of its derivative. The crossover at $x=s/(1+v)$ gives $m_*=v\,\operatorname{artanh}v$, $v=\sqrt{1-s^2}$.

For any law with these first two moments $s,1$ we have the following comparisons to the two-point law at $x$, with $D_1=\E_0Z^4-1$:
\[
 m_0\le f(x)\ \Rightarrow\ D_1\ge d(x),\qquad
 m_1=g(x)\ \Rightarrow\ D_1\ge d(x),\qquad
 m_1\le g(x)\ \Rightarrow\ m_0\ge f(x).
\]
For each comparison subtract a quadratic polynomial from, respectively,
\[
 z^4-\lambda\ln z,\qquad z^4-\lambda z^2\ln z,\qquad
 -\ln z+\lambda z^2\ln z ,
\]
choosing the three coefficients and $\lambda$ separately to give double zeros at $x,y$. The homogeneous interpolation systems are nonsingular because the third derivative of the extra basis function never vanishes. The three third derivatives are $24z-2\lambda/z^3$, $24z-2\lambda/z$, $2(\lambda z^2-1)/z^3$. Rolle's theorem forces $\lambda>0$ and exactly one simple third-derivative zero. Thus each difference has exactly the two specified double zeros and is positive elsewhere by its sign at infinity. Integrating proves the comparisons, with equality only on this pair. This gives explicit extremizers for a constrained divergence problem \cite{divergences}.

\sub{M.3\quad A time ceiling and exact means.}
For $m>m_*$ put $x_-=f^{-1}(m)$, $x_+=g^{-1}(m)$. Then $x_-<x_+$. Under $m_i\le m$ the largest fixed-rule coefficient is $2K_*/d(x_-)$ by the first comparison and pointer exchange. The third comparison rules out smaller budgets than $m_*$ and enforces the symmetric experiment at equality. For $m_0=m_1=m>m_*$ the supremum of fixed-rule coefficients is instead $2K_*/d(x_+)$ by the second comparison. Equality is impossible since $f(x_+)<m$. To approach it, mix the rules at $t\downarrow0$ and $b$ with weight $(m-f(b))/(f(t)-f(b))$ on the first. At $b=x_+$ the mixed second mean is too small and at any fixed slightly larger $b$ it is eventually too large. Continuity gives $b\to x_+$, and $d(t)$ stays bounded. The means are exact and all time moments finite for each rule.

The same argument covers unequal ceilings $M_i>-\ln s$. Set $l=f^{-1}(M_0)$, $h=g^{-1}(M_1)$. Feasibility requires $l\le h$ by the third comparison. Equality forces the indicated pair. In the interior the mixture just used works with $M_0,M_1$ replacing the two means. Minimizing over directions gives fixed-rule coefficients $2K_*/d(f^{-1}(\max_i M_i))$ for ceilings and $2K_*/d(g^{-1}(\min_i M_i))$ for exact means. Exchange maps the interval by the decreasing involution $x\mapsto1/y$.

\newpage
\sub{M.4\quad Optimization over families.}
Represent each experiment by the distribution $\mu$ of the posterior $U$ in L.1. For any family at fixed $s$, let $\mathcal C$ be its weak closure on $[0,1]$. Define $D_1=2\int u^2/(1-u)\,d\mu-1$ and $D_0$ by reflection, with infinite endpoint values. Then
\[
 \lim_{\delta\downarrow0}\sup_{\rm family}\Q_\delta/\delta^2
 =\max_{\mu\in\mathcal C}2K_*/\min_i D_i .
\]
The objective is upper semicontinuous by lower semicontinuity of the divergences. Extract a weak limit along any competing sequence. Bin at continuity points of that limit, merging limit-null cells into occupied ones. The two-row probability matrices $P_j\to P$ have full row rank for sufficiently fine bins since $s<1$. For $k$ bins take $G=(1-\epsilon)I+\epsilon{\bf1}{\bf1}^\top/k$. The matrices
$G_j=G+P_j^\top(P_jP_j^\top)^{-1}(P-P_j)G$
are eventually stochastic, tend to $G$ and give $P_jG_j=PG$. Thus L.1 bounds every competing channel by the same finite experiment $PG$. Apply J.1, send $\epsilon$ to zero, then refine. Conditional posterior means converge to $U$ almost surely, so Jensen and Fatou give both extended divergences. This also covers two infinite divergences.

Conversely, couple weakly convergent posteriors with $\E|U_j-U|\to0$ by quantiles. Resample $U$ at the receiver conditional on $U_j$. With respect to the coupling the two diagonal filter amplitudes are $\sqrt{2(1-U)},\sqrt{2U}$ and their $j$ versions. On any pure input with reference the mean squared vector difference is at most $2\E|U_j-U|$. Cauchy--Schwarz bounds the output trace norm error by twice its square root, hence by $n$ times that bound on $n$ uses. A fixed finite code for the limiting channel is approximated with vanishing error. For completeness, the decoded $M$-dimensional channel with entanglement trace distance $t$ (half trace norm) has coherent information at least $(1-2t)\log_2 M-(1+t)h_2(t/(1+t))$ by conditional entropy continuity \cite{winterbound}. Repeat this finite channel, divide the achievable rate by the inner length, and only then let the inner error vanish. Capacity is therefore lower semicontinuous. Optimize at fixed $\delta$ over the closure and apply L.1 to a maximizing posterior if the maximum coefficient is positive. A finite direction has no exclusive mass, so $\eta=0$ there.

For exact means and ceilings the closures coincide. In the interior mix first with an arbitrarily small amount of a rule with both means strictly slack. For resulting means $b$ add weights solving $[a-b,a'-b]r=M-b$ where $a=(T,c)$ and $a'=(c,T)$ are mirrored pairs with $T\to\infty$, $c\to-\ln s$. Then $Tr\to M-b>0$ componentwise. This enforces exact means with vanishing change of experiment. Conversely both mean ceilings are weakly closed by lower semicontinuity of the relative entropies. Thus optimizing separately at each noise level under exact means gives the ceiling coefficient. Appendix N quantifies the time fluctuations required.

\newpage
\head{Appendix N\quad A joint limit for time fluctuations and capacity}
\sub{Theorem N.1.}
Use M.1 with $m_0=m_1=m>m_*$ and $s$ fixed. Fix real $q>1$. At each $\delta=2a-1>0$ optimize over rules with $\max_i\E_i\tau^q\le V_\delta$, where $V_\delta\to\infty$ and $\delta^{q-1}V_\delta\to C$. In the notation of M.2--3,
\begin{equation}\label{eq:curveN}
 \lim_{\delta\downarrow0}\frac{\sup\Q_\delta}{\delta^2}
 =\max_{x_-\le x\le x_+}\frac{2K_*}{d(x)}
 \left[1-\frac12\left(\frac{(m-g(x))^q}{C}\right)^{1/(q-1)}\right]_+^2 .
\end{equation}
At $C=0$ keep only $x_+$, and at infinity use bracket one. Rules may change with noise but are independently repeated within the channel. Every fixed $0<C<\infty$ gives a value strictly between the two endpoints. Moving left from $x_+$ gains linearly in $1/d$ and loses only a higher order in the bracket. At $x_-$ the penalty is positive. The maximum increases strictly with $C$ because its maximizing point has positive score and lies below $x_+$. Compactness gives continuity, including at the endpoints.

\sub{N.1\quad Locating the missing mean.}
Consider any competing sequence. Use the chord bound of Section 7 for each experiment. For continuous records apply it first to increasing finite partitions generating the record. The binary-input flag mutual informations converge by bounded convergence of posterior entropies and increase monotonically. The limit is continuous in the prior by dominated convergence, since the mixture density times binary entropy is dominated by the sum of the densities times $\ln2$. Thus convergence is uniform on the compact prior interval and passes to the lower convex envelope. The interior curvature follows by differentiation on compact subintervals, or by passing bounded curvatures to the limit there.

Label the larger endpoint gap as direction 1, exchanging pointers along a subsequence if needed. Write $L=Z^2$. The function whose lower convex envelope gives the bound has second derivative $(aH(t)-\delta)/(t(1-t))$, where
\[
 H(t)=1-\E_0\frac{L}{1-t+tL}
 =t(1-t)\E_0\frac{(L-1)^2}{1-t+tL}\ge2(1-s)t(1-t).
\]
The inequality uses $(1+\sqrt L)^2\ge1-t+tL$. The function $H$ is concave and zero at both ends. Thus only two endpoint intervals need replacement by tangent chords. Their lengths are uniformly $O_s(\delta)$ since the initial tangent equation is $\int_0^b(aH(t)-\delta)/(1-t)\,dt=0$ and the lower bound makes this integral positive by $b=A_s\delta$ for a sufficiently large constant. The argument at the other end is identical.

Extract a weak posterior limit as in M.4. Its two means are at most $m$, excluding endpoint atoms. Write $m'_1$ for its second mean, $h=m-m'_1$, and $D$ for its $D_1$. First take a subsequence with $H(\delta)/\delta$ bounded. Here and below $H$ is evaluated for the current experiment. Expressing the integral under pointer 1 shows that
$\E_1[\min(L,1/\delta);L\ge2]=O(1)$.
For $A_\delta=\{\ln Z>2\ln(1/\delta)\}$ this implies $P_1(A_\delta)=O(\delta)$. The contribution to $\E_1\ln L$ from $R<L\le1/\delta$ is $O(\ln R/R)$ for $R>e$, and that from $1/\delta<L\le\delta^{-4}$ is $O(\delta\ln(1/\delta))$. The negative tail is uniformly integrable since $\E_1(1/L)=1$. Passing bounded truncations to the limit therefore gives
$\E_1[\ln Z;A_\delta]\to h$.
Since $\E_1 W_\tau^2=m$, Cauchy--Schwarz gives $\E_1[\tau;A_\delta]\to h$. By H\"older,
\[
 \liminf P_1(A_\delta)/\delta\ge b=(h^q/C)^{1/(q-1)} .
\]
Take $b=0$ for $h=0$ or $C=\infty$. Positive $h$ at $C=0$ contradicts the boundedness assumption. On $A_\delta$ the integrand of $H(\delta z)$ under pointer 1 tends uniformly to one for $z$ in compact subsets of $(0,\infty)$. On a disjoint compact likelihood interval use weak convergence with continuous cutoffs, then exhaust $(0,\infty)$. For any $z_\delta\to z>0$ this proves
\[
 \liminf H(\delta z_\delta)/\delta\ge b+zD .
\]
In particular $D<\infty$ on this subsequence.

\sub{N.2\quad From curvature to the converse.}
Let the chord length be $\delta r$ and evaluate at fraction $y$. Integrating the second derivative twice gives the gap in nats divided by $\delta^2$ as
\[
 r\int_0^1\frac{\min(v,y)-vy}{v(1-\delta rv)}
           [1-aH(\delta rv)/\delta]\,dv .
\]
Extract limits of $r,y$, denoted by the same letters. The positive part has a constant majorant. At $r=0$ or endpoint $y$ the upper limit is at most zero. If $H(\delta)/\delta\to\infty$, concavity with the two zero endpoints forces $H(\delta z_\delta)/\delta\to\infty$ at every positive limiting $z$, excluding a positive limiting gap. Otherwise reverse Fatou bounds the gap by
\[
 r(1-b/2)(-y\ln y)-Dr^2y(1-y)/4.
\]
For $b<2$ maximize first in $r$ and then in $y$. The remaining factor $y(\ln y)^2/(1-y)$ is maximal at $y_*$. Dividing by $\ln2$ gives $2K_*[1-b/2]_+^2/D$. By M.2, $g(x_-)\le m'_1\le m$ and $D\ge d(g^{-1}(m'_1))$. This proves the upper bound for unrestricted inputs.

\sub{N.3\quad A rule with exact mean times.}
Fix $0<C<\infty$ and an interior $x$ giving positive score. Put $h=m-g(x)$, $j=m-f(x)$ and choose $b<b'<2$ with $b=(h^q/C)^{1/(q-1)}$. Set $T=h/(b'\delta)$ and $R=\delta^{-1/2}$. Mix the rule $x$ with the pair at $e^{-R}$ and the mirror of the pair at $e^{-T}$. Each has the prescribed $s$. With $c=1-s^2$ the two added rules have mean vectors $(cR+o(R),O(1))$ and $(O(1),cT+o(T))$. Subtract the main mean vector from each column and solve the two linear equations for the deficits $(j,h)$. The resulting positive weights are asymptotic to $j/(cR)$ and $h/(cT)$. The probability under pointer 1 of the last rule exiting at $T$, including its selection, is $e_\delta\sim b'\delta$.

For drift $+1$ this last exit time is bounded by the unrestricted hitting time of $T$, whose tail beyond $t\ge2T$ is at most $\Pr(X_t<T)\le e^{-t/8}$. Thus all fixed powers of the time divided by $T$ are uniformly integrable. The scaled time differs from the upper-exit indicator by a quantity tending to zero in mean square, by Brownian isometry and the bounded other boundary. Its $q$th moment tends to $c$. Under the opposite drift hitting the bounded boundary has uniform exponential tails. The reflected argument applies to $R$. Hence $\delta^{q-1}\E_1\tau^q\to h^q/(b')^{q-1}<C$ and $\delta^{q-1}\E_0\tau^q\to0$.

\sub{N.4\quad Quantum inputs for a changing experiment.}
On the high exit the receiver further projects in the pointer basis and keeps the result. This degradation gives an exclusive mass $e_\delta$ for 1 and $e_\delta e^{-2T}$ for 0. On the background support the new $L$ is uniformly bounded, has mean $1-e_\delta$, and has second moment tending to $1+d(x)$. Put
$\epsilon=a(1-e_\delta)-(1-a)\sim(1-b'/2)\delta$.
The chosen direction need not minimize the exclusive mass. A fixed-law invocation of J.1 would not establish this lower bound.

Use any fixed finite input prescription of J.1 with $u=1/2$, $b_0=2\epsilon/(u d(x))$, $M_i=\lceil x_i/(u b_0)\rceil$. For clarity, the unnormalized weight before the factors $F_i$ of J.2 at counts $n,n',c$ is
\[
 \frac{{\bf1}_{\rm allowed}}{Z_0}
 \prod_i\frac{z_i^{n_i+n'_i}}{n_i!n'_i!}
 \frac{(ae_\delta z_i/u)^{c_i}}{c_i!}
 \frac{(M_i)_{c_i}}{M_i^{c_i}} .
\]
Indeed choosing the exclusive sites supplies precisely the last two factors. Keep the external normalization $Z_0/Z_M$ of (\ref{eq:actualJ}). This expression needs no Poisson normalization at nonzero $e_\delta$. For every fixed flag pattern the two spectra have equal total mass. Factoring out $e_\delta^{\sum c_i}$ cancels the logarithm of this factor exactly in their entropy difference. The remaining weights are bounded and $F_i\to1$ in mean square since only an $O(1/M_i)$ fraction of tuple pairs intersect. The limiting weights at fixed $c$ are symmetric under exchange of the arms. Entropy continuity and the finite cutoff therefore make the entire $c\ne0$ contribution $o(\delta)$.

For $c=0$ the central label law is exactly the one with no exclusive flags. With $B=a(1-e_\delta)$ and $v=1-a$ the mean of $F_i(l,j)$ is
$(M_i)_{l+j}M_i^{-l-j}(B/u)^l(v/u)^j$.
Antisymmetrizing gives $(l-j)\epsilon/u+O(\delta^2)$. In J.3 the centered linear terms now have fourth moments $O(\delta^2)$ by uniform boundedness of individual observations. Terms with two or more centered factors have $L^2$ norm $O(\delta)$ by the same orthogonality of distinct site sets. Thus the squared deviations divided by $\delta$ are uniformly integrable, and the entropy remainders are $o(\delta)$ at each of the finitely many positive central labels. Zero labels stay zero. Mixed covariance terms cancel, and the variance difference is
\[
 \frac{a\E_0L^2-v-B^2+v^2}{M_i u^2}
 =\frac{u d(x)+o(1)}{M_i u^2}.
\]
Consequently $J=(\epsilon/u)\sum_i A_i-[d(x)/(2u)]\sum_i V_i/M_i+o(\delta)$ in nats. Dividing by all sites, applying (\ref{eq:scoreJ}) and J.4 with the quadratic cost and only then optimizing the finite prescription gives at least $2K_*(1-b'/2)^2/d(x)$ in bits after division by $\delta^2$. Send $b'$ down to $b$ and approximate endpoints from within. At $C=\infty$ use arbitrary finite $C$ first. At $C=0$ use the fixed finite mixtures in M.3, eventually feasible since $V_\delta\to\infty$.

\sub{N.5\quad Change of optimizer.}
Put $t=x+y$, $t_\pm=t(x_\pm)$ and $G(t)=g(x)$. Since $xy=st-1$,
$\E_0[1/(Z+u)]=(u+t-s)/(u^2+tu+st-1)$.
In the integral representation of $\ln Z$ multiply by $Z^2$, divide $Z^2/(Z+u)=Z-u+u^2/(Z+u)$ and differentiate to obtain
\[
 G'(t)=(1-s^2)\int_0^\infty\frac{u^2\,du}{(u^2+tu+st-1)^2}>0,\qquad G''(t)<0.
\]
On this compact parameter range $st-1$ stays positive and the differentiated integrands decay at least quadratically. Set $H=(m-G)^{q/(q-1)}$, $\lambda=1/(2C^{1/(q-1)})$, $J_0=H-tH'$. Maximizing the square root in (\ref{eq:curveN}) up to a constant amounts to maximizing $(1-\lambda H)/t$, positive at $t_+$. Its derivative is $(\lambda J_0-1)/t^2$. As $J_0'=-tH''<0$ in the interior and $J_0(t_+)=0$, the unique maximizer is $t_-$ for
$C\ge C_*=[J_0(t_-)/2]^{q-1}$ and solves $\lambda J_0=1$ otherwise. At $\lambda_*=1/J_0(t_-)$ the optimized value and its first derivative agree on the two sides. Its second derivative is zero on the left and tends to $J_0(t_-)/(\lambda_*^2 t_-^3 H''(t_-))>0$ from the right, by implicit differentiation. Squaring and changing back to $C$ preserves the jump. This concerns a constrained optimum.

For a target coefficient $B$ strictly between the endpoints, the infimum of the worst conditional moment needed for $\Q_\delta\ge B\delta^2$ is asymptotic to
\[
 \delta^{1-q}\min_{\substack{x_-\le x\le x_+\\Bd(x)<2K_*}}
 \frac{(m-g(x))^q}{[2(1-\sqrt{Bd(x)/(2K_*)})]^{q-1}} .
\]
This follows by bracketing the inverse of the strictly increasing continuous curve with two fixed budgets. For $q=2$ the variance differs by the constant $m^2$.

\sub{N.6\quad Taking the noise limit first.}
Let $B(V)$ denote the coefficient obtained by optimizing with a fixed finite moment ceiling $V$ before taking $\delta\downarrow0$, for $V$ large enough. Put $d=d(x_+)$, $j=m-f(x_+)>0$, and let $F$ be the second interpolating difference of M.2 at $x_+$. Then
\[
 2K_*/d-B(V)\sim (2K_*/d^2)F(0)j^{q/(q-1)}V^{-1/(q-1)}
 \quad(V\to\infty).
\]
Indeed $F(0)>0$, since another zero even at the continuous endpoint would contradict Rolle's theorem. For fixed $V$ the posterior closure preserves both means. To see this, for every $\epsilon>0$,
$|W_\tau|\le\epsilon\tau+S_\epsilon$, where
$\Pr(S_\epsilon>u)\le2e^{-2\epsilon u}$ for $S_\epsilon=\sup_{t\ge0}(|W_t|-\epsilon t)$ by the two exponential martingales. Thus $\|\ln Z\|_{L^q(P_i)}\le(1+\epsilon)V^{1/q}+\|S_\epsilon\|_q$. The bound passes to the closure by truncation, and uniform integrability passes the means. Taking $V\to\infty$ then $\epsilon\downarrow0$ gives a moment bound $V(1+o(1))$.

Use M.4, exchanging pointers to minimize $D_1$. Along optimizing laws $D_1-d=\E_0 F\to0$ by M.3. Their $Z$ laws under 0 converge to the interpolating pair because $F$ is strictly positive off the pair and grows quartically, preserving the first two moments. For fixed $0<\rho<x_+$ the positive log tail is uniformly integrable, so $\E_0[-\ln Z;Z<\rho]\to j$. H\"older gives probability at least $(j+o(1))^{q/(q-1)}V^{-1/(q-1)}$. Multiply by the infimum of $F$ on $[0,\rho]$ and let $\rho$ decrease to zero.

Conversely, assign mass $b/T$ to $e^{-T}$ under 0 and distribute the remainder at two variable nodes near $x_+,y(x_+)$. Impose moments of $Z,Z^2,Z^2\ln Z,-\ln Z$ equal to $s,1,m,m$. At $1/T=0$ the last equation fixes $b=j$. The Jacobian of the first three equations in the first ordinary weight and two nodes is nonsingular. Otherwise a nonconstant combination of the first three functions would have equal values and zero derivatives at both nodes, impossible by M.2. Their derivatives in $b$ vanish at the limit. The implicit function theorem thus gives exact solutions within $O(1/T)$ of the limiting parameters, so $\E_0 F=jF(0)/T+O(T^{-2})$. Use the two intervals of M.1 sharing the upper boundary. Conditional on selecting the long interval, its low exit probability under 0 tends to $1-1/y(x_+)^2>0$. The hitting time estimate of N.3 gives $\E_0\tau^q\sim jT^{q-1}$ and bounded opposite moment. Take $T=(1-\epsilon)(V/j)^{1/(q-1)}$ then let $\epsilon\downarrow0$. Expanding the reciprocal proves the claim without a uniform two-parameter remainder.

\newpage
\head{Appendix O\quad When finite measurement steps change the transition}
\sub{O.1\quad A detector with a finite menu.}
Keep the erasure model, records, and positive amplitudes of Appendices L--N. On each survival the observer can stop or choose a pulse from a fixed finite menu, conditionally on the entire record and public randomization. A pulse $j$ costs $c_j>0$ and has two distinct strictly positive laws on a finite alphabet. Given a pointer and the chosen pulse its outcome is fresh. The cost $\tau$ is the sum of all pulse costs. Stopping at zero is allowed. No control other than selecting these diagonal instruments and stopping is provided. The design resembles controlled sequential testing \cite{adaptivecost}, but the objective here is the capacity of the resulting channel.

Fix $s\in(0,1)$ and equal mean costs $m$. Assume that some rule of overlap $s$ has both costs strictly below $m$. Write $\mathcal T$ for rules with that overlap and means at most $m$, $m_i(\pi)=\E_i\tau$, and $D_i(\pi)=\int(dP_i/dP_{1-i}-1)^2dP_{1-i}$ for the stopped records. These are classical quantities. With the moment ceiling and scaling of N.1, the optimized quantum coefficient under \emph{exact} means is
\begin{equation}\label{eq:menuO}
 \sup_{i,\pi\in\mathcal T}
 \frac{2K_*}{D_i(\pi)}
 \left[1-\frac12\left(\frac{(m-m_i(\pi))^q}{C}\right)^{1/(q-1)}\right]_+^2 .
\end{equation}
At zero keep only $m_i=m$, at infinity drop the penalty. A denominator of infinity gives zero. For $0<C<\infty$ one can restrict the supremum to finite trees. At a given depth the leaf masses under the background and the action flows are linear variables. The likelihood at a given pulse and result history is independent of the policy, so overlap, both means and the directional second moment are linear functionals. Fixing $m_i$ reduces the inner minimization of $D_i$ to a linear program. The depth is not held fixed in the theorem.

\sub{Converse.}
Randomized rules can be represented by common action probabilities at each history since the likelihood of the history does not depend on the public seed. Conditional on the history the seed can be resampled. Extract a pointwise limit of these probabilities on the countable tree. Markov's inequality and the positive minimum cost make the terminal laws tight under both pointers. Thus the limit stops almost surely, the two laws converge in total variation on the leaves, the overlap is preserved, and both limiting means are at most $m$ by Fatou.

Choose direction 1 as in N.1. Everything in N.1--2 down to $\E_1[\ln Z;A_\delta]$ uses only the record laws. The step that needs replacement is the conversion to missing cost. Write $S_n$ for the log likelihood after $n$ pulses, extending actions after stopping arbitrarily. Its increments are bounded and have conditional means at least $\kappa>0$ under 1 by positivity of the minimum relative entropy. Bounded martingale differences imply
$\Pr_1(S_n<\kappa n/2)\le e^{-an}$ for some $a>0$ uniformly in the policy. For example apply the conditional exponential moment bound for a bounded centered variable at a sufficiently small negative argument and iterate. With $N$ the stopping count, on $A_\delta^c$ and $S_N\ge\kappa N/2$ one has $\tau\le 2(\max c_j)S_N/\kappa$. The intermediate likelihood estimate of N.1 makes the expectation here on $N>M$ vanish as first $\delta\downarrow0$ and then $M\to\infty$, since $L\ge e^{\kappa M/2}$. The bad events contribute at most $(\max c_j)\sum_{n>M}ne^{-an}$. Bounded depths converge and eventually miss $A_\delta$. Thus $\E_1[\tau;A_\delta]\to m-m_1(\pi)$ even when different actions have different information per unit cost. The rest of N.1--2 applies unchanged with this deficit and the actual limiting $D_1$. In particular no Brownian representation of the cost is needed.

\sub{Realization.}
Truncate a baseline rule at depth $n$. Under the background the truncated likelihood is the conditional expectation of the terminal likelihood given the stopped prefix. Its second moment converges to the terminal one when finite, by $L^2$ convergence. Both costs and the overlap converge. Correct any overlap error by mixing a vanishing amount of immediate stopping or a fixed deterministic number of repetitions of one pulse with overlap below $s$. These bracket $s$ since the repeated overlap is a power strictly below one for large depth. This also gives a finite strictly slack rule by approximating the assumed one. Mix a small amount of that rule before approximation to obtain finite baselines strictly slack in both costs with the desired limiting score when $C>0$.

Use one fixed pulse, cost $c$, to make a long branch. Under 1 let $\kappa_1$ be its mean log likelihood increment. Stop at first exit of $(-A,T\kappa_1/c)$ for large fixed $A$ and $T\to\infty$. The upper-exit probability $p_T$ under 1 is at least $1-e^{-A}$ by the inverse likelihood martingale. The overlap is at most $e^{-A/2}+e^{-T\kappa_1/(2c)}$ by integrating at the two exits under opposite pointers. Choose $A$ large and mix with immediate stopping to obtain exactly $s$. The weight of the exit rule is bounded away from zero. In what follows $p_T$ includes that weight. The cost under 0 has uniformly bounded moments by negative drift and the fixed lower boundary. Under 1, for $n>2T/c$ the survival probability is exponentially small in $n$ by the same concentration estimate. Thus $\E_1N=O(T)$ and the stopped centered sum has second moment $O(T)$ by orthogonality of martingale increments. Since overshoot is bounded, $\tau/T$ differs from the upper-exit indicator by $o(1)$ in mean square. The tail estimate gives uniform integrability of every fixed power, so the first and $q$th moments are $(p_T+o(1))T$ and $(p_T+o(1))T^q$. Reversing the pointers gives the other long branch.

For a finite strictly slack baseline use N.3 with its actual cost deficits and these two branches. The respective extreme-exit probabilities replace the constant $c$ of N.3, canceling out of both the moment charge and the high-exit mass $b'\delta(1+o(1))$. Project on all high exits of the first long branch as in N.4. All remaining likelihoods are uniformly bounded, including the upper exits of the reversed rule by bounded overshoot. Common outcomes with the same known pointer can be combined. The second moment on the background tends to $1+D_1(\pi)$. Equation (\ref{eq:actualJ}) and N.4 now give precisely the score in (\ref{eq:menuO}) after $b'$ decreases to the prescribed penalty parameter. Exchange pointers for the other direction.

At $C=0$, a finite rule with $m_1>m$ and $m_0<m$ is obtained by mixing the finite slack rule with a small fixed amount of a sufficiently long upper-exit rule. The latter has uniformly bounded opposite mean. Its moments of all orders and $D_1$ are finite at each finite boundary. First mix a baseline with $m_1=m$ slightly toward the slack rule, approximate by finite rules, then correct $m_1$ using a vanishing proportion of this fixed overshooting rule. Now $m_0<m$. To fill this last deficit add a reversed long branch of length scale $R\to\infty$, with weight of order $1/R$, and adjust the baseline's second mean by $O(1/R)$ in either direction by mixing with the two fixed bracketing rules. More explicitly, for each adjusted baseline mix in the reversed branch to hit $m_0=m$. The change of $m_1$ is uniformly $O(1/R)$ near the baseline, so opposite adjustments of a sufficiently large constant times $1/R$ bracket $m$. Continuity gives both equalities. The reversed rule has bounded likelihood, so the directional second moment converges. Each resulting fixed experiment has all cost moments finite and is eventually feasible. Apply L.1 and take the successive approximations. The case $C=\infty$ follows by comparison with arbitrary finite $C$.

\sub{O.2\quad An exactly solvable pulse detector.}
Let $\rho>1$, $R=\rho^2$. Under 1 the up and down probabilities are $R/(1+R),1/(1+R)$, swapped under 0. Thus $\ln Z$ moves by $\pm\ln\rho$. Charge each pulse $(R-1)\ln\rho/(R+1)$, so the mean cost is exactly the mean signed half log likelihood under each pointer by bounded increments and integrable stopping. In particular this calibration agrees with the drift convention of M.1. The model uses a single pulse type. Write
\[
 x_-=\rho^{-2},\quad y_-=\rho,\qquad x_+=\rho^{-1},\quad y_+=\rho^2,
 \qquad s=\rho/(\rho^2-\rho+1).
\]
Both pairs have this overlap since $s=(1+xy)/(x+y)$. Put $m=f(x_-)=g(x_+)$, $j=m-g(x_-)>0$, $d_-=d(x_-)$. These are the actual endpoints in M.3. The rules are first exits on the lattice, with no overshoot. Their equal mixture has both means strictly below $m$. Also $d(x_+)=R d_-$. The following result optimizes over \emph{all} randomized stopping rules at these matched parameters.

Let $p=q/(q-1)$, $k=(j^q/C)^{1/(q-1)}/2$ for $0<C<\infty$. The exact coefficient is
\begin{equation}\label{eq:pulseO}
 \frac{2K_*}{d_-}\max_{0\le u\le1}
 \frac{[1-ku^p]_+^2}{R-(R-1)u}.
\end{equation}
Here $u$ is the fraction of the limiting mean deficit $j$ on the excitation side. To prove this, interpolate
\[
 F(z)=z^4-A-Bz-Dz^2-\lambda z^2\ln z
\]
at the four nodes $x_-,x_+,y_-,y_+$ with value zero. Invertibility follows from the third derivative test in M.2. Since $F'''=24z-2\lambda/z$ has a zero, $\lambda>0$ and there is just one such zero. The four roots are simple and exhaustive by Rolle's theorem. Hence $F$ is negative only in the two open intervals between adjacent lower and adjacent upper nodes. Neither interval contains an allowed lattice point $\rho^n$. Integration bounds $D_1$ below by an affine function of $m_1$, passing through both attainable pairs. By M.2 the feasible range is $m-j\le m_1\le m$. Thus $D_1\ge d_-[R-(R-1)u]$ for $u=(m-m_1)/j$. Mixing the two exact exits in proportions $u,1-u$ attains the bound and keeps $m_0\le m$. Symmetry gives the other direction. This proves (\ref{eq:pulseO}) via (\ref{eq:menuO}). The Brownian and pulse curves have the same two endpoint values as $C$ tends to zero and infinity. Wherever the pulse maximizer is interior, the Brownian optimum is strictly larger. Indeed at that same $m_1$ the mixture has four nodes, giving strict inequality in the second comparison of M.2.

\sub{O.3\quad Order of the transition.}
Let $b=R-1$. Where positive, the derivative of the score in (\ref{eq:pulseO}) has sign
\[
 b-kP(u),\qquad P(u)=u^{p-1}[2pR-(2p-1)bu].
\]
The maximum of $P$ on the positive half-line occurs at $u_0=2(p-1)R/[(2p-1)b]$. Put $k_e=b/P(1)=b/(R+2p-1)<1$.

If $R<2p-1$, the maximizer increases continuously to 1 as $k$ decreases to $k_e$ and remains there. The interior stationary point is nondegenerate at contact. Consequently the first derivative of the optimized score is continuous and its second derivative jumps. Indeed the extra second derivative from optimizing $u$ is $-S_{ku}^2/S_{uu}>0$ for positive score $S$ at contact. For $R=2p-1$, $P'(1)=0$ and $P''(1)<0$. The displacement $1-u$ on the interior side scales as $(k-k_e)^{1/2}$. The optimized score has continuous first derivative and an unbounded one-sided second derivative since $S_{ku}\ne0$ there.

For $R>2p-1$, $u_0<1$. Between $k_0=b/P(u_0)$ and $k_e$, the only possible maxima are the smaller stationary root $u_a<u_0$ and the endpoint 1. At $k_0$ the score increases strictly apart from the isolated stationary point. At $k_e$ the interior maximum wins since the score decreases from it to 1. The ratio of interior to endpoint scores increases strictly with $k$ because its log derivative is
\[
 2/(1-k)-2u_a^p/(1-ku_a^p)>0 .
\]
Thus there is exactly one crossing, transversal. Outside this interval the derivative sign gives the same respective winners, including when the endpoint score is zero. No stationary root on the increasing branch of $P$ has a vanishing bracket since $bu<2pR-(2p-1)bu$ for $u\le1$. As $C$ increases, the optimizing deficit jumps to 1 and the optimized coefficient has a first-derivative discontinuity. The coefficient itself is continuous. The dividing line is $R=(q+1)/(q-1)$.

For $\rho=2$ and $q=2$ one has $s=2/3$, $m=9\ln2/7$, $j=3\ln2/7$, $d_-=45/16$. Equating the two scores at $k=3/(16u-9u^2)$ reduces to
$(1-u)^2(-81u^2+78u-9)=0$.
The solution in the competing interval is
\[
 u_{\rm jump}=(13+2\sqrt{22})/27,\qquad
 C_{\rm jump}=j^2(16u_{\rm jump}-9u_{\rm jump}^2)/6 .
\]
Only this root lies on the increasing branch of $P$ with $k_0<k<k_e$. This discontinuity concerns optimization over limiting instruments. It does not imply a singularity of the capacity of a single fixed channel.

\sub{O.4\quad Recovery under weak pulses.}
For any fixed $s,m$ of N.1, release the matching condition of O.2 and take the symmetric detector with step $\ln\rho\downarrow0$ and the same cost calibration. In the iterated limit, first taking the noise limit for each detector, (\ref{eq:menuO}) tends to (\ref{eq:curveN}). Indeed M.2 and the signed mean identities always give the Brownian upper bound. For the reverse direction choose any strict interior pair from N.3. Round its lower and upper log boundaries to the lattice. To enforce exact overlap, take one pair rounding both boundaries outward and another rounding both inward. The two overlaps bracket $s$ because $(1+xy)/(x+y)$ increases in $x<1$ and decreases in $y>1$. Mixing them preserves convergence of both means and the directional second moment. Thus slack and the score persist in the limit for $C>0$. At $C=0$ use two nearby ideal pairs on either side of $x_+$ with $f<m$, approximate both at exact overlap, interpolate to $m_1=m$, and let the two pairs approach $x_+$. This statement does not exchange the pulse and noise limits.

\newpage
\head{Appendix P\quad A finite criterion for a kink at arbitrary overlap and mean}
Use the single symmetric detector of O.2, but now allow $0<s<1$ and $m$ to vary independently. Write $a_0=\ln\rho>0$, so that $Z$ lies on the grid $\rho^{\mathbb Z}$. All times below are conditional on survival. For each law under pointer 0 write
\[
 \E Z=s,\quad \E Z^2=1,\qquad
 f=-\E\ln Z,\quad g=\E Z^2\ln Z,\quad D=\E Z^4-1 .
\]
The first two conditions and finite logarithmic costs characterize realizable terminal distributions. Indeed the pair mixture in M.1 works on the grid since a nearest-neighbour walk cannot overshoot grid boundaries. Each finite interval has geometric exit tails. The signed mean identities hold for any integrable rule by summing the bounded log increments up to stopping. Thus the mixture also has the stated costs.

\sub{P.1\quad Feasibility.}
Linearly interpolate the points
$(\operatorname{sech}(n a_0),n a_0\tanh(n a_0))$, $n=0,1,\ldots$,
and denote the resulting function at $s$ by $m_{\min}(s)$. Exact equal means are possible precisely for $m\ge m_{\min}(s)$. Under the midpoint law the mean of $\operatorname{sech}(\ln Z)$ is $s$ and the expectation of $(\ln Z)\tanh(\ln Z)$ is $(f+g)/2$. The graph before interpolation is strictly convex in its first coordinate $r$, since for $b=\sqrt{1-r^2}$ its second derivative is $(b/r^2-\operatorname{artanh} b)/b^3>0$. Hence the polygon is a lower bound. Mixing the two bracketing reciprocal experiments attains it with equal means. Arbitrarily high equal means at the same $s$ follow by mixing stopping at zero with reciprocal experiments of increasing radius. Interpolate to obtain every intermediate mean. At minimum cost, Jensen equality restricts the radii to the two bracketing ones. Their midpoint masses are fixed. The sign imbalances satisfy both $\E_{\rm mid}\tanh(\ln Z)=0$ and $\E_{\rm mid}\ln Z=0$, forcing balance at each positive radius since $u/\tanh u$ strictly increases. Thus the terminal experiment is unique and the optimized coefficient is constant in $C$ by L.1 and statistical equivalence. Below we take $m>m_{\min}(s)$.

\sub{P.2\quad Simultaneous minimization.}
For every feasible $g$ at $s$ there is one distribution minimizing both $D$ and $f$ among distributions with those same $s,g$. It uses at most two disjoint pairs of consecutive grid nodes, with zero weights allowed. To see existence, first represent $(s,1,g)$ by a finite convex combination of the vectors $(z,z^2,z^2\ln z)$ on the grid. An integrable vector's mean is in the closed convex hull. If it lies on a relative supporting plane the law is concentrated there, so reduce the affine dimension. In the relative interior a simplex around the mean can be approximated by points in the convex hull while still containing the mean. This proves the finite representation even for an unbounded grid.

Take a finite consecutive grid containing that representation with at least five nodes. Lift the vectors by the fourth coordinate $z^4$ and take a lower facet over the prescribed point. Such facets cover the projection, including its boundary by continuity from the interior. Any four projected nodes are affinely independent by the third derivative test. A supporting difference
\[
 F(z)=z^4-A-Bz-Ez^2-\lambda z^2\ln z
\]
has at most four positive zeros counting multiplicities since $F'''=24z-2\lambda/z$ has at most one zero. In particular the lifted hull is four-dimensional. A lower facet has exactly four nodes and $\lambda>0$. With four simple zeros $F$ is negative precisely between the first two and between the last two. Hence each pair is consecutive. This also proves support on the entire infinite grid. Now interpolate at exactly those nodes with
$-\ln z-A'-B'z-E'z^2+\mu z^2\ln z$.
Its third derivative $2(\mu z^2-1)/z^3$ forces $\mu>0$ and the same sign pattern. It too is nonnegative on the entire grid. Integrating both functions proves simultaneous optimality. Equality in either bound requires support on these nodes and the weights are unique. The argument includes distributions with infinite fourth moment.

Write $D_s(g),f_s(g)$ for the resulting costs. For each pair of pairs solve the four linear equations for the masses at fixed $(1,s,1,g)$ in the basis $(1,z,z^2,z^2\ln z)$. Keep nonnegative masses with $f\le m$ and $g\le m$. Each retained interval gives affine functions, of slopes $\lambda>0$ for $D$ and $-\mu<0$ for $f$. Both functions are convex as suprema of the supporting lines just proved. Their feasible domain is a closed interval ending at $m$ by P.1, convexity and the following finite bound.

Indeed, put $B_0=(m+1/(2e))/(1-s)$. The lower pair must contain a node below one and the upper pair a node above one. They cannot straddle one strictly since one is a grid node. Under 0 the lower pair has mass at least $1-s$ by $\E_0(1-Z)=1-s$. Under 1 the upper pair has mass at least $1-s$ by the reciprocal identity. The negative contributions to each signed cost are bounded in magnitude by $1/(2e)$ since $\sup_{z\ge1}z^{-2}\ln z=1/(2e)$. Thus the larger lower node is at least $e^{-B_0}$ and the smaller upper node is at most $e^{B_0}$. It suffices to enumerate nodes with $|n|\le1+\lceil B_0/a_0\rceil$. In particular the finite reduction does not truncate a physical stopping time.

\sub{P.3\quad Necessary and sufficient condition.}
Write $h=m-g$, $p=q/(q-1)$ and let $D(h)=D_s(m-h)$ on the interval above. Symmetry and O.1 give the coefficient
\[
 2K_*\max_h \frac{[1-kh^p]_+^2}{D(h)},\qquad k=1/(2C^{1/(q-1)}).
\]
On each nondegenerate affine piece write $D(h)=A-Lh$ and let $H$ be its right endpoint. There exists a first-derivative discontinuity at some finite positive $C$ if and only if at least one piece satisfies
\[
 \boxed{LH>2(p-1)D(H).}
\]
In particular, at fixed pulse strength and costs the criterion can be expressed as $q>1+2/\max(LH/D(H))$. Equality alone does not cause a kink.

For proof use $v=\sqrt{D(h)}$ as coordinate and let $W(v)=h(v)^p$. The maximum of $(1-kW(v))/v$ is positive since $h=0$ is available. For $k>0$ its maximizers are the contact points of a lower supporting line of $W$ with vertical intercept $1/k$ and strictly negative slope. Conversely every such support gives the maximizers for the corresponding $k$. Two distinct contacts give different $k$ derivatives of the maximum, since $W(v)/v$ is strictly decreasing. One contact gives differentiability by compactness and the difference quotient bounds obtained by testing the old and new maximizers against one another. Squaring and changing to $C$ preserve this distinction.

At a junction the slope of $W$ can only jump upwards, since $D$ is convex decreasing and $W'=-2pv h^{p-1}/L$ on each piece. In a piece with $h>0$, $W''$ has the sign of $2(p-1)v^2-Lh$. Thus if every test fails, $W$ is strictly convex (an isolated zero of the second derivative does not affect strictness). If one test succeeds, $W$ is nonconvex on an open interval. Its lower convex envelope has a straight segment joining two distinct contacts across a gap: equivalently minimize the average of $W$ at fixed average $v$ on the compact graph, taking the two endpoints of the supporting face. Since $W$ is strictly decreasing, this chord has negative slope and positive intercept. It therefore produces a kink. This proof does not require a unique transition or exclude corners of higher order.

\sub{P.4\quad Robustness and limits of the matched formula.}
In O.2 there is a single piece with $LH/D(H)=R-1$, recovering the boundary there. For any strict $R>2p-1$, choose an interior mixture sufficiently near the right endpoint that the strict test holds at that interior point. All four masses are then positive and both mean ceilings have slack. Invertibility and continuity preserve these facts and the strict test under independent small changes of $s,m,\rho,q$. The kink therefore persists on an open set, without tuning the overlap to the pulse or either mean to an exit boundary.

Conversely at any fixed $s,\rho,q$ sufficiently small positive slack above $m_{\min}(s)$ excludes a kink. Indeed $h\le2(m-m_{\min})$ by P.1. The finite grid bound is uniform in a bounded interval of means, so the slopes are bounded and $D\ge s^{-2}-1>0$ by L.1. This proves that the matched strength threshold alone cannot classify arbitrary mean budgets.

\sub{P.5\quad A critical mean for every finite pulse strength.}
There is a sharper interpretation. For every fixed $\rho>1$, $0<s<1$ and $q>1$ there exists a finite $m_c>m_{\min}(s)$ such that a kink occurs exactly when $m>m_c$. In particular even arbitrarily weak but fixed pulses can exhibit a kink at sufficiently high mean cost.

Indeed the frontier as a function of $g$ does not depend on $m$. Increasing $m$ expands the feasible interval and increases $h=m-g$ at every old $g$. On an affine piece of slope $L$ in $g$, the strict test is equivalent to existence of an interior $g$ with
\[
 m>\max\{f_s(g),\ g+2D_s(g)/[(q-1)L]\}.
\]
Strict inequalities allow moving slightly into the piece even if the original test was at its endpoint. Conversely this display implies both feasibility and the test. Thus $m_c$ is the infimum of the right hand side over the interiors of all pieces. P.4 separates it from $m_{\min}$. It is finite since any strictly feasible mean gives a positive length interval (mix the minimum rule with a higher symmetric rule), hence a piece with positive finite slope. For an exact finite calculation, pick one interior point to obtain a finite upper bound on $m_c$, enumerate P.2 up to a mean strictly above that bound, and minimize the displayed maximum of two affine functions on each closed piece, retaining the slope of that piece at its endpoints. The infimum convention accounts for the strict test.

For example take $\rho=2$, $s=67/100$ and $q=2$. In units of $\ln2$ for times, at mean $32/25$ the five pieces in order of increasing $h$ have endpoint ratios
\[
 5/99,\quad 4/147,\quad 601/199,\quad 302/297,\quad 1213/1579 .
\]
At $11/10$ there is one piece and the ratio is $113/435$. Only the former experiment has a kink. The numbers can be obtained by rational arithmetic since the log grid is integral in these units.

To check the threshold directly, only the middle piece can pass the strict test below $32/25$. Its nodes have exponents $-2,-1,1,2$. Write $\bar g=g/\ln2$. On this piece $D_s= (315/16)\bar g-279/20$ and $f_s/\ln2=2967/1400-\bar g$ (with the constants obtained from the mass equations). The minimum of the two-line maximum occurs at their intersection $\bar g=4951/5600$, giving $m_c=(6917/5600)\ln2$.

\newpage
\head{Appendix Q\quad A deadline on every run}
\sub{Theorem Q.1.}
Keep all assumptions of O.1. Require in addition $\tau\le T_\delta$ almost surely, where $T_\delta\to\infty$ and $\delta T_\delta\to\Lambda\in[0,\infty]$. In (\ref{eq:menuO}) replace the penalty parameter $((m-m_i)^q/C)^{1/(q-1)}$ by
\[
 b(h)=\max\{(h^q/C)^{1/(q-1)},\, h/\Lambda\},\qquad h=m-m_i .
\]
Use zero for zero numerator and infinity for a positive numerator over zero. The supremum still runs over limiting rules with both means at most $m$.

\sub{Converse.}
On the sequence selected in N.1 and O.1 the high likelihood event $A_\delta$ carries mean cost tending to $h$. For clarity, write $r<1$ for the largest overlap of the two pointer laws of any available pulse and $S_n$ for the cumulative log likelihood. After continuing the policy arbitrarily past stopping, iterated conditioning gives $\E_1 e^{-S_n/2}\le r^n$. Thus $\Pr_1(S_n<\alpha n)\le r^{n/2}$ for $\alpha=-\ln r$. The mean cost on such paths stopping after depth $M$ is at most $(\max c_j)\sum_{n>M}nr^{n/2}$. On the other paths stopping after $M$ the cost is at most $(\max c_j)\ln L/\alpha$, with $L\ge e^{\alpha M}$. Outside $A_\delta$ the intermediate likelihood estimate in N.1 makes this contribution vanish as first $\delta\downarrow0$ and then $M\to\infty$. At bounded depths the costs converge and $A_\delta$ is eventually absent. This proves the claimed missing mean for adaptive choices. Now
\[
 \E_1[\tau{\bf1}_{A_\delta}]
 \le\min\{V_\delta^{1/q}P_1(A_\delta)^{1-1/q},\, T_\delta P_1(A_\delta)\}.
\]
Consequently $\liminf P_1(A_\delta)/\delta\ge b(h)$, and the chord argument of N.2 applies.

\sub{Finite auxiliary rules.}
Choose one pulse, with cost $c$ and overlap $r_0<1$. Stop at the first $S_k\le-A$ or at step $n$, whichever occurs first. Let $B_n$ mean that the lower boundary was never hit through step $n$. Then $P_1(B_n)\ge1-e^{-A}$ by the likelihood on the lower exit, and $P_0(B_n)\le e^{A/2}r_0^n$. The probability under 1 of a first lower exit at $k$ is at most $e^{-A/2}r_0^k$. The overlap is at most $e^{-A/2}+r_0^n$ by splitting paths at the lower exit and bounding the remaining overlap by that of the full product. Choose $A$ large and then $n$ large. Mix with immediate stopping to obtain overlap $s$. The selection probability of the long rule is at least $1-s$. Including selection, denote the probability of $B_n$ under 1 by $p_n$, bounded away from zero. For $l=1,q$,
\[
 \E_1\tau^l=p_n(cn)^l+O(1),\qquad \E_0\tau^l=O(1).
\]
For the latter bound use $P_0(B_k)\le e^{A/2}r_0^k$ at every earlier step. Interchanging the roles gives a second rule for which the original likelihood is uniformly bounded by $e^{A+B}$, where $B$ bounds the absolute one-step log likelihood.

\sub{Exact budgets.}
First let $C,\Lambda>0$, allowing infinity. Take a finite strictly slack baseline as justified in O.1, with positive score, deficits $j=m-m_0$, $h=m-m_1$, and direction 1. Fix $b(h)<\beta<2$. Use the two rules with
$n=\lfloor h/(\beta c\delta)\rfloor$ and $n'=\lfloor\delta^{-1/2}/c\rfloor$ respectively. Both fit the deadline since $h/\beta<\Lambda$. Subtract the baseline mean vector from each auxiliary mean vector. As in N.3 the exact weights solving for the deficits $(j,h)$ are asymptotic to $h/(p_n cn)$ for the first and $j/(p'_{n'}cn')$ for the second, by the bounded cross means. The scaled moments tend to $h^q/\beta^{q-1}<C$ and zero under 1 and 0 respectively.

On every selected $B_n$ of the first rule project the received qubit in the pointer basis. This local degradation produces an exclusive mass $\beta\delta(1+o(1))$ under 1 even if the exit log likelihood was moderate. All other likelihoods on the background support are uniformly bounded. In particular the first rule hits the lower boundary on its remaining positive-duration paths. The second moment therefore converges to that of the baseline. N.4 supplies the rate, counting every physical site. Send $\beta$ down to $b(h)$, then approximate the supremum.

If either scaled ceiling vanishes, only $m_1=m$ can contribute in direction 1. Approximate such a baseline by finite strictly slack rules. To restore $m_1$ exactly use a fixed finite rule $U$ with $m_1(U)>m$, $m_0(U)<m$, obtained by mixing a small amount of the first auxiliary with a slack rule and taking its depth sufficiently large. The correction weight tends to zero. The result $F$ has $m_1(F)=m$ and $m_0(F)<m$. Mix the reversed auxiliary with enough of a fixed slack rule to ensure $m_1(R)<m$ uniformly while $m_0(R)\to\infty$. The likelihood of $R$ is uniformly bounded. With $t=(m-m_1(R))/(m_1(U)-m)$, the mixture $(R+tU)/(1+t)$ has second mean $m$, first mean diverging, and bounded directional second moment. Adding a vanishing fraction to $F$ enforces both means exactly. Each final tree is finite and fixed before taking the noise limit, so eventually both diverging ceilings allow it. Apply L.1, then take successive approximations. This proves the two zero endpoints without asserting the result for a fixed finite deadline.

\newpage
\head{Appendix R\quad When does the pulse kink disappear?}
\sub{R.1\quad Joint limit with adaptive choice of strength.}
The finite-menu proof in O.1 uses positive lower bounds on cost and distinguishability that need not survive a weak-pulse limit. Here the menu may change with $\delta$. Each menu is finite, with the positive laws and independent reset of O.1. For each action put $Y=\tfrac12\ln(P_1/P_0)$ for its individual outcome. Assume
\[
 |Y|\le B,\qquad \E_1Y=-\E_0Y=c>0
\]
with a common finite $B$ and the actual cost $c$ of that action. Each menu contains at least one repeatable action with $\|Y\|_\infty\le e_\delta\to0$. Other actions can remain strong. In particular a symmetric pulse with $Y=\pm e_\delta$ and cost $e_\delta\tanh e_\delta$ suffices as the weak action. There is no constraint on pulse count beyond the time constraints. Keep $s,m,q,V_\delta,C$ of N.1, including strict $m>m_*$, and optionally the diverging deadline of Q.1 with scaled limit $\Lambda$ (use infinity if absent).

\sub{Theorem R.1.}
Along every such sequence, with no restriction on the relative speeds of the limits, the optimized coefficient is the same for these menus and for Brownian monitoring:
\[
 \lim_{\delta\downarrow0}\frac{\sup\Q_\delta}{\delta^2}
 =\max_{x_-\le x\le x_+}\frac{2K_*}{d(x)}
 \left[1-\frac{b(m-g(x))}{2}\right]_+^2,\qquad
 b(h)=\max\{(h^q/C)^{1/(q-1)},h/\Lambda\}.
\]
Use the conventions of Q.1. In particular without a deadline, a single available vanishing step eliminates the first-derivative kink of the limiting coefficient in $C$, even if the detector retains the original strong pulse. The result concerns limiting values. It gives no convergence of derivatives of finite-step optima.

\sub{R.2\quad An upper bound independent of the smallest step.}
The conditional likelihood identities give $\E_1 e^{-2Y}=\E_0 e^{2Y}=1$. Taylor's lower bound $e^{-2y}\ge1-2y+2e^{-2B}y^2$ implies
$\E_iY^2\le e^{2B}c$ for both inputs. For an adaptive rule with total cost $\tau$, terminal half log likelihood $X$ and expected costs $m$, summing the centered increments up to stopping thus yields
\[
 \E_i[X-(2i-1)\tau]=0,\qquad
 \E_i[(X-(2i-1)\tau)^2]\le e^{2B}m.
\]
Indeed the increments are orthogonal after multiplying by the predictable indicators that the next action is taken. Truncate first at a finite step, then pass in mean square by summability of the expected costs. The likelihood is a product on each finite stopped history, and each fixed menu has positive minimum cost, so infinite histories are null. The same bounds hold for the Brownian model by M.1.

Consequently the posterior limit used in N.1 has both logarithmic means at most $m$ by lower semicontinuity. In the bounded-curvature case of N.1 the event $A_\delta$ has probability $O(\delta)$ under the selected input 1. On it the difference between the integrals of $X$ and $\tau$ is $O(\sqrt\delta)$ uniformly in the entire menu. Thus the missing logarithmic mean $h$ is exactly the missing cost. Both penalties in Q.1 follow. N.2 and the two moment comparisons of M.2 give the displayed upper bound, which includes switching between weak and strong actions. This argument requires no compactness of a varying action tree.

\sub{R.3\quad Approximating ordinary records under a deadline.}
For the lower bound repeat only the weak action. For a prescribed pair $x,y$ of M.2 stop when the accumulated half log likelihood first leaves $(\ln x,\ln y)$, with a cutoff at the last step before a fixed time $D$. Use the analogous continuous rule for Brownian motion. For clarity, first choose $D$ large and fixed, and only then take $\delta$ small. The resulting experiment approximates the pair in overlap, both mean costs and the directional second moment, with errors that can be made arbitrarily small. All likelihoods are uniformly bounded for each fixed pair.

Here are details ensuring that the approximation does not require an error of order $\delta$. The single-step overlap $r=\E_1 e^{-Y}$ satisfies
\[
 1-r=\tfrac12\E_1(1-e^{-Y})^2\ge \gamma c
\]
for a fixed $\gamma>0$: the mean value theorem gives a lower bound $e^{-2B}\E_1Y^2/2$, and the Taylor upper bound for $e^{-2Y}$ gives $c\le e^{2B}\E_1Y^2$. One may take $\gamma=e^{-4B}/2$. At time $t=nc$ the product overlap is at most $e^{-\gamma t}$, and in the continuous model it is $e^{-t/2}$. Hence the probability of no exit by the cutoff is exponentially small in $D$ under either pointer, uniformly in the step, by bounding $e^{\mp X}$ below inside the interval. At exit each overshoot is at most $e_\delta$. Normalization $\E_0 e^{2X}=1$ determines the two exit probabilities up to $O(e_\delta+e^{-\gamma D})$ with constants depending on the fixed boundaries. The signed mean identities then give the asserted costs.

To keep overlap exactly $s$, prepare two auxiliary bounded-time pairs with overlaps strictly bracketing $s$, for example reciprocal pairs of different radii. For sufficiently large fixed cutoff and small steps their overlaps still bracket $s$ with a fixed margin. Mix with the appropriate one using a weight of order the overlap error. Public mixing averages the costs, overlap and directional second moment. Thus any strictly slack pair can be approximated with exact overlap and both costs strictly below $m$. The same construction works for a pair slightly beyond $x_+$ with first cost below $m$ and second cost above $m$.

\sub{R.4\quad Uniformly controlled rare records.}
To fill a positive deficit under 1, stop on reaching $X\le-A$ or at time $T$, rounded down to the pulse grid. Let $B_T$ denote no hit through the cutoff. Before public mixing,
\[
 P_1(B_T)\ge1-e^{-2A},\quad P_0(B_T)\le e^A e^{-\gamma\lfloor T/c\rfloor c},
 \quad s_{\rm rule}\le e^{-A}+e^{-\gamma\lfloor T/c\rfloor c}.
\]
These follow by changing measure on the hit and using the full-record overlap on the complement. For continuous time replace the rounded time by $T$. Choose $A$ large and mix with immediate stopping to get exact $s$ as in Q.1. A bound uniform in the pulse count is essential here. Under 0 the untruncated hitting time has an exponential tail in physical time by the same no-hit estimate at each earlier time. Under 1 the law restricted to hits is dominated by $e^{-2A}$ times the corresponding law under 0, by the likelihood at the hit. Hence the hit contribution to every fixed positive moment is uniformly bounded. With $p_T$ the probability under 1 of selecting the rule and not hitting, bounded away from zero, the moments of orders $l=1,q$ are $p_T(\lfloor T/c\rfloor c)^l+O(1)$ under 1 and $O(1)$ under 0. The reflected construction uses the upper boundary under 0 and needs no physical interchange of the two input states.

Take a strict interior $x$ with positive score when $C,\Lambda>0$. Choose $\beta$ strictly between $b(m-g(x))$ and 2. With sufficiently accurate bounded-time baselines from R.3 the actual deficits $j_\delta,h_\delta$ are positive and bounded away from zero, and the strict inequalities still hold with uniform margins. Use $T=h_\delta/(\beta\delta)$ and the reflected duration $\delta^{-1/2}$. The exact two-weight solve of Q.1 then fits both ceilings. Its exclusive mass after receiver projection on the selected no-hit paths is $\beta\delta(1+o(1))$. All remaining background likelihoods are uniformly bounded, including the reflected overshoot. Along any subsequence extract a further subsequence where the baseline directional divergence converges. Its limit is arbitrarily close to $d(x)$ and the auxiliaries do not change it in the limit.

For continuous records the bounded likelihood after projection can also be rounded to a fixed additive grid as in L.1, keeping the exclusive symbol separate. The chosen exclusive mass is unchanged, the background second moment changes by at most the squared mesh divided by four, and the resulting grid channel is simulable from the actual projected output by diagonal refinement. Thus N.4 applies using the limiting second moment on a further subsequence. For a fixed finite input prescription the error estimates in N.4 depend only on the uniform bound and the fixed prescription. One may choose that prescription after taking the subsequential limit because the rate is optimized separately at each noise strength. This bounds the liminf by taking an initial subsequence realizing it. Remove the grid error and the baseline approximation error, then decrease $\beta$ and approximate endpoints. No comparison of capacities at a fixed trace-distance error is used.

\sub{R.5\quad A vanishing scaled ceiling.}
If $C=0$ or $\Lambda=0$, approximate $x_+$ by two bounded-time baselines straddling $g=m$, both strictly below $m$ in first cost, using R.3. Keep the pair choices fixed during each noise limit. Write their cost pairs as $(u_-,v_-),(u_+,v_+)$, where $v_-<m<v_+$ and $u_\pm<m$. First mix them to obtain a baseline $(u,m)$ with $u<m$. All component rules below have overlap $s$, and the public choice is included in the record. Take the reflected rule of R.4 at large fixed duration $T$. Its first mean grows linearly in $T$ and its second is bounded by a constant $K$ independent of $T$ and sufficiently small steps, by the reflected hitting-time bound. Mix a fixed positive fraction $\theta$ of it with the minus baseline, small enough that $(1-\theta)v_-+\theta K<m$ with uniform slack. Denote the resulting costs by $(U,V)$. Mix this rule with the plus baseline using weight $(v_+-m)/(v_+-V)$ on the rule. This weight stays bounded below for the fixed bracketing pair, so the resulting pair $(U',m)$ has $U'$ growing linearly in $T$. Finally put weight $(m-u)/(U'-u)$ on this last mixture and the rest on $(u,m)$. Both means are now exact. The total weight of the correction is $O(1/T)$, and its likelihood ratio in the required direction stays bounded uniformly in $T$ by the reflected upper boundary including overshoot. Thus the change in second likelihood moment tends to zero. All weights use the actual costs at each step size. At each fixed duration the actual costs are bounded, so both diverging ceilings eventually allow the rule. Apply the bounded-likelihood argument of R.4 with zero exclusive mass, then increase the duration and shrink the bracketing interval. This attains $2K_*/d(x_+)$.

\newpage
\head{Appendix S\quad Using one input at two loss rates}
How well does a state optimized at one loss rate perform when fewer qubits are lost? We return to Fig.~1. In this appendix $Q$ and the block coherent information $J$ are in nats, so $Q(s)=(\ln 2)\Q(s)\sim Ks^2$ by Appendix J, where
\[
 K=2p(1-p),\qquad p=y_*,\qquad c=p(1-p).
\]
The subscript on $J$ denotes bias, not block length. Let $\Delta\downarrow0$, fix $0<\lambda<1$, and set the design bias to $\delta=\lambda\Delta$, $t=1/\lambda$, $r=(1+t)/2$. Write $B_s,E_s$ for the receiver and complementary channels at survival probability $(1+s)/2$.

\sub{Theorem S.1.} Consider any sequence of inputs with arbitrary lengths $n$ such that $J_\delta/(nQ(\delta))\to1$. Use exactly the same input at actual bias $\Delta$. Put
\[
 L=2\lambda-\lambda^2+\frac{\lambda^2}{1-p}(r\ln r-r+1).
\]
Then
\[
 \limsup\frac{J_\Delta}{nQ(\Delta)}
 \le U=L+\frac{(1-\lambda)^2}{4}<1-\frac{(1-\lambda)^2}{2}.
\]
For every such $\lambda$ there are sequences with limiting fraction $2\lambda-\lambda^2$, and others with limiting fraction $L$. In particular there is a strictly positive gain from an additional phase average over a codebook. The largest attainable fraction remains open. These are statements about coherent information. They do not assert that a fixed decoder remains reliable at both biases.

\sub{S.1\quad Converse for arbitrary inputs.}
Purify the input by $R$. Use the telescope replacing $E_\delta$ by $B_\Delta$ from left
to right. The present arm $Y$ has earlier receivers at $\Delta$
and later environments at $\delta$. Its complement $Z$ has
earlier environments at $\Delta$ and later receivers at $\delta$.
All nonpivot flags are included as public records. For either arm
$W$ put $d_W=I(R:X|W)$ and $m_W=I(R:M|W)$ for pivot bit $X$
and native flag $M$. For each record the remaining state on
$RiYZ$ is pure. With $H_Y=H(R|Y)$ the two conditional entropies
before and after replacement are
\[
 a_\delta(H_Y-m_Y)+(1-a_\delta)H(R|Yi),\qquad
 (1-a_\Delta)H_Y+a_\Delta(H(R|Yi)+m_Z)
\]
where $a_u=(1+u)/2$. The second formula follows by complementing
the surviving filtered branch; measuring $X$ gives
$H_Y-H(R|Yi)=d_Y+d_Z$ by purity. Therefore, with averages over
pivots and other flags,
\[
 (J_\delta+J_\Delta)/n
 =\E\left[r\delta(d_Y+d_Z)-a_\delta m_Y-a_\Delta m_Z\right].
\]
This verifies the sign and both coefficients independently of
the inner coding scheme. Set $s=(\delta+\Delta)/(2+\delta-\Delta)$,
$w=(1+\delta)/(1+s)$. The right side is at most the average sum
of $wT_s(W)$ over the two arms, where
$T_s(W)=s d_W-a_s m_W$. Here $ws=r\delta$ and $wa_s=a_\delta$.

\sub{S.2\quad A constraint inherited from the design point.}
For each arm let $C_W$ be its state, $A_W$ the unnormalized
bit-one block. Define a scalar $V_W$ by
$\E[(z-V_W)_+]=\Tr(zC_W-A_W)_+$. The right side is convex
with limiting slopes zero and one. Pooling over flags and pivot
is just mixing these scalar laws. For clarity, set
$f_s(v)=s h(v)-a_s I_v(X:M)$ for a Bernoulli prior $v$ and let $\ell_s$ be its lower convex envelope. With $V_{RW}$ defined in the same way on the joint system, Sections 3 and 7 give
\[
 T_s(W)=\E f_s(V_W)-\E f_s(V_{RW})\le\E D_s(V_W),\qquad D_s=f_s-\ell_s .
\]
Indeed the joint law has the same mean and larger puts by test pullback, so the contribution of $\ell_s$ is nonpositive. Here
\[
 f_s''(v)=\frac{(1-s)v-s}{v(1-v)(1+2v)} .
\]
There is one change of sign. The envelope follows the chord from zero to the tangency $b_s$ and then follows $f_s$, since $v f_s'(v)-f_s(v)=\int_0^v z f_s''(z)\,dz$ crosses zero once in the interior. Thus $b_s=2s+O(s^2)$. On this chord $f_s''(v)=-s/v+1+O(s+v)$. Integrating twice and removing the chord gives
\[
 D_s(v)=2s^2 j(v/(2s))+o(s^2)
\]
uniformly on $[0,1]$, with $j(x)=x(-\ln x-1+x)$ on $(0,1)$ and zero elsewhere. Since $j$ has unique maximum
$c$ at $p$, the unrestricted bound on $Z$ is $2s^2 c+o(s^2)$.

Let $Y_0$ be $Y$ with all earlier receivers at design bias.
The design telescope in this same order gives $J_\delta/n$
as the average of the two design-arm terms with equal weights.
Both terms are bounded by $2\delta^2 c+o(\delta^2)$; hence each
saturates in the mean. Uniqueness of the maximum forces
$V_{Y_0}/(2\delta)\to p$ in probability. No assertion of
convergence of its mean is needed.

There is a channel $Y\to Y_0$: additionally erase each earlier
survival with probability $(\Delta-\delta)/(1+\Delta)$,
forgetting its filter record on that erasure. This simulates
the full output including public records, jointly with $X$.
Apply this comparison before conditioning on any particular
flag string. Test pullback implies
\[
 \E(z-V_Y)_+\ge\E(z-V_{Y_0})_+\quad(z\ge0).
\]
At $z=2sp$ it follows, by bounded convergence for truncated
variables and $s/\delta\to r$, that
\[
 \limsup\E\min(V_Y/(2s),p)\le p/r .
\]
In particular rare excitation tails cannot relax this bound.
On $[0,p]$, $j$ is increasing and concave, since
$j''(x)=2-1/x<0$. For all $x\ge0$, $j(x)\le j(\min(x,p))$.
Jensen therefore gives
\[
 \limsup\frac{\E T_s(Y)}{2s^2}\le j(p/r)<c .
\]
Combining arms, using $w\to1$, and subtracting design capacity,
we get
\[
 \limsup J_\Delta/(nQ(\Delta))
 \le\lambda^2\left[r^2\left(1+\frac{j(p/r)}c\right)-1\right].
\]
The right side equals $U$ by $\ln p=2p-2$.
The improvement over the separate arm bounds is
$\lambda^2r^2[1-j(p/r)/c]$. The opposite arm is a degradation
of its design counterpart: extra erasures at the environment
must instead be turned into native measurement records to
simulate $E_\Delta$ from $E_\delta$. Its put comparison goes
the other way, so repeating the same Jensen improvement on
both arms would be unjustified.

\newpage
\head{S.3\quad Coding lemma for a fixed inner block}
Suppose an ensemble of length $m$ inputs consists of a finite
uniform phase orbit of $\rho$, with mean $\tau$, and both
output ensembles are unitary orbits at either bias. Let $B_s,E_s$
be the receiver and complementary channels on this block, and put
\[
 b=S(B_\delta\tau)-S(B_\delta\rho),\qquad
 e=S(E_\Delta\tau)-S(E_\Delta\rho).
\]
When $b>e$, mixtures of products of orbit states on $N$ blocks
can achieve, up to arbitrarily small errors per inner block,
\[
 J_\delta(\omega)/N\ge J_\delta(\rho)-o(1),\qquad
 J_\Delta(\omega)/N=J_\Delta(\rho)+b-e+o(1).       \tag{S1}
\]
Here $N\to\infty$ at fixed inner parameters. Indeed take an iid
uniform phase codebook with total rate just below $b$ and partition
it into equal bins with within-bin rate just below $e$ (zero
if $e=0$). By the mixed-state random coding theorem \cite[Sec.~6]{hsworbit},
the full book has vanishing expected average decoding error at
$B_\delta$, and the mean over bins of the within-bin errors
at $E_\Delta$ also vanishes. Choose one deterministic book by
bounding the sum of the two errors. At $B_\Delta$ one can simulate
$B_\delta$ by further erasure. Fano's inequality therefore gives
receiver Holevo information per block approaching $b$ at both
biases as the rate margins go to zero. At $E_\Delta$ the within-bin
information is a lower bound on the full Holevo information by the
chain rule. The upper bound is $Ne$ by subadditivity and the
fact that uniform group twirling maximizes the mean output entropy
of orbit letters. The bin is only a conditioning variable in the
proof, never a physical side register. At $E_\delta$ use just the
log book size upper bound. Finally $J$ of a mixture is its mean
$J$ plus receiver Holevo information minus environment Holevo
information. This proves (S1) with no invocation of a secrecy theorem.

\head{S.4\quad Two phase averages on the same physical sites}
Write $v=p/r$, $\alpha=v/2$. We now use $d$ as a group count, unrelated to the curvature in Appendix J. Use $d$ target rows, harmonic cutoff
$H$, integer $k\ge2$, charge cutoff $T$, $q=\alpha/d$ and
$z=(k!q)^{1/k}$. Each target has allowed total occupation $k\ell$
and contributes charge $\ell$. Use two sets of auxiliary rows,
one row per harmonic $1\le h\le H$ in each set, with occupations
of charge $h$ per photon and half-split intensities
\[
 a_h=v^h/h-\alpha\,1_{h=1},\qquad
 b_h=(p^h-v^h)/h .
\]
These are positive. Set the physical row scales $x_i=kq/p$ for
targets, $1$ for auxiliaries, lengths $m_i=\lceil x_i/\delta\rceil$,
$X_0=\sum x_i=k\alpha/p+2H$, $m=\sum m_i$.
As in Appendix J.1, use the normalized superposition of
allowed computational strings of total charge $C\le T$ with
amplitude proportional to
\[
 e^{i\theta C+i\phi C_b}\prod_i(2z_i/m_i)^{N_i/2}.
\]
Here $N_i$ is row occupation, $z_i$ is $z,a_h,b_h$ respectively,
and $C_b$ is charge in the second auxiliary set. Average $\theta$
over $T+1$ roots of unity with $\phi=0$ to obtain $\rho$.
Further averaging $\phi$ independently over the same roots gives
$\tau$. The latter phase acts by physical site rotations and
commutes through either output up to the corresponding local
rotations on qubits received. Both output ensembles thus have
the covariance required in S.3.

\newpage
\head{S.5\quad A two-bias entropy expansion}
For clarity we derive the mixed-bias term; substituting the two
ordinary coherent informations would not suffice.
Use the reference count law on left and right counts $u_i,w_i$
with probabilities proportional to
$\prod_i z_i^{u_i+w_i}/(u_i!w_i!)$ on the allowed totals.
The left label $Y$ includes target residues $u_i\bmod k$
and the left charge (sum of target integer quotients and auxiliary
charges). For $\tau$ also record left second-set charge.
Use the analogous right labels. Total charge is the sum of left
and right charges plus the number of nonzero target residues.
Consequently conditioning on right counts and averaging the
phases gives a single rank-one vector per left label: allowed
left counts for that label have the same cutoff condition and
factorized amplitudes. The labels have disjoint supports. This
holds for either phase average, also after fixing physical flags.

For each label choice $j=\rho,\tau$ put $P(y)=\Pr(Y=y)$,
$M_i=\E[u_i|Y]$, $N_i'=\E[w_i|Y]$, and define
\[
 A_j=\sum_i\E[(N_i'-M_i)\ln P(Y)],\qquad
 V_j=\sum_i\E[M_i^2-(N_i')^2]/x_i.
\]
Use $\Delta A=A_\tau-A_\rho$, $\Delta V=V_\tau-V_\rho$
as differences of coefficients. For fixed finite parameters,
\[
 \begin{split}
 J_{s}(\rho)&=2s A_\rho-2\delta V_\rho+o(\delta),\\
 b-e&=(\delta+t\delta)\Delta A-2\delta\Delta V+o(\delta)
 \end{split}                                                    \tag{S2}
\]
for $s=\delta,t\delta$. To verify this use vacuum flag probabilities
$(1+s)/6,(1+s)/3,(1-s)/2$ for common survival, exclusive
survival and erasure. For common counts $l_i$ and erasures $j_i$
multiply the reference law by
\[
 \mathcal W=\prod_i6^{u_i}(l_i)_{u_i}2^{w_i}(j_i)_{w_i}/m_i^{u_i+w_i}
\]
with falling factorials. The total physical normalizer $Z_m$
is the expectation of the total mass and is $1+O(\delta)$
independent of label choice and bias. The unnormalized label
marginals $P_L,P_R$ have the same mass. In each entropy difference
between label choices at the same arm and bias, or arms at the
same bias, flag entropy and mass normalization terms cancel.
Thus use expected $-\sum P_L\ln P_L$ or its right analogue
divided by $Z_m$.

By factorial moments the mean weight at fixed counts is
$\prod_i (m_i)_{u_i+w_i}m_i^{-u_i-w_i}(1+s)^{u_i}(1-s)^{w_i}$.
The factorial correction to the first variation is symmetric
under left-right exchange and independent of $s$ to first order.
The bias term is $+s A_j$ on the left and $-s A_j$ on the right.
For the second variation the linear relative fluctuation on
the left is $\sum_i[M_i(6l_i/m_i-1)+N_i'(2j_i/m_i-1)]$,
up to $O_{L^2}(\delta)$ by finite polynomial expansion. On the
right interchange the conditional means. To first order the
two variances are $5/m_i,1/m_i$ and covariance $-1/m_i$
at either bias. The difference of the two quadratic entropy
terms is therefore $-2\delta V_j$. Third-order remainders are
$o(\delta)$ by the bounded finite support and fourth moments
$O(\delta^2)$, expanding only at positive reference masses.
The zeroth-order terms cancel between left and right even at
different biases for each label choice. This proves (S2).

\newpage
\head{S.6\quad Evaluation of the two label choices}
Take limits successively in the order $\delta\downarrow0$,
$T\to\infty$, $d\to\infty$, $k\to\infty$, $H\to\infty$.
We detail the application of Appendix J.4.
At fixed rows the cutoff removal follows by conditional Jensen
bounds on fourth moments and exponential label tails, also for
the refined label (at most polynomially many labels per charge).
Without cutoff, conditional on target residues the two arms have
independent quotients. For $\rho$ the two Poisson auxiliaries
at each harmonic add. For $\tau$ the second-set charge is
independent of the rest and contributes zero to every target
$A_i$ by zero mean of $N_i'-M_i$; it does not affect the
conditional target counts. Thus the relevant auxiliary intensities
are $w^h/h-\alpha 1_{h=1}$ with $w=p,v$ respectively.

In particular the dilution computation applies to both:
given residue $a$, a target quotient has weights proportional to
$(k!)^\ell a! q^\ell/(a+k\ell)!$. Its one-step probability is
$k!a!q/(a+k)!+O(q^2)$, and nonzero residue probability is $O_k(q)$.
The total quotient law conditional on residues therefore approaches
$\mathrm{Pois}(\alpha)$ in probability by summing $O(dq^2)$
errors and using a tight number of nonzero residues. The resulting
charge law $P_{w,H}$ is the sum of independent Poisson counts
of means $w^h/h$ weighted by $h$. For each target the limiting
$A_i/(kq)$ is $\E X\ln X$ and the unweighted variance difference
divided by $k^2q^2$ tends to $\E(X-1)^2$, with
$X(s)=P_{w,H}(s-1)/P_{w,H}(s)$. Indeed the conditional quotient
mean divided by $q$ tends to this ratio on residue zero.
The opposite residue baseline cancels from the squared moments
by residue symmetry, and its log term cancels to $o(q)$ by
pairing opposite residues as in Appendix J.4. The positive
independent first harmonic $w-\alpha$ gives the same factorial
ratio bound as Appendix J.4, justifying convergence of moments.
Auxiliary contributions are bounded at fixed $H$ independently
of $k,d$: their conditional variance is bounded by their Poisson
mean and their log term is bounded by the mean times the divergence
of the corresponding shifted charge law, bounded in turn by the
single Poisson shift divergence by data processing.

Finally $P_{w,H}$ tends to the geometric law $(1-w)w^s$;
$X(s)\le s/w$ and exponential tails justify both limits.
Dividing by $X_0$ gives
\[
 A_j/X_0\to p\ln(1/w),\qquad V_j/X_0\to p^2(1/w-1).
\]
Consequently $J_\delta(\rho)/(m\delta^2)\to K$,
$J_\Delta(\rho)/(m\delta^2)\to K(2t-1)$, and
\[
 \frac{b-e}{m\delta^2}\to
 p[(1+t)\ln r-2(r-1)]=2p(r\ln r-r+1)>0 .
\]
Choose successively accurate finite seeds, then sufficiently small
bias for each seed and finally sufficiently large outer books
with per-block error $o(m\delta^2)$ along the diagonal. The
strict sign makes (S1) applicable. The design upper bound follows
from capacity. The inner states alone give the first fraction after division by $Kt^2$. The phase codebook adds the positive term in $L$.

\newpage
\head{Appendix T\quad What finite calibration can miss}

\sub{T.1\quad A nonuniformity theorem for ordinary capacity.}
The fixed-law limit in Appendix J describes what happens as the loss varies with the detector held fixed. Consider instead the task of predicting capacity at one \emph{known} loss for a detector chosen from a known family. A calibration query returns an exact affine function of the mixing probabilities of the public tests. This includes any expectation of a specified function of the test index, observation and stopping time under either pointer. Each new function may depend arbitrarily on all previous answers. There is no noise or precision constraint. We consider deterministic queries and arbitrary final processing.

\textbf{Theorem T.1.} Fix an integer $k\ge0$ and $R>1$. Put $n=2^{k+3}$. For every sufficiently small $\Delta>0$ there is a known list of $n+2$ binary tests. Give the observer $a=(1+\Delta)/2$, the list, the dephasing multiplier, both mean Brownian stopping times and the exact fixed-detector coefficient $\lim_{h\downarrow0}\Q(h)/h^2$, where $h$ replaces $\Delta$. For every strategy using $k$ further calibration queries there are two strictly positive mixtures giving identical data throughout, yet
\[
             \Q_{\rm high}(\Delta)>R\,\Q_{\rm low}(\Delta)>0 .
\]
Here $\Q$ is the unassisted quantum capacity, with the test index and outcome public on survival. The two laws under each detector have common support. Their directional likelihood second moments are uniformly bounded as $\Delta\downarrow0$ for fixed $k,R$. The two channels can even be chosen at diamond distance $O(\Delta)$.

The list depends on $\Delta,k,R$ but precedes the strategy. The matched calibration values can depend on the strategy. For each resulting pair the ratio tends to one if both detectors are frozen and $h\downarrow0$. Thus the order of quantifiers matters. Taking $R$ larger than the square of any proposed estimation factor excludes that factor uniformly over the families. This result concerns exact affine summaries, not unrestricted nonlinear access to the unknown weights.

\sub{T.2\quad An ordered family.}
A test of strength $L>1$ has laws $(1,L)/(1+L)$ and $(L,1)/(1+L)$. It is the first exit of the process in Appendix M from $(-\tfrac12\ln L,\tfrac12\ln L)$, started at zero. The sign is the outcome. Its overlap, common mean time and common directional second moment are respectively
\[
 \frac{2\sqrt L}{1+L},\qquad
 \frac{L-1}{2(L+1)}\ln L,\qquad L-1+L^{-1}.
\]
All three average linearly under a public choice of test. Since $\eta=0$, Appendix J gives coefficient $2K_*/d$ with $d$ the averaged second moment minus one. Hence three preliminary affine answers suffice to supply all the free information in the theorem.

\newpage
Write $v=1-a$, $\theta=\Delta/a$, and take $\Delta<1/4$. Test 0 has $L_0=2$ and weight $1-2\theta$. The remaining tests have increasing strengths $L_i=A_i/\Delta$, $1\le i\le n+1$, and respective weights
\[
           2\theta(x_i-x_{i+1}),\qquad
        1=x_1>x_2>\cdots>x_{n+1}>x_{n+2}=0 .
\]
Thus all weights are positive. Constants $A_i$ will be fixed before the queries. Only the branch of total weight $2\theta$ changes, which bounds the diamond norm of the channel difference by $4a\theta=4\Delta$ by convexity. The averaged second moment is at most $2+4A_{n+1}$. The common mean time tends uniformly to that of test 0 because $\Delta\ln(1/\Delta)\to0$.

\sub{T.3\quad An exact common transcript.}
Let $r_0=1/4$, $r_{l+1}=r_l/(8n^2)$ and $\gamma=r_{k+3}/2$. After any $k+3$ affine queries there are two points in the ordered family with the same answers and some $2\le j\le n+1$ for which $x_j=1/2\pm\gamma$ respectively.

Initially the $n$ free coordinates range in strict decreasing order inside $(1/2-r_0,1/2+r_0)$. After $l$ answers retain a consecutive interval of $n/2^l$ free coordinates with the analogous range $r_l$. Other coordinates are affine in the free ones and preserve all inequalities and answers throughout this range. Split the free interval in half. Restrict the next query to the section, and choose a coefficient of largest absolute value as pivot. Keep the half not containing that pivot free, now at radius $r_{l+1}$. In the discarded half place strictly ordered constants at spacing $r_l/(2n)$ starting at distance $r_l/2$ from the centre, above it for the left half and below for the right, with the nearest point adjacent to the retained half. Call the pivot's provisional value $c_p$ and the query coefficients $b_i$. Replace the pivot by
\[
            c_p-\sum_{i\ {\rm retained}}(b_i/b_p)(x_i-1/2).
\]
If every coefficient is zero just use the constants. Otherwise the displacement is at most $nr_{l+1}=r_l/(8n)$, preserving order. The query is exactly constant on the new section. At the end one coordinate remains, giving the two asserted values. The first three answers may be the free summaries in T.2.

\newpage
\sub{T.4\quad Bounds on opposite sides of the same cut.}
Take $A_0=2$ and define, successively for $1\le i\le n+1$,
\[
 B_i=6+12A_{i-1},\qquad
 A_i=\frac{200R B_i}{\gamma^3(\ln2)^2}.
\]
For the $j$ found above the tests with $i\ge j$ have total mass $2\theta x_j$.

\textbf{Upper bound at the plus sign.}
The kernel in Section 4 for test $L$ equals
\[
 K_L(t)=\frac{t(1-t)(L-1)^2}{L+t(1-t)(L-1)^2}.
\]
The mixture kernel is the weighted sum. Put $t_0=8/(\gamma L_j)<1/2$. On $[t_0,1-t_0]$ and for $L\ge L_j$, the odds $K_L/(1-K_L)$ are at least $t_0 L_j/8=1/\gamma$. Thus the mixture kernel exceeds $\theta$ there, since the tail mass is $\theta(1+2\gamma)$. In (\ref{eq:main}) only two intervals of total length $2t_0$ can give positive contributions. Using $g(t)/[t(1-t)]\le2$ as in that converse yields, for arbitrary entangled inputs,
\[
          \Q_{\rm low}(\Delta)\le\frac{4\Delta t_0}{\ln2}
                    =\frac{32\Delta^2}{\gamma A_j\ln2}.
\]

\textbf{Lower bound at the minus sign.}
In (\ref{eq:mean}) set $Z$ to zero on tests $i\ge j$, obtaining $Z'$. Since $\phi^\prime(y)=\tfrac12\ln[y/(1+y)]<0$ for $y>0$, this can only lower the coherent-information expression. This truncation is an estimate on the original input, with no postselection. We have
\[
 f=\E Z'=a(1-2\theta x_j)=v+2\gamma\Delta,\qquad
 \frac{\E (Z')^2}{f}\le 3(2+2\theta L_{j-1})\le B_j ,
\]
using $v>1/3$. With $b=2\gamma\Delta$, Jensen's inequality and the remainder estimate following (\ref{eq:mean}) give $J_m\ge b\ln2/2-B_j/(2m)$. For $m=\lceil 2B_j/(b\ln2)\rceil\le3B_j/(b\ln2)$ this proves
\[
        \Q_{\rm high}(\Delta)\ge\frac{b^2\ln2}{12B_j}.
\]
The ratio of these bounds is $\gamma^3 A_j(\ln2)^2/(96B_j)>R$. Positivity follows from Theorem 1. The separated rate bounds use the actual loss, without invoking a uniform remainder in Appendix J.

\newpage
\sub{T.5\quad Five tests and a capacity ratio exceeding $10^{49}$.}
For an explicit example take $\Delta=10^{-5}$ and strengths $L=4^h$ for $h=1,2,3,100,200$ in that order. Thus each detector has only ten public outcomes. The largest likelihood ratio is extreme. This is an example about the resolution of calibration, not a proposed laboratory parameter range.

Let $M$ be the four-by-five matrix with columns
\[
 \left(1,\ \frac{2^{h+1}}{4^h+1},\
       h\frac{4^h-1}{4^h+1},\
       4^h-1+4^{-h}\right)^{\!T}.
\]
The third row gives the mean time in units of $\ln 2$. With $\theta=\Delta/a$ put
\[
 w_{\rm high}=\left(\frac{1-\theta/2}{3},\frac{1-\theta/2}{3},
             \frac{1-\theta/2}{3},\frac\theta4,\frac\theta4\right),
 \qquad w_{\rm low}=w_{\rm high}+u ,
\]
where $Mu=0$ and $u_4=2\theta$ (indices start at one). Rational elimination gives a unique solution with
\[
 \max_{i\le3}|u_i|<1/50,\qquad -\theta/4<u_5<0 .
\]
The ancillary script \texttt{calibration.py} certifies these inequalities, normalization and all matches by exact fractions. Both mixtures are strictly positive. Their mean log likelihoods in the respective drift directions also agree by Appendix M.

For $w_{\rm low}$ the last two weights sum to more than $2\theta$. On the interval $[t_0,1-t_0]$ with $t_0=8/4^{100}$ both corresponding kernels exceed $1/2$. Thus the converse in T.4 gives $\Q_{\rm low}\le4\Delta t_0/\ln2$. For $w_{\rm high}$ the last two weights sum to $\theta/2$. Removing their contribution to $Z$ in the estimate leaves $f=v+\Delta/2$ and $\E(Z')^2/f\le 3\cdot16=48$. With $b=\Delta/2$ the same fully charged input bound gives
\[
 \Q_{\rm high}\ge\frac{b^2\ln2}{12\cdot48},\qquad
 \frac{\Q_{\rm high}}{\Q_{\rm low}}
 \ge\frac{\Delta\,4^{100}(\ln2)^2}{4\cdot12\cdot48\cdot32}>10^{49},
\]
using $\ln2>2/3$. These are bounds on regularized capacities, not a ratio of two fixed-block estimates. The five-test example matches the free summaries of T.1; the larger construction handles the further adaptive queries.

\newpage
\head{Appendix U\quad Local response of a quantum record}

\sub{U.1\quad The question and the channel.}
Does the separation in Appendix T survive if the lost record is quantum and the calibration includes collective local response? Consider the following extension on survival:
\[
 |x\rangle\longmapsto |x\rangle_B|\psi_x\rangle_{B'E},
 \qquad \Tr_{B'}|\psi_x\rangle\langle\psi_x|=\omega_x,\quad x=0,1 .
\]
The receiver gets all of $BB'$. The environment gets $E$ and hence sees a preparation of $\omega_x$ after reading the input bit. Erasure still transfers the input to the environment. Both sides know the branch. Different purifications give equivalent receiver channels by controlled isometries after padding. Diagonal $\omega_x$ recover the public positive filters by copying the diagonal label to $B'$. Throughout this appendix the two record states are faithful. The receiver is not supplied with a separate auxiliary channel.

\textbf{Theorem U.1.} Fix a finite order $r\ge2$, a query budget $k$, a factor $R>1$ and $\epsilon>0$. At every sufficiently small known $\Delta>0$ there is a finite family design with unknown mixing weights as in Appendix T. For every deterministic strategy using $k$ adaptive affine readings of the weights there are two mixtures with the same answers and
\[
                  \Q_{\rm high}(\Delta)>R\,\Q_{\rm low}(\Delta)>0 .
\]
The following additional data can be given to the strategy before it starts.
\begin{itemize}
\item The three public-test summaries of T.2 (the coefficient here is for the public test alone), the two record relative entropies and the root fidelity of $\omega_0,\omega_1$.
\item At every finite number of copies, the full quadratic kernels and all relative-entropy derivatives through order $r$ specified in U.2, including arbitrary finite matrix coefficients.
\end{itemize}
The record states fail to commute by an amount bounded away from zero as $\Delta\downarrow0$. For the two channels frozen at their respective designs, all lower and upper limits of $\Q(h)/h^2$ as $h\downarrow0$ lie in one positive interval with endpoint ratio at most $1+\epsilon$. We do not assert the existence or equality of those quantum limits. The record dimension can be held fixed as $\Delta$ decreases, with $r,k$ fixed.

The construction uses a classical label and a noncommuting conditional state. Appendix V treats irreducible pairs with a different set of matching conditions. The classical mean times refer only to the public test. No duration is assigned to preparing the additional quantum state.

\newpage
\sub{U.2\quad Precisely which local data agree?}
For a word $x$ of any length $m$ let $\Omega_x=\bigotimes_{j=1}^m\omega_{x_j}$. Choose any one word $b$ as centre, any finite positive definite matrix $X$, and set $N=X\otimes\Omega_b$. Directions are arbitrary sums $H=\sum_x H_x\otimes\Omega_x$ with Hermitian coefficients on the space of $X$. Use the same coefficients for both experiments. For two such directions define the quadratic response by polarization of
\[
 h_u(N,H)=\sum_{i,j}\frac{|H_{ij}|^2}{(1-u)n_i+u n_j},
 \quad 0\le u\le1,
\]
in a spectral basis of $N$. This includes the symmetric logarithmic derivative form at $1/2$ and, on integrating over $u$, the Hessian of trace entropy with the convex sign. In particular the single-letter choice $N=\omega_0$, $H=\omega_1-\omega_0$ matches the entire kernel, including its midpoint, integral and endpoints. The higher responses are all mixed derivatives at zero through total order $r$ of
\[
 D\left(N+\sum_l t_l H_l\,\middle\Vert\,N+\sum_l t_l G_l\right),
 \qquad D(A\Vert B)=\Tr A(\ln A-\ln B),
\]
with independently chosen directions in either slot. Positivity in a neighbourhood suffices. In particular this tests correlated perturbations of the word probabilities. It does not give the response at every mixed centre, or at arbitrary directions resolving the internal output labels.

\sub{U.3\quad Factorization at word centres.}
Use the public tests of T.2. Write $y$ for the test index and sign, $P_x$ for its law, and $c(y)$ for one of two classes: test 0 or all other tests. Put
\[
 \omega_x=\bigoplus_y P_x(y)\tau_{x,c(y)} .
\]
Within each class the two fixed states are known. Define
\[
 M_{c,j}(b)=\sum_{y:c(y)=c}P_b(y)
                 \left(\frac{P_{1-b}(y)}{P_b(y)}\right)^j,
                 \qquad 0\le j\le r,\quad b=0,1 .
\]
These are affine readings because the mixing weights cancel in the ratio. They are independent of $b$ by the symmetry of each test. For test 0 they are fixed; for the other class orders zero and one are fixed and order two is known from T.2. It therefore suffices to add $r-2$ readings. The relative entropy of the two records is the classical relative entropy plus the class-weighted conditional relative entropies. The classical contribution is twice the corresponding mean time. The root fidelity $\|\sqrt{\omega_0}\sqrt{\omega_1}\|_1$ is the sum of the class overlaps multiplied by the conditional root fidelities. The overlap of test 0 is fixed, so these data also agree.

\newpage
To verify the collective assertion, fix a class string and a label string $\mathbf y$ in it. In this block divide both arguments by $p_b=\prod_j P_{b_j}(y_j)$. The centre becomes $X$ tensored with the conditional product state for $b$. A direction for word $x$ is multiplied by
\[
         \prod_{j:x_j\ne b_j} P_{1-b_j}(y_j)/P_{b_j}(y_j).
\]
The common scaling contributes exactly one factor $p_b$ to $D$ by homogeneity. By multilinearity, each term of a derivative of order $l$ carries at each site a power between zero and $l$. On summing over the label string this replaces the scalar factors by a product of the matched $M_{c,j}$. Everything else depends only on the fixed conditional states and coefficient matrices. This argument uses no commutation of the conditional states. For $h_u$ the identical calculation works with two direction factors: all directions preserve the label blocks and a common scaling of centre and direction multiplies the form by that scale. This proves the simultaneous assertion for every $m$ and $u$, with no limit in $m$.

\sub{U.4\quad Two comparisons for ordinary capacity.}
If a second environmental record is a processing of a first, its receiver can simulate the first receiver. Indeed dilate the processing, give its purifying output to the second receiver, and discard that output to simulate the first. Equivalence of complementary dilations gives the claim for any chosen purifications. This applies also with the erasure branch untouched.

Let $\tau_{0,c},\tau_{1,c}$ be mixtures of $|0\rangle$ and $|+\rangle=(|0\rangle+|1\rangle)/\sqrt2$ with reversed probabilities $(B_c,1)/(B_c+1)$ and $(1,B_c)/(B_c+1)$. Set $B_0=2$ for the base class and $B_1=1+\Delta$ for the remaining class, held fixed when varying $h$. These states are faithful and noncommuting in each class. The test-0 blocks alone contribute
\[
 (1-2\theta)^2\frac49\,\|[\tau_{0,0},\tau_{1,0}]\|_1
\]
to the trace norm of the record commutator, with a strictly positive limit.

Discarding the conditional state leaves the original public test, giving an upper bound. Conversely, given the public test and an independent extra binary test of strength $B_c$ conditional on bit and class, preparing the corresponding pure state gives the quantum record. Thus
\[
      \Q_{\rm two\ tests}\ \le\ \Q_{\rm quantum}\ \le\ \Q_{\rm public}.
\]
The extra test is used only for comparison. Its outcome is not a free resource in the quantum channel.

\newpage
\sub{U.5\quad Proof of the rate separation.}
Apply T.3 with $k+3+(r-2)$ queries in total, adjusting $n$ and $\gamma$ accordingly. All free data in U.1 can be computed from the preliminary answers before the remaining $k$ queries. In T.4 replace 200 by 400 in the recursion for $A_i$ and increase $A_1$ further if needed, before computing subsequent terms. The upper bound is unchanged by U.4. For the lower bound use the two-test channel. Removing the same tail in the estimate still leaves the same $f$, because the extra likelihood has conditional mean one under pointer zero. Each retained second moment is multiplied by $B_c-1+B_c^{-1}\le3/2$. Hence T.4 applies with $3B_j/2$ in place of the remainder constant $B_j$ there. The resulting ratio is at least $400R/144>R$. Positivity follows also from the classical lower comparison.

For fixed detectors write $d$ for the public second moment minus one and $d'$ for its two-test counterpart. Both are common to the two mixtures since the base weight and the tail second moment agree. Appendix J applied on both sides of the comparison gives the common interval
\[
 \left[\frac{2K_*}{d'},\frac{2K_*}{d}\right].
\]
Indeed the two directions have equal second moments. The base adds at most $3/4$ to $d'-d$ and the tail adds at most $\Delta^2(d+1)$. Also $d+1\ge 2\theta(L_1-1)\ge 2(A_1-\Delta)$. Taking $A_1$ sufficiently large and then $\Delta$ sufficiently small gives $d'/d\le1+\epsilon$. This finishes the proof. The upper and lower constants can both be small, but for fixed design parameters they stay bounded away from zero as $\Delta$ decreases by the moment bound in T.2.

\sub{U.6\quad A check with ten labels.}
Add the same conditional pair of strength 2 at every label of T.5. The two classical second moments match, so the one-class argument of U.3 matches all quadratic responses at every copy number. The ordinary capacity lower bound loses at most a factor $3/2$ and the upper bound is unchanged. Even with that loss,
\[
 \frac{\Q_{\rm high}}{\Q_{\rm low}}
 \ \ge\ \frac{2}{3}\frac{10^{-5}\,4^{100}(\ln2)^2}{4\cdot12\cdot48\cdot32}
 \ >\ 10^{49}.
\]
The script \texttt{quantum\_records.py} checks the scalar moments and the rational rate bound. The third classical moments differ. This example only claims order two. The freedom to increase $r$ in U.1 requires a new construction for each prescribed order. Matching every order for a single finite classical likelihood law would instead determine that law by polynomial interpolation.

\newpage
\head{Appendix V\quad Removing the common classical label}

A classical sector of a pair of quantum records is a nontrivial projection commuting with both density matrices. Reading the sector need not disturb either state. The construction in Appendix U has such sectors. We now remove them while preserving the response identities exactly.

\textbf{Theorem V.1.} Fix an integer $r\ge2$ and $R>1$. For every sufficiently small known $\Delta>0$ there are two channels of U.1 with the following properties.
\begin{itemize}
\item Both record pairs are faithful, of the same finite dimension and irreducible: the only operators commuting with both states of either pair are scalars.
\item The full data of U.2 agree between channels for every finite word length, including all the matrix coefficients allowed there. The two ordered relative entropies of the single-letter records also agree.
\item Their ordinary capacities satisfy $\Q_{\rm high}(\Delta)>R\Q_{\rm low}(\Delta)>0$.
\end{itemize}
The dimension can be bounded in terms of $r$ alone. The trace norms of the commutators stay bounded away from zero as $\Delta$ decreases with $r,R$ fixed. There is no claim of uniform distance from reducible pairs. We do not transfer the extra adaptive queries, fidelity matching or the fixed-detector interval in U.1 to this theorem.

\sub{V.1\quad Split a label without changing its experiment.}
Start with U.1 at $k=0$ and factor $2R$, with any fixed positive tolerance there. Index the two designs by $d=1,2$. A label $y$ has masses $q_y^{(d)}$ and $q_y^{(d)} L_y$ under bits 0 and 1. The likelihood $L_y$ is independent of $d$; here it may be less than one. Write the two conditional qubit states in a basis where the first is diagonal as
\[
        A_c,\qquad V_c B_c V_c^*,
\]
with $A_c,B_c$ diagonal and $V_c$ real orthogonal. In this appendix $B_c$ denotes an eigenvalue matrix. By U.4 each spectrum is simple and the second state has nonzero off-diagonal entry in this basis.

Replace a label by cells of positive masses $w$ summing to $q_y^{(d)}$. A cell contributes $wA_c$ and $w L_y V_c B_c V_c^*$. This splitting can be simulated in either direction by processing the environment, since the extra index has the same conditional distribution for both bits. By U.4 it leaves capacity unchanged.

\newpage
\sub{V.2\quad Two runs per label.}
Order cells along a line, in the same label order for both designs, starting with the first sign of test 0. A period consists of four cells of relative masses $\alpha_1,\ldots,\alpha_4>0$ summing to one. Use the same period profile for both designs. A run of length $l$ and scale $s$ is $l$ consecutive periods with cell masses $s\alpha_i$.

Choose an integer $m>10(r+1)$. For a label with two different masses write $q_-<q_+$ for these masses. Choose integer $M>m q_+/q_-$. Use two successive runs of scales $h,l$ determined by
\[
       mh+Ml=q_-,\qquad Mh+ml=q_+ .
\]
Both scales are positive and $h>l$. The smaller design uses run lengths $(m,M)$ for that label, the larger $(M,m)$. Thus the total number of cells is identical, and both ends of each run have unchanged local patterns. Labels of equal mass use a single common run of length $m$ and scale $q/m$.

We may bound $M$ independently of $\Delta,R$. Indeed the weights at a given test have bounded ratios between designs. For the nonbase tests the common factor $2\theta$ cancels. In T.3 the surviving coordinate has two values strictly inside the final interval. Each discarded constant has distance at least $r_j/2$ from the centre at step $j$ before the pivot correction, and the correction is at most $r_j/(8n)$. Thus any two neighbours discarded together are separated by at least $r_j/(4n)$, and a discarded coordinate is separated from the retained interval by at least $r_j/4$. The outer gaps to zero and one are at least $1/4$. This bounds every test weight after removing the common factor from below in terms of $r$ only. The two signs within a given test have the same ratios across designs.

Use a single additional leading cell for the first label, subtracting its mass from that label before forming its common run. The mass can be chosen strictly between one quarter and one half of that label's mass. Choose it and the period profile so that the first diagonal entry of the first state is unique, and the first state's diagonal entries at distinct sites at distance at most six are different. Sites here are individual eigenvector coordinates, two per cell. These are finitely many nonidentity linear exclusions on the profile for fixed leading mass: different cells within this distance have different period positions, while a single cell has simple spectrum. For the leading cell the exclusions compare a constant to a varying profile entry. All runs have period eight in sites. No simplicity of the full spectrum is needed.

\newpage
\sub{V.3\quad Connect the cells.}
Denote the two diagonal arrays of scaled eigenvalues by $A,B$ and the block diagonal orthogonal matrix of cell rotations by $V$. In each design set
\[
       \omega_0=A,\qquad \omega_1=W B W^*,\qquad W=U_t V ,
\]
where $U_t$ rotates the disjoint pairs of sites $(2,3),(4,5),\ldots$ by the same angle $t$. The two outer sites are left alone. Both $W$ and $W^*$ have bandwidth at most two. At any small positive $t$ every link between successive cells has a nonzero matrix element of $\omega_1$ provided the two touching diagonal entries of $V B V^*$ differ. This last condition is imposed at the same time as the exclusions in V.2: the touching entries are positive multiples of different profile coordinates, or one belongs to the leading cell. The off-diagonal entry within a cell remains nonzero, multiplied by one or two factors $\cos t$.

Let $P$ commute with both states. The first site vector is an eigenvector of $P$ since it is singled out by $A$. Suppose the first $i$ site vectors have the same eigenvalue of $P$. Apply $\omega_1$ to the $i$th one. The result has that eigenvalue and is supported within distance three of $i$. The spectral projection of $A$ for site $i+1$ therefore isolates its nonzero component at that site. This projection commutes with $P$, proving the induction. Thus the pair is irreducible.

At $t=0$ the capacities are those of the split experiments. Choose purifications continuously, for example by vectorizing the positive square roots. At fixed finite dimension this gives continuity in diamond norm, hence continuity of quantum capacity\cite{continuityV}. Choose one sufficiently small positive $t$ for both designs so the strict rate inequality and positivity persist. No dimension-uniform continuity modulus is needed. The leading cell has mass bounded below, and at zero angle its contribution to the commutator norm is its squared mass times $L_y\|[A_0,V_0B_0V_0^*]\|_1$. Decrease $t$ if necessary to preserve half this bound.

Continuity alone would give only approximate agreement of responses. The following argument proves exact equality for the common angle, independently of its size.

\newpage
\sub{V.4\quad Locality of the derivative coefficients.}
In the eigenbasis of either centre bit $b$, write $D_b$ for its diagonal array and $C_{b,x}$ for the matrix of bit $x$. Thus the other state is $WBW^*$ or $W^*AW$, of bandwidth at most four. Consider the signed atomic measures obtained from closed walks $i_0,\ldots,i_s=i_0$ of length $1\le s\le r$. For each fixed $b$ and list of bits $x_1,\ldots,x_s$, place weight
\[
 d_0\prod_{j=1}^s \frac{(C_{b,x_j})_{i_{j-1}i_j}}{d_0}
 \quad\text{at}\quad (d_1/d_0,\ldots,d_s/d_0),
 \qquad d_j=(D_b)_{i_j i_j}.
\]
Repeated eigenvalues cause no ambiguity because we use the specified eigenbases. All contributions from one starting site depend only on the window of radius $4r+4$: each step moves at most four and computing an entry uses at most two further sites. Multiplying all cell masses in the window by the same factor multiplies the weight by that factor and preserves its location.

Windows crossing run boundaries contribute identically to the two designs. Indeed each run is longer than twice the window radius, its end patterns coincide and every change of length is in whole periods. The same holds at the ends of the line. For starts with windows internal to a run, adding a period adds exactly one copy of every starting phase. Hence the difference of the two measures is a sum over labels of
\[
 (q_y^{(1)}-q_y^{(2)})\, L_y^{\,b+(1-2b)j}\,\nu_{c,b,x_1,\ldots,x_s},
 \qquad j=\#\{a:x_a\ne b\}.
\]
Here $\nu$ is the contribution of one period in the infinite periodic pattern at unit scale and likelihood one. Indeed the centre eigenvalues contribute $L_y^b$, and each opposite-bit entry divided by the centre scale contributes $L_y^{1-2b}$. The sum vanishes by U.3 for each class. This proves equality of all the walk measures.

For word centres the measures combine by taking products of weights and componentwise products of the ratio coordinates. This follows by expanding the entries of a tensor product, including the starting eigenvalue. A side matrix $X$ and its direction coefficients contribute an additional common factor of the same form after diagonalizing $X$. By multilinearity one can expand every direction separately. In particular, integrating the length-two measure against $1/[(1-u)+u d_1/d_0]$ gives the stated quadratic kernel for a Hermitian direction.

\newpage
\sub{V.5\quad From walks to relative entropy.}
For a positive definite centre $N$, expand each logarithm using
\[
 \ln N=\int_0^\infty\left[(1+t)^{-1}I-(N+tI)^{-1}\right]dt .
\]
A positive-order derivative of the logarithm inserts one direction between each pair of consecutive resolvents, summed over permutations with the appropriate sign. This follows from the inverse derivative rule; integration is legitimate since the centre is faithful and the differentiated integrands decay at least quadratically. In $D(F\Vert G)=\Tr F(\ln F-\ln G)$ at $F=G=N$, undifferentiated logarithms cancel. A term of order $s$ is therefore a trace with either $N$ and $s$ insertions, or a differentiated prefactor and $s-1$ insertions. In an eigenbasis both traces sum over the closed walks above. Dividing the eigenvalues and all directions on each walk by its starting eigenvalue, and rescaling the integration variable by that eigenvalue, leaves exactly the displayed weight times a function of the ratios. Indeed the term with undifferentiated prefactor has $s+1$ resolvents, a factor $d_0$ from the prefactor and a factor $d_0$ from the integration measure. A differentiated prefactor leaves $s$ resolvents and only the measure factor. Both give $d_0^{1-s}$ times the product of the $s$ direction entries. For $s=1$ the differentiated-prefactor term vanishes. The starting point may be chosen cyclically. Thus the matching measures give all the asserted derivatives, including mixed derivatives in the two slots.

For the ordered relative entropies themselves, let $a_i,b_j$ be the two diagonal eigenvalue arrays. For example
\[
 D(\omega_0\Vert\omega_1)=
       \sum_{i,j} a_i |W_{ij}|^2\ln(a_i/b_j).
\]
Again boundary terms cancel in the difference. Internal periods contribute a fixed class constant times their scale, minus that scale times $\ln L_y$. In reverse order the corresponding terms are proportional to the scale times $L_y$ and the scale times $L_y\ln L_y$. Class masses in both directions agree, as do the two classical relative entropies by T.2 and U.3. This proves the remaining claim.

\sub{Scope.}
The construction hides differences in the lengths of repeated segments from the specified finite-order local data. It does not hide them from tomography. Increasing the word length never increases the number of insertions per site in a derivative of fixed order. Increasing the order itself can reveal the boundaries. The two designs depend on the order, and the angle used to remove exact sectors may tend to zero. In particular the result does not establish a capacity separation uniform over a neighbourhood of pairs with a prescribed distance from reducibility.

\newpage
\sub{V.6\quad A finite certificate at order two.}
The example below uses an extremely small intercell rotation. Its purpose is to test exact matching in an irreducible finite example, not robustness. The ancillary script \texttt{irreducible.py} works over the rationals.

Use T.5 with one common conditional pair at every label. Take $A_c=B_c=\mathrm{diag}(2/3,1/3)$ and
\[
 V_c=\begin{pmatrix}3/5&-4/5\\4/5&3/5\end{pmatrix}.
\]
At zero intercell angle, discarding this pair gives the upper bound of T.5. For a lower bound put $A=A_c$, $C=V_c B_c V_c^*$, and diagonalize $A^{-1/2}CA^{-1/2}=\sum_i l_i E_i$. A classical test with laws $p_i=\Tr AE_i$ and $p_i l_i$ prepares $A,C$ by outputting $A^{1/2} E_i A^{1/2}/p_i$. Its likelihood second moment is
\[
             \sum_i p_i l_i^2=\Tr C A^{-1} C=33/25<3/2 .
\]
Thus the lower bound loses at most the factor $3/2$ used in U.6.

Here it suffices that the shorter run exceed twice the window radius in sites, so the conservative length choice in V.2 can be reduced. For each of the ten labels take run lengths 5 and 50 and period fractions $(1,3,7,13)/24$. Before computing the two scales subtract a common marker cell of mass one hundredth of the smaller mass at the first label. Each shortest run has 40 sites, longer than twice the radius 12 needed at order two. The resulting dimension is $10\cdot55\cdot8+2=4402$. Take $z=10^{-100}$ and $t=2\arctan z$. The sine and cosine are rational. The script checks the distinctness and nonzero links used in V.3 and compares the exact sums of squared opposite-state entries divided by the starting eigenvalue, grouped by the eigenvalue ratio. In the two directions the resulting tables have 153 and 123 keys, respectively. Entries with one centre-state factor follow from trace normalization.

Rotate the environment only on input one in the controlled isometry. Its operator-norm change is at most $\|U_t-I\|\le 2z$, so the diamond distance of receiver channels is at most $\xi=4z$. The receiver dimension is at most $2\cdot4402+1<2^{14}$. By Corollary 14 of Ref.~\cite{continuityV} the capacity change in bits is at most $8\xi\log_2(2^{14})+4h_2(\xi)<10^{-95}$, where $h_2$ is binary entropy in bits. Using the T.5 lower bound multiplied by $2/3$ and subtracting this error, and increasing the upper bound by the same error, still gives a ratio above $10^{49}$.

\newpage
\head{Appendix W\quad When local calibration suffices}

Is the proximity to a common classical sector in Appendix V an artefact of the rotations used there? Here we prove that some such proximity is necessary for an unbounded separation at threshold. The proof also gives a capacity estimate based on two scalar readings. We work with the receiver of U.1 and all rates are in qubits per use.

\sub{W.1\quad A uniform law.}
Work on the joint support of the two environmental states. For either ordering $(A,B)$ of the pair put
\[
 d_A=\Tr (B-A)A^{-1}(B-A),\qquad
 d=\min\{d_{\omega_0},d_{\omega_1}\},\qquad
 \kappa=\lambda_{\min}(\omega_0+\omega_1).
\]
Take $d_A=\infty$ when $A$ is singular on this support. With faithful states the two directional values are endpoints of the two kernels of U.2, using a one-letter centre and the difference as direction. The minimum here is a quantum quantity; the public-record version reduces to the minimum of the two directional chi-squared divergences.

\textbf{Theorem W.1.} For $0<\Delta<1$, $a=(1+\Delta)/2$ and $d<\infty$,
\begin{equation}\label{eq:stabilityW}
 \frac{(\ln2)\Delta^2}{4(2d+\Delta\ln2)}
 \ \le\ \Q(\Delta)\
 \le\ \min\left\{\Delta,\frac{32\Delta^2}{(\ln2)(a\kappa-4\Delta)d}\right\}.
\end{equation}
Use the second upper bound only for $a\kappa>4\Delta$ and $d>0$. When $d=0$ the channel has capacity $\Delta$. When $d=\infty$, capacity is zero for $2\Delta\le a\kappa$. All constants are independent of record dimension. In particular, on any class with $\kappa\ge\kappa_0>0$ and $0<\Delta\le\kappa_0/16$,
\[
               \Q(\Delta)\asymp_{\kappa_0}
                  \frac{\Delta^2}{d+\Delta}
\]
for finite $d$, even when the detector varies with the loss. The comparison is up to fixed factors, not an exact coefficient. The lower estimate uses only a vacuum and a single delocalized excitation in a block of at most $1+2d/(\Delta\ln2)$ uses for $d>0$.

We first prove the two estimates. Section W.4 then localizes the obstruction to a particular kind of rare event and bounds the distance to reducible pairs.

\newpage
\sub{W.2\quad A classical preparation and a charged lower bound.}
Use a reverse test in the sense of Matsumoto\cite{reverseW}. Choose the orientation attaining finite $d$ and take orthonormal eigenvectors $u_i$ of $A^{-1/2}BA^{-1/2}$, with eigenvalues $l_i$. Let
\[
 p_i=\langle u_i,A u_i\rangle,\qquad q_i=l_i p_i,\qquad
 \tau_i=A^{1/2}|u_i\rangle\langle u_i|A^{1/2}/p_i.
\]
The public test $(p,q)$ prepares $A,B$ using $\tau_i$. Its directional likelihood $L$ under $p$ has mean one and variance $\sum_i p_i(l_i-1)^2=d$. By U.4 its ordinary capacity lower bounds the desired one. The preparation index is not supplied to the actual receiver.

For $d>0$ use the input of Section 5 in this orientation. Couple the receiver mean $\overline U$ of Bernoulli$(1-a)$ trials to the mean $F$ of Bernoulli$(a)$ trials so that $\overline U\le F$. To form $\overline Z$ multiply each success in $F$ by an independent copy of $L$. Given the trials, $\overline Z$ has mean $F$ and variance $Fd/m$ for block length $m$. The remainder inequality following (\ref{eq:mean}) gives conditional cost at most $d/(2m)$, including zero cost when $F=0$. Since $-\phi'\ge(\ln2)/2$ on $(0,1]$ and $\E(F-\overline U)=\Delta$, we obtain
\[
 J_m\ge \Delta\ln2/2-d/(2m).
\]
Choose $m=\lceil 2d/(\Delta\ln2)\rceil$. Dividing by $m\ln2$ gives the lower estimate in (\ref{eq:stabilityW}). This use of conditional variance removes the additive one in the raw second moment, which matters as the states coalesce. Forgetting the record on the environment side gives the erasure upper bound $\Delta$ by U.4. If the states coincide, this comparison is reversible.

\sub{W.3\quad Two binary measurements for the converse.}
For an ordering $(A,B)$ and a unit vector $v$, put
\[
 p=\langle v,A v\rangle,\quad q=\langle v,Bv\rangle,\quad
 s=p+q,\qquad M(v)=\frac{(q-p)^2}{p(p+q)} .
\]
Set $M=\infty$ at $p=0$. For faithful $A$ choose $v_i=A^{-1/2}u_i/\|A^{-1/2}u_i\|$ as above. Then $q/p=l_i$ and
\[
      \sum_i(p_i+q_i)M(v_i)=d_A .
\]
Consequently each orientation has a vector with $M(v)\ge d/2$. If $A$ is singular use a unit vector in its kernel. In every case $s\ge\kappa$. These are separate binary projective measurements, not a simultaneous measurement of the possibly nonorthogonal $v_i$.

\newpage
Use one binary measurement per orientation and randomize equally between them, retaining the choice. This single public test upper bounds the quantum capacity by U.4. Suppose $0<d<\infty$. At prior weight $0<t\le1/2$ on $B$, the selected event in the corresponding branch alone contributes to the Section 4 kernel at least
\[
 \frac12\,\frac{t(1-t)(q-p)^2}{(1-t)p+tq}
 =\frac{s}{2}\frac{t(1-t)M(v)}{1+t(q/p-1)}
 \ \ge\ \frac{s\,t d}{16+4td}.
\]
Indeed $q/p-1\le M(v)+2$, so the denominator is at most $2+tM(v)$, and $M(v)\ge d/2$. For $p=0$ the left expression is $s(1-t)/2\ge s/4$, which dominates the same lower bound. The other orientation covers the other half interval. If both states are singular, testing their two kernels in this manner gives exclusive masses at least $\kappa/2$ under both pointers, proving the asserted zero-capacity region by Theorem 1.

Let $\beta$ be the smaller of the two selected values of $s$. Assume $a\beta>4\Delta$. On either half interval measured from its nearest endpoint, the positive part in (\ref{eq:main}) is bounded by
\[
 \left[\Delta-\frac{a\beta\,td}{16+4td}\right]_+
 \le\Delta(1-t/T)_+,\qquad T=\frac{16\Delta}{(a\beta-4\Delta)d}.
\]
This follows by the chord from zero to $T$ of the convex expression before taking the positive part, also when $T>1/2$. Using $g(t)/[t(1-t)]\le2$ and the cancellation of the factors two in (\ref{eq:tel}) gives $\Q\le2\Delta T/\ln2$. This proves the upper estimate, even with $\beta$ in place of $\kappa$.

\sub{W.4\quad A necessary rare event and distance to a classical sector.}
In each orientation maximize $s$ over unit vectors with $M(v)\ge d/2$, and let $\beta_*$ be the smaller maximum. For $0<d<\infty$ these sets are nonempty and compact, since the inequality can be written without division. Compare two experiments at the same $\Delta$ with the same $d$, and let $R=\Q_{\rm high}/\Q_{\rm low}>4$. Apply the improved upper bound only to the high-capacity experiment and the charged lower bound only to the low-capacity one. For $a\beta_*>4\Delta$ this gives
\[
 R\le 4+\frac{256}{(\ln2)^2(a\beta_*-4\Delta)} .
\]
Indeed $R\le\Q_{\rm high}(4/\Delta+8d/((\ln2)\Delta^2))$. The term 4 uses $\Q_{\rm high}\le\Delta$; the other term uses the bound proportional to $1/d$.

\newpage
Rearranging, including the case $a\beta_*\le4\Delta$, gives
\begin{equation}\label{eq:rareW}
 \kappa_{\rm high}\le\beta_*
 \le \frac{1}{a}\left(4\Delta+\frac{256}{(\ln2)^2(R-4)}\right).
\end{equation}
Thus for one orientation of the high-capacity pair, \emph{every} rank-one event with $M(v)\ge d/2$ has small total probability when $\Delta$ is small and $R$ is large. This statement uses only the two endpoint readings through their minimum. In particular it applies to the much larger matched data set in Appendix V.

For a pair on its joint support of dimension at least two, define its distance $\mathcal D$ to a common classical sector by the infimum of
\[
          \max_{x=0,1}\tfrac12\|\omega_x-\widetilde\omega_x\|_1
\]
over pairs on that same space commuting with a common nontrivial projection. Pinch both states with $P=|v\rangle\langle v|$ and $I-P$. The half trace distance of a state $\omega$ to its pinching is $\|(I-P)\omega v\|$, at most $\sqrt{p(1-p)}$ for $p=\langle v,\omega v\rangle$ since $\omega^2\le\omega$. Taking $v$ to minimize the sum of the two probabilities yields
\[
          \mathcal D_{\rm high}^2\le \kappa_{\rm high}.
\]
Consequently, for any sequence of faithful matched pairs with $\Delta\to0$ and $R\to\infty$, the high-capacity pair approaches a reducible pair in this metric. A nonvanishing commutator norm as in Appendix V is compatible with this conclusion: a reducible pair may still fail to commute inside a sector.

Conversely, on pairs with $\mathcal D\ge b>0$ one may use $\kappa_0=b^2$ in W.1. The two endpoint readings then control the rate within a fixed factor, and the explicit block of Section W.2 achieves a fixed fraction of capacity. This does not assert uniform relative accuracy tending to one, nor does it give a converse on the minimum block length. The metric permits a sector of arbitrarily small probability; the next theorem addresses decompositions with two appreciably occupied sectors.

\newpage
\sub{W.5\quad The obstruction can be confined to rare sectors.}
For a projection $P$ define
\[
 m(P)=\min_{S\in\{P,I-P\}}\max_{x=0,1}\Tr S\omega_x,\qquad
 e(P)=\max_x\|[P,\omega_x]\|_{\rm op}.
\]
Here $\|\cdot\|_{\rm op}$ is the operator norm. A small $m(P)$ means that one and the same side is rare under both pointers. A small $e(P)$ means the projection nearly commutes with both states.

\textbf{Theorem W.2.} The two experiments in Theorem V.1 can be chosen so that, for each experiment and every projection,
\begin{equation}\label{eq:balanceW}
                m(P)\le 5\Delta+256\big(e(P)+5\Delta\big)^2 .
\end{equation}
In particular the separation survives at a fixed positive distance from every pair with a common sector satisfying $m(P)\ge b$, for any fixed $b>0$ and sufficiently small $\Delta$. Here the mass condition is evaluated on the comparison pair. The distance bound depends only on $b$, not on the response order or capacity ratio.

\textbf{Construction.} Retain the two choices of test weights from U.5 with no additional queries. Replace the entire base test and its conditional state by a single qubit cell of mass $1-2\theta$ with states
\[
           \tau_0=(I+Z/2)/2,\qquad \tau_1=(I+X/2)/2 ,
\]
where $Z,X$ here are Pauli matrices. The remaining labels have total mass $2\theta$ under either bit. The base cell is the same for the two designs. All equalities of tail moments remain true, and the base is now a common label of likelihood one. In particular the two ordered relative entropies still match between designs: the deleted contributions were identical.

For the upper bound, discard the base qubit and the other conditional states. We only used the tests beyond the selected cut in the converse in T.4. For the lower bound, prepare the base qubit by the spectral construction in Section W.2. Its directional likelihood second moment is
\[
 1+\Tr(\tau_1-\tau_0)^2\tau_0^{-1}=1+\tfrac18\Tr\tau_0^{-1}=5/3.
\]
Both pointer directions give the same value. This lies below the bound 2 on the base contribution used in T.4. The tail comparison in U.5 is unchanged, so the capacity inequalities hold with the same slack.

\newpage
Use this single cell as the entire leading marker in V.2. Split only the remaining labels into runs. The leading cell has simple first spectrum and a nonzero off-diagonal entry of the second state in that basis. All tail entries are $O(\Delta)$, so the leading sites are distinguished from the tail for small $\Delta$. The same finite exclusions on the period profile apply at every other junction. The walk proof is unchanged: the first window and all contributions crossing the first junction agree between designs. At zero angle the leading cell alone contributes $(1-2\theta)^2/4$ to the trace norm of the commutator. Take the common positive rotation angle sufficiently small to preserve the strict capacity and commutator bounds and to change each state by at most $\Delta$ in half trace distance. This last condition only requires a further decrease of the angle; all response identities hold exactly throughout. Each resulting state is within $\xi=2\theta+\Delta\le5\Delta$ of $\sigma_x=\tau_x\oplus0$ in half trace distance, since before rotation the tail has weight $2\theta$.

\textbf{All projections at once.} Fix $P$ and write its top row of blocks relative to the qubit and tail as $(E,F)$. For any traceless Hermitian $H$,
$\|[P,H]\|_{\rm op}=\|PH(I-P)\|_{\rm op}\le\|H\|_{\rm op}\le\|H\|_1/2$.
Thus $\|[P,\sigma_x]\|_{\rm op}\le u=e(P)+\xi$. The upper right block gives $\|\tau_x F\|_{\rm op}\le u$, hence $\|F\|_{\rm op}\le4u$. Since $E-E^2=FF^*$, each eigenvalue of $E$ lies within $32u^2$ of zero or one.

Write $E=cI+\mathbf v\cdot\boldsymbol\sigma$ in the Pauli basis. The top left commutators with $\tau_0,\tau_1$ bound the components of $\mathbf v$ perpendicular to the two respective axes by $2u$, so $|\mathbf v|\le2\sqrt2\,u$. If $u<1/16$, the eigenvalue gap is at most $4\sqrt2\,u$ and cannot span the two edge intervals, separated by at least $1-64u^2$. Thus one of $E,I-E$ has norm at most $32u^2$. This gives $m(P)\le\xi+32u^2$ by the operational bound on outcome probabilities. For $u\ge1/16$ use $m(P)\le1\le256u^2$. This proves (\ref{eq:balanceW}).

Finally, if a pair at distance $\eta$ commutes with $P$ and has sector mass at least $b$, then $e(P)\le\eta$ and $m(P)\ge b-\eta$. Consequently
\[
 b\le(\eta+5\Delta)+256(\eta+5\Delta)^2,\qquad
 \eta\ge\frac{\sqrt{1+1024b}-1}{512}-5\Delta .
\]
The rare sector required by W.4 and the exclusion of any appreciably occupied near-classical split are therefore compatible. The comparison uses a fixed qubit embedded in the larger space. It does not claim irreducibility of that padded limiting pair.

\newpage
\sub{W.6\quad An example excluding a ten per cent split.}
Take $\Delta=10^{-5}$ and the two Pauli states in W.5. In this example every cell uses those same conditional states. Retain a single common base cell of mass $1-2\theta$, $\theta=\Delta/a$. For the remaining weight $2\theta$ use four tests of T.2 with $L=4^h$ for $h=1,2,120,240$, in that order. Put
\[
 w_{\rm high}=\theta(1/2+1/1024,1/2+1/1024,1/2-1/1024,1/2-1/1024).
\]
Set $w_{\rm low}=w_{\rm high}+u$, where $u_3=\theta/256$ and the four columns below, combined with coefficients $u_i$, sum to zero:
\[
          (1,\ h(4^h-1)/(4^h+1),\ 4^h-1+4^{-h})^T .
\]
Exact elimination in \texttt{balance.py} verifies positivity, the three matches and the strict inequalities below. This matches the two ordered record relative entropies and the moments required at order two. No overlap constraint is imposed here.

For the low-rate design the last two weights sum to more than $(1+1/1024)\theta$. Both corresponding public kernels are at least $2048/2049$ on $[t_0,1-t_0]$ with $t_0=2^{14}/4^{120}$. For the high-rate design their sum of weights is $(1-1/512)\theta$. Discard these tests only in the lower estimate as in T.4. The retained mean is $v+b$, $b=\Delta/512$, and the ratio of second moment to mean is bounded by $3(1+2\theta\cdot16)(5/3)<6$ using the preparation in W.5.

For each of the eight nonbase labels take run lengths 5 and 26 with period profile $(1,5,11,17)/34$. Both scales are positive. Use the rotation of V.6 with $z=10^{-110}$ between cells, and a rotation by $\pi/4$ within cells. The dimension is $2+8\cdot31\cdot8=1986$. The script checks irreducibility and both kernel tables exactly. The V.6 continuity estimate gives an error below $10^{-105}$ on each rate. Thus
\[
 \frac{\Q_{\rm high}}{\Q_{\rm low}}\ge
 \frac{b^2(\ln2)/72-10^{-105}}{4\Delta t_0/(\ln2)+10^{-105}}>10^{54}.
\]
For each design the W.5 distance bound exceeds $0.017$ at sector mass $1/10$. This excludes a split in which each side has probability at least $1/10$ under at least one pointer, possibly different pointers on the two sides. The small intercell angle still permits an almost undisturbed split of a very rare sector.

\newpage
\pdfbookmark[1]{References}{bib}
\begingroup\linespread{1.04}
\endgroup
\end{document}